\documentclass{article}

\usepackage[a4paper, top=3cm, bottom=3cm, left=3.5cm, right=2.5cm]{geometry}
\usepackage{setspace}

\usepackage{graphicx} % Required for inserting images
\usepackage{lmodern} 
\usepackage{csquotes}
\usepackage{ragged2e}
\usepackage{xcolor}
\usepackage{caption}

\usepackage[hidelinks]{hyperref}

\usepackage{amsfonts}
\usepackage{amssymb}
\usepackage{amsmath}
\usepackage{makecell}
\usepackage{cite}
\usepackage{multirow,bigdelim}
\numberwithin{equation}{section}

\usepackage{soul}
\usepackage{fnpos}
\usepackage[nameinlink,noabbrev]{cleveref}
\usepackage{etoolbox}
\crefname{equation}{Eq.}{Eqs.}
\Crefname{equation}{Eq.}{Eqs.}
\crefname{section}{Section}{Sections}
\Crefname{section}{Section}{Sections}
\Crefname{figure}{Figure}{Figures}
\newcommand{\appref}[1]{\hyperref[#1]{Appendix~\ref*{#1}}}

\hypersetup{colorlinks,linkcolor={blue!75!black},citecolor={blue!75!black},urlcolor={blue!75!black}}

\begin{document}
\begin{titlepage}
\begin{flushright}
HIP-2026-27/TH
\end{flushright}

\begin{center}
\vspace*{1cm}

\huge Gravitational waves from phase transitions: \\
what can simulations teach us?
\vspace{0.5cm}

\Large \text{Juan P. Garc\'es$^{a,\ast}$, Maya Hager$^{a,\dagger}$, and David J. Weir$^{b,\ddagger}$}
\vspace{0.5cm}

\large 
\textit{$^a$Max-Planck-Institut für Kernphysik, Saupfercheckweg 1, 69117 Heidelberg, Germany} \\
        \textit{$^b$Department of Physics and Helsinki Institute of Physics, PL 64, FI-00014 University of Helsinki, Finland}
\vspace{1cm}

\Large Lectures delivered by David J. Weir \\
at the 56th Heidelberg Physics Graduate Days\\
\vspace{0.5cm}
       April 7-11, 2026
\vspace{1cm}

{\bf \large Abstract:}\\
\vspace{0.5cm}
\begin{minipage}{0.9\textwidth}
\normalsize These lecture notes are based on a four-day lecture series (originally titled ``Primordial sources of gravitational waves: what can simulations teach us?'') given by David J. Weir at the 56th Heidelberg Physics Graduate Days and written by Juan P. Garcés and Maya Hager. We first discuss how to determine the dynamics of phase transitions using Monte Carlo simulations, and then how to describe the evolution of bubble walls and the associated gravitational wave production via ``real-time'' simulations. In addition, recent results on the production of gravitational waves sourced by first-order phase transitions are discussed, as well as specifics of the upcoming LISA experiment and the corresponding prospects for gravitational wave detection. Finally, hands-on worksheets are provided in which simulations are carried out for representative toy models.
\end{minipage}
\vfill
%\vspace{1cm}
\end{center}  

\begin{minipage}{.5\textwidth}
    \begin{flushleft}\includegraphics[width=0.8\textwidth]{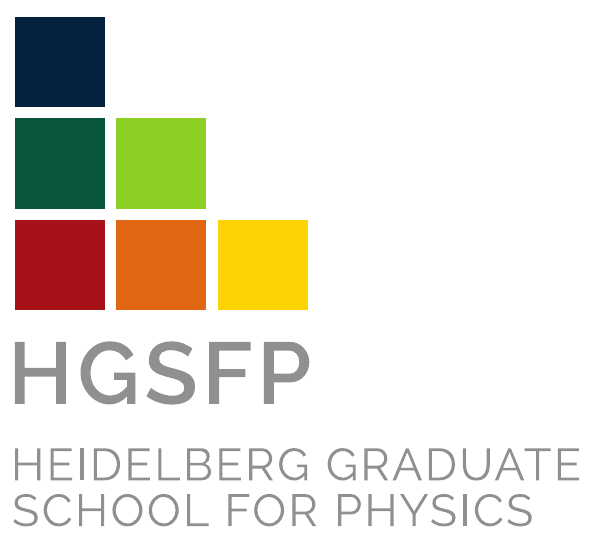}
    \end{flushleft}
\end{minipage}% 
\begin{minipage}[t]{.4\textwidth}    
\begin{flushright}
    
    \small
    $^\ast$ juan.garces@mpi-hd.mpg.de \\
    $^\dagger$ maya.hager@mpi-hd.mpg.de \\
    $^\ddagger$ david.weir@helsinki.fi
\end{flushright}

\end{minipage}

\end{titlepage}

\newpage

\hypersetup{linkcolor=black}
\tableofcontents

\newpage

%%%%%%%%%%%%%%%%%%%%%%%%%%%%%%%%%%%%%%%%%%%%%%%%%%%%%%%%
%%%%%%%%%%%%%%%%%%%%%%%%%%%%%%%%%%%%%%%%%%%%%%%%%%%%%%%%
%
\section{Introduction}
\hypersetup{linkcolor=blue!75!black}
\captionsetup{labelfont=bf, width=0.9\textwidth}
\begin{figure}[b!]
    \centering
    \includegraphics[width=0.85\linewidth]{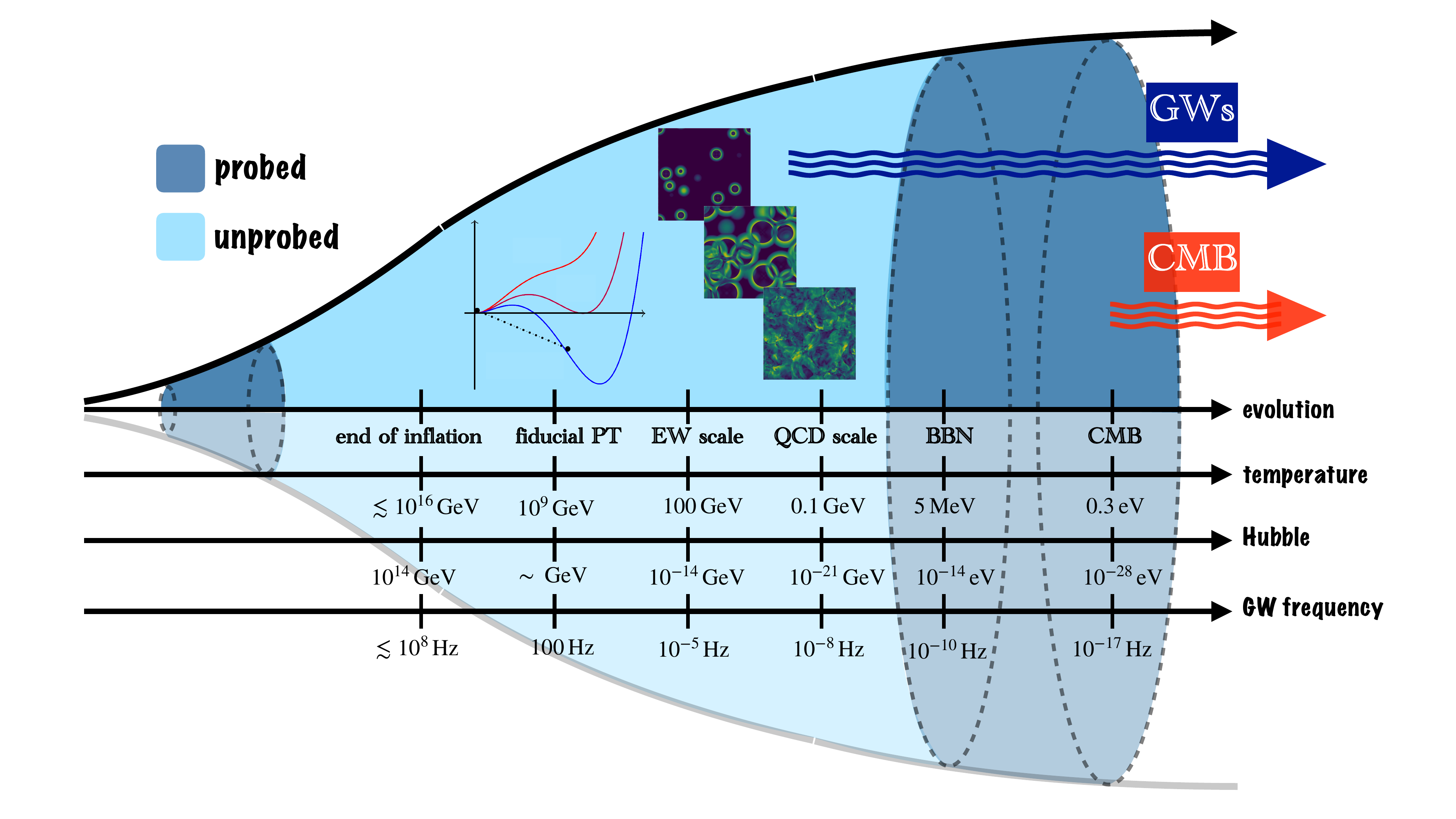}
    \caption{Early Universe probes like the CMB strongly hint towards an inflationary period and contain information about the Universe from big bang nucleosynthesis (BBN) and recombination onward. However, the vast epoch in which a wealth of interesting physics is expected to occur remains largely unconstrained. If gravitational waves are sourced, e.g. by a phase transition, they can propagate until today, presenting a promising avenue to probe this big unknown. To use this to learn about the early Universe, it becomes crucial to properly understand the phase transition dynamics from which the gravitational waves originate and how they can be detected today. After Ref.\,\cite{Domenech:2023fuz}.}
    \label{fig:EarlyUniverseSketch}
\end{figure}
The vast intermediate period between the end of inflation and recombination is crucial for understanding the present-day Universe. Still, it remains largely unprobed despite spanning many orders of magnitude in time and energy.~\Cref{fig:EarlyUniverseSketch} illustrates this by dividing the evolution of the Universe into `probed' (dark blue) and `unprobed' (light blue) regimes. Regarding the first, observations of the cosmic microwave background (CMB) provide a precise snapshot of the Universe at recombination, when it was approximately $380,000$ years old. Before photon decoupling, the Universe was a hot and dense plasma in which photons were tightly coupled to charged particles, rendering it opaque. Nevertheless, the statistical properties of the CMB temperature and polarization fluctuations allow us to indirectly probe inflation, a period of accelerated expansion believed to have occurred in the very early Universe. In particular, inflation naturally explains why regions that would otherwise have been causally disconnected share the same statistical properties. On the other hand, during the period between inflation and the emission of the CMB, no direct observational information carried by photons is available, rendering it so far largely unprobed. Processes important to the formation of our Universe, such as reheating, electroweak symmetry breaking (EWSB), and baryogenesis, are all expected to take place during this epoch.

Unlike electromagnetic signals, gravitational waves (GWs) can propagate essentially unimpeded from their source, carrying information about processes occurring well before the CMB and rendering GWs a direct and powerful probe of this otherwise inaccessible era. After being sourced, they travel at the speed of light throughout the Universe, forming a stochastic background that survives until today. Interestingly, this is not limited to processes happening within the visible sector, since even if a dark sector interacts only very weakly (or not at all) with the Standard Model (SM), it is expected to couple gravitationally and can therefore leave imprints in the GW background. 

All of this is especially exciting in light of current and upcoming GW experiments. The first GWs were only recently detected in 2015 \cite{LIGOScientific:2016aoc}, and current detectors do not have the required sensitivity or correct frequency range to probe most early Universe phenomena.\footnote{Existing pulsar timing arrays (PTAs) can search for phase transitions around the comparatively low QCD scale \cite{EPTA:2023fyk,Reardon:2023gzh,NANOGrav:2023gor,Xu:2023wog}; see~\Cref{sec: recent results}.} However, future experiments have the potential to test a wide range of early-Universe scenarios. Experiments such as LISA \cite{LISA:2024hlh} will be sensitive to stochastic GW backgrounds generated by e.g. cosmological first-order phase transitions occurring around the electroweak (EW) scale, opening a new observational window into beyond the SM (BSM) physics.\footnote{Although the pure SM only predicts a crossover transition, many extensions of the SM exhibit a rich phase structure with first-order phase transitions that can source GWs. }
\begin{figure}[t!]
    \centering
    \includegraphics[width=0.9\linewidth]{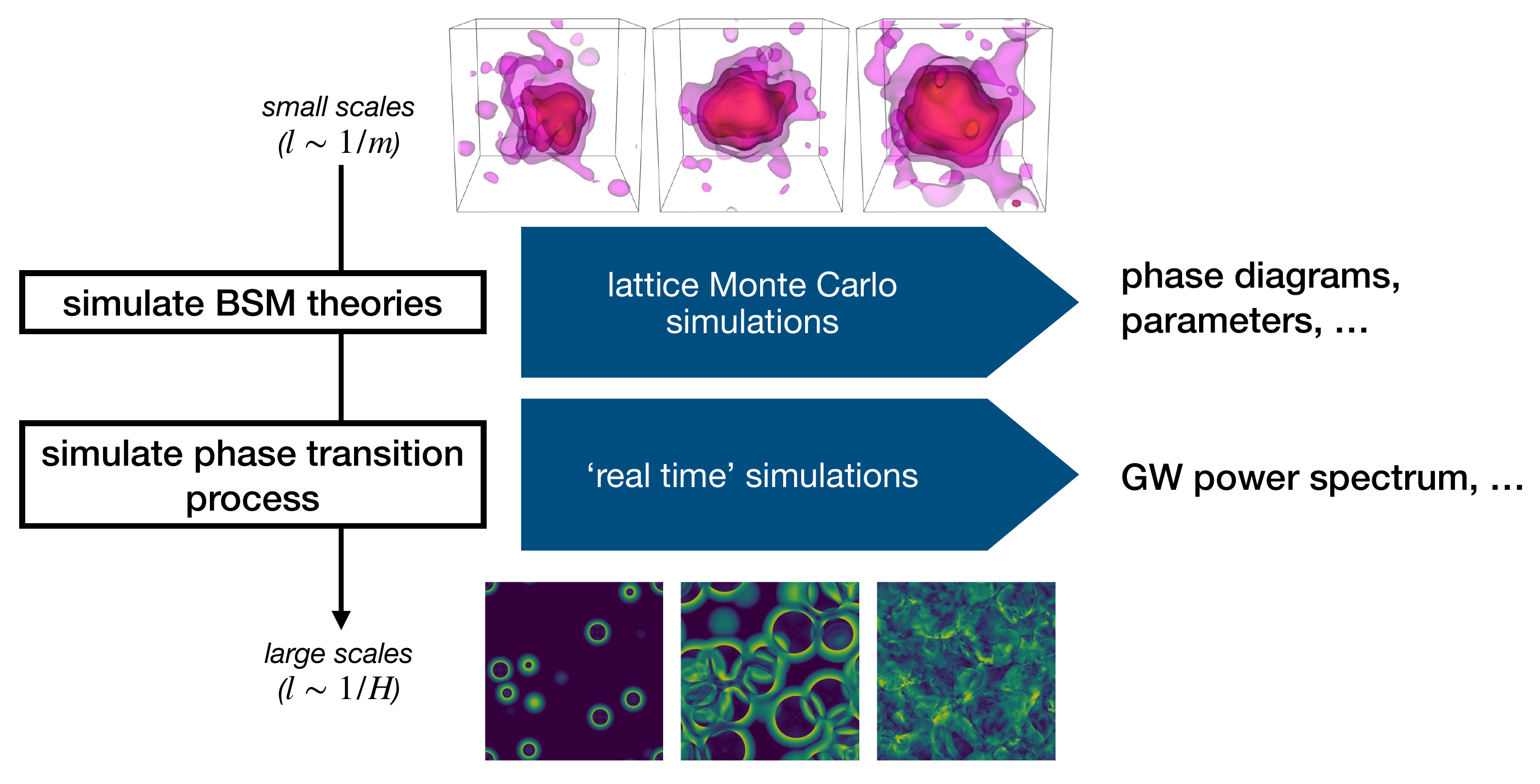}
    \caption{Illustration of the types of simulations used to compute phase transition parameters. The figure on top shows Monte Carlo simulations from Ref.~\cite{Rummukainen:2026etj}, while the bottom shows ``real-time'' simulation snapshots from Refs.~\cite{Correia:2025qif,correia_2025_15481610}.}
    \label{fig:typesOfSimulations}
\end{figure}

Importantly, making precise predictions for gravitational wave signals from such cosmological phase transitions requires numerical simulations. While analytic and perturbative approaches provide valuable qualitative insight and scaling relations, they are insufficient to capture the full dynamics of the system. The evolution of the phase transition involves highly nonlinear processes, including bubble nucleation, collisions, and the subsequent generation of bulk fluid motion, shocks, and turbulence in the plasma. Moreover, GWs are sourced by the anisotropic stress of the combined scalar field-fluid system, whose behavior depends sensitively on the interplay between microscopic physics (such as the effective potential and particle interactions) and macroscopic fluid dynamics. Perturbative calculations often fail or become unreliable in this context, particularly due to infrared effects and the breakdown of weak-coupling expansions near the phase transition. Numerical simulations, both for studying the equilibrium properties of the phase transition as well as the coupled field and hydrodynamic equations in real-time, are therefore essential to accurately describe the system of interest. Moreover, simulations are also essential for assessing the detectability of these signals in realistic experimental setups.

The goal of these lecture notes is to provide a self-contained introduction to the study of GWs from primordial sources, with a particular focus on first-order phase transitions in the early Universe and the role of numerical simulations in making corresponding quantitative predictions. These notes aim to bridge the gap between theoretical concepts and practical tools by explaining how equilibrium lattice simulations and real-time hydrodynamic simulations can be used to extract key quantities, such as the nucleation rate, latent heat, surface tension, and gravitational wave spectra, as illustrated in~\Cref{fig:typesOfSimulations}. In doing so, they provide a useful framework that allows connecting microscopic particle physics models to observable signals in current and future GW experiments.

These notes are organized as follows. In~\Cref{sec:PTprimer}, we introduce the basic physics of cosmological first-order phase transitions and identify the quantities required to characterize their dynamics based on lattice simulations. In~\Cref{sec: PTs with lattice Monte Carlo}, we describe the construction of three-dimensional effective theories suitable for lattice simulations and outline numerical, Monte Carlo-based methods for determining both the thermodynamic parameters of the phase transition and the nucleation rate. In~\Cref{sec: PTs real-time}, we move beyond equilibrium and discuss real-time simulations of bubble-wall expansion and the interaction between scalar fields and the surrounding plasma, which generates bulk fluid motion and GWs. In~\Cref{sec: GWs with LISA}, we review how to observe GWs from primordial phase transitions today, with particular emphasis on the LISA mission, while in~\Cref{sec: recent results} we discuss recent developments concerning the effects of nonlinear dynamics and strong phase transitions on GW production. We summarize the main points in~\Cref{sec: summary}. Finally, the appendices contain additional technical material and hands-on worksheets illustrating the numerical methods discussed throughout the notes.
\begin{figure}[t!]
    \centering
    \includegraphics[width=0.9\linewidth]{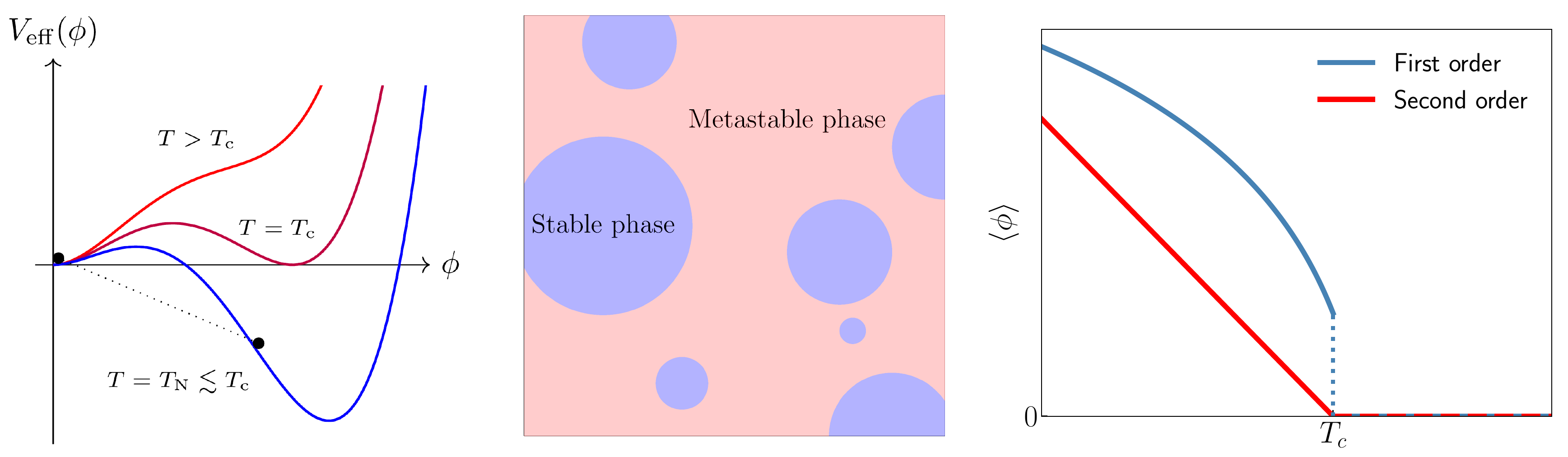}
    \caption{\textit{Left:} Evolution of the scalar potential in a first-order phase transition. \textit{Middle:} Bubbles of the true vacuum forming in the early Universe. \textit{Right:} The evolution of the order parameter during a first- or second-order phase transition.}
    \label{fig:PT types}
\end{figure}
%
%%%%%%%%%%%%%%%%%%%%%%%%%%%%%%%%%%%%%%%%%%%%%%%%%%%%%%%%
%%%%%%%%%%%%%%%%%%%%%%%%%%%%%%%%%%%%%%%%%%%%%%%%%%%%%%%%
%
\section{Phase transitions - a primer}\label{sec:PTprimer}
Phase transitions are ubiquitous in nature, with familiar examples including the phase transitions of water. A phase transition corresponds to a change in the thermodynamic properties of a system, which can often be characterized by an appropriate \textit{order parameter}, that distinguishes the two phases and is ideally zero in one phase and nonzero in the other, e.g. the vacuum expectation value $\langle \phi \rangle$ of a scalar field. One possible classification of phase transitions into different types is based on the behavior of this order parameter~\cite{BinderRepProgPhys}, as shown in the rightmost panel of~\Cref{fig:PT types}. In a \textit{crossover}, both the order parameter and its derivatives vary smoothly, while in a \textit{second-order} phase transition, the order parameter also changes continuously, but its derivative is discontinuous. Finally, in a \textit{first-order} phase transition, the order parameter changes discontinuously, and the transition proceeds through the nucleation and expansion of bubbles of the new phase within the old one, as depicted in the middle panel of~\Cref{fig:PT types}.

\begin{figure}[t!]
    \centering
    \includegraphics[width=0.9\linewidth]{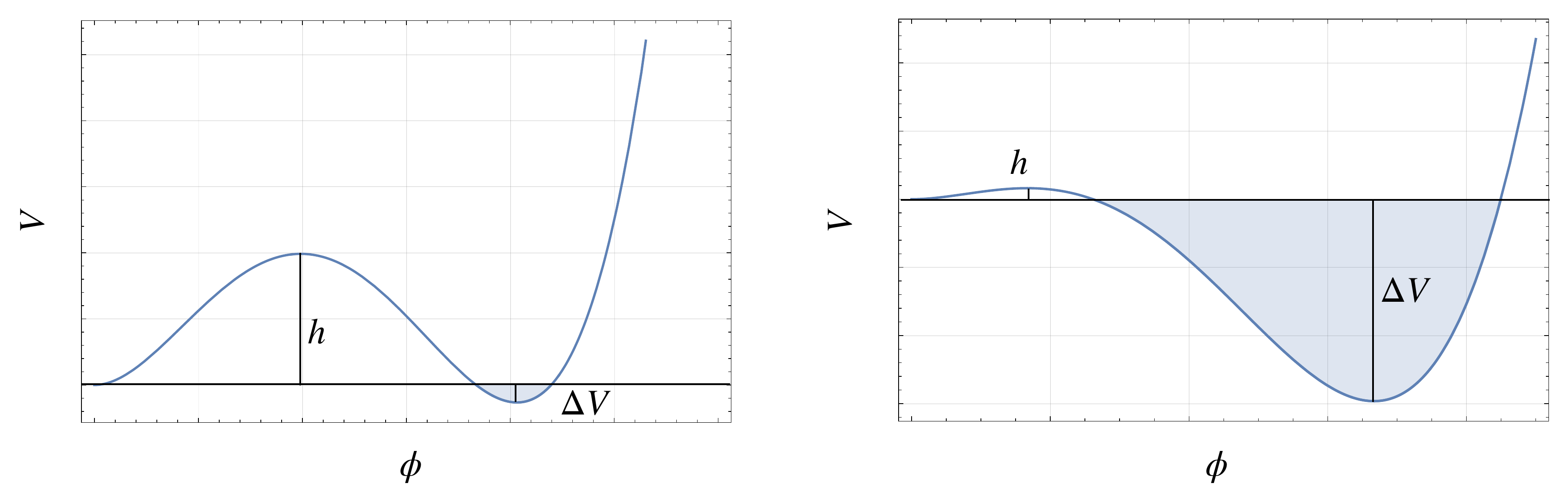}
    \caption{Illustration of scenarios with different levels of supercooling. $\Delta V$ denotes the depth of the potential and $h$ the height of the barrier. \textit{Left}: When the potential is shallow compared to the barrier height, there is little supercooling, and only a comparably small range of field values $\phi$ exists that are energetically favorable when tunneling. The field jumps almost directly to the global minimum, which leads to a thin bubble wall. \textit{Right}: When the potential is deep compared to the barrier height, the phase transition is strongly supercooled, with a large range of field values $\phi$ that are energetically favorable when tunneling. The field might tunnel to $\phi \ll \phi_\text{min}$ and then roll down to the true minimum, leading to a thicker bubble wall.}
    \label{fig:thickThinWall}
\end{figure}

These bubbles interpolate between the false vacuum (metastable phase) and the true vacuum (stable phase), and their properties depend on the structure of the scalar potential~\cite{Linde:1981zj}. In particular, one can distinguish between thin-wall and thick-wall bubbles.
In the case that the potential difference $\Delta V$ is much smaller than the barrier height $h$, termed the thin-wall limit, the bubble solution tends to a hyperbolic tangent $\tanh$ function, resembling a kink. On the other hand, in the thick-wall regime, obtained when $\Delta V\gg h$, the field instead first tunnels to a value $\phi_t$ smaller than the true minimum $ \langle \phi \rangle_{\text{min}}$ and then it rolls down to the true minimum as the bubble grows. In this case, the bubble profile must in general be found numerically (see e.g. Ref.~\cite{Wainwright:2011kj}), but qualitatively it will have a more rounded shape than the $\tanh$ of the thin-wall limit. An illustration of these two regimes is shown in~\Cref{fig:thickThinWall}.

In cosmology, one is often interested in phase transitions that occur as the Universe cools during its expansion. For simplicity, such transitions are usually modeled using a single scalar field $\phi$, and for most physically relevant cases thermal fluctuations dominate over quantum fluctuations. 

\pagebreak
In the following, focus will be drawn to this type of thermal phase transition, where the evolution proceeds as follows:
\begin{enumerate}
    \item Thermal corrections to the effective potential tend to restore symmetries at high temperatures, so that the system initially resides in a symmetric phase with a single minimum at $\phi = 0$.
    \item As the temperature decreases, the zero-temperature structure of the potential becomes increasingly important, and a second minimum may emerge.
    \item  At the critical temperature $T_c$, the two minima become degenerate, and in the case of a first-order transition, they are separated by a potential barrier, as depicted in the left panel of~\Cref{fig:PT types}.
    \item Below $T_c$, the broken-phase minimum becomes energetically favored.
    \item At the nucleation temperature $T_n \lesssim T_c$, bubbles of the new phase begin to form and expand.
    \item At the percolation temperature $T_p$ the bubbles start to join up, which happens when around $30\%$ of the Universe is filled with the new phase.\footnote{In cosmology, percolation is defined as having a connected cluster of bubbles spanning the Universe, which is found to occur when about $30\%$ of the Universe is in the true vacuum; see e.g. Ref.~\cite{Shante01051971} for an overview on percolation or Ref.~\cite{Athron:2023xlk} for a discussion in the context of phase transitions.} 
\end{enumerate}  
Some authors also define `completion' temperatures $T_e$ or $T_f$ corresponding  to when fractions $1-1/e \approx 0.63$ or $\epsilon \ll 1$ of the universe is in the new phase.

During the transition, latent heat is released into the surrounding plasma, driving the expansion of the bubble walls. These walls propagate with a velocity $v_w$ and are accompanied by reaction fronts in the plasma, whose strengths are characterized by a dimensionless parameter $\alpha$. The nucleation process occurs on a characteristic timescale $\beta^{-1}$, which determines how rapidly the transition completes. A summary of the typical phase transition parameters can be found in~\Cref{tab:PTparameters} and a ``complete'' phase transition dictionary can be found in \appref{app:PTdict}.

\begin{figure}[t!]
    \centering
    \includegraphics[width=0.7\linewidth]{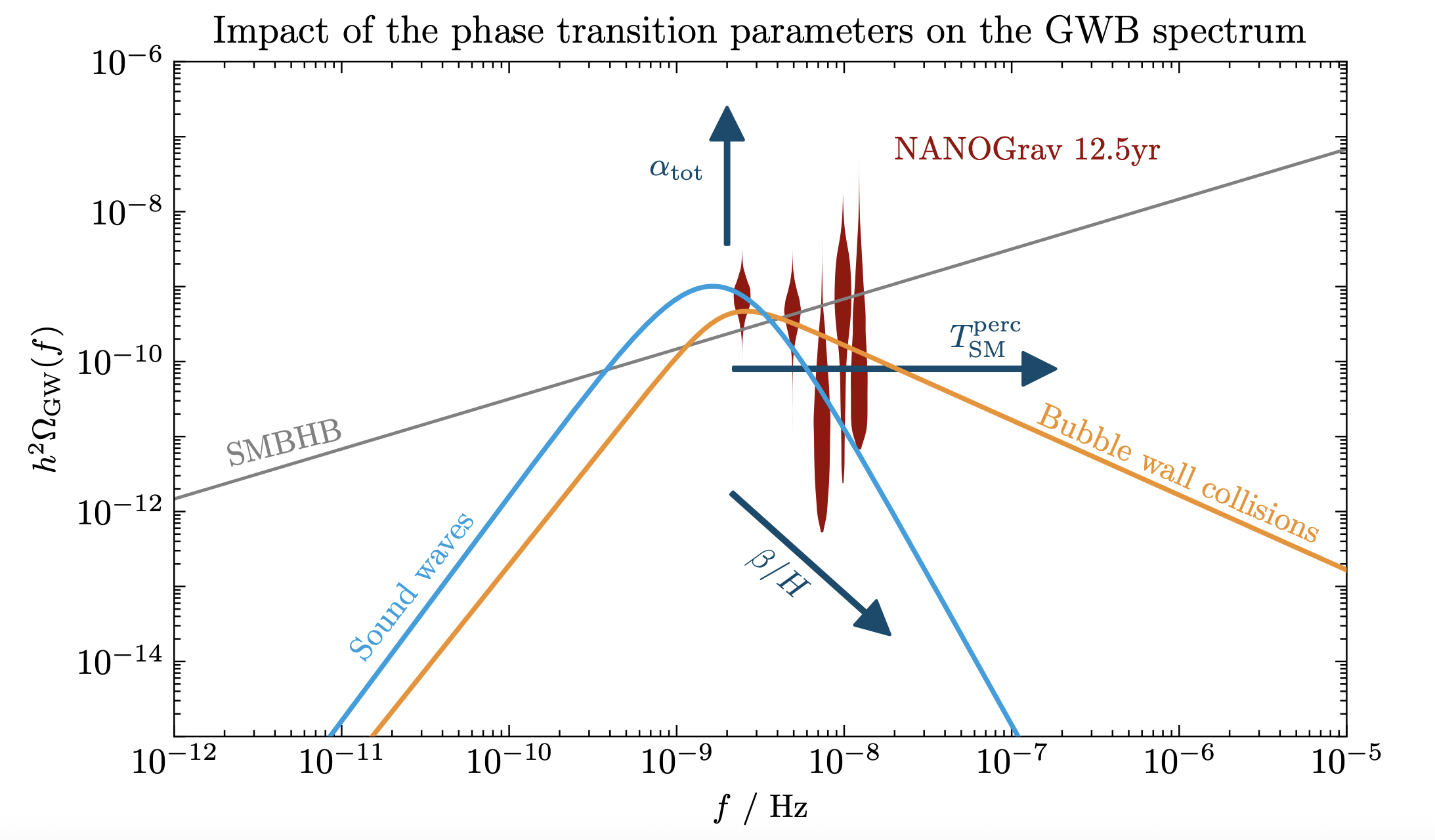}
    \caption{Dependence of the GW spectrum on PT parameters ($\alpha$, $T_p$ and $\beta$), from Ref.\,\cite{Bringmann:2023opz} -- a paper investigating whether the pulsar timing array signal can be in part explained by a first-order phase transition. In addition to typical spectra for a supermassive black hole background (SMBHB) and two simple models of gravitational waves from phase transitions (`sound waves' and `bubble wall collisions'), the figure includes a violin plot of the NANOGrav 12.5 year data set for a free spectral process (a similar plot using the updated NANOGrav 15 year data set can be found in Ref.~\cite{NANOGrav:2023gor}).}
    \label{fig:impactParGW}
\end{figure}

The dynamics following a first-order phase transition can source gravitational waves (GWs) through several mechanisms, most notably the collision of expanding bubbles, the subsequent propagation of overlapping sound waves in the plasma, and the formation of shocks and turbulent plasma flows. The resulting GW signal depends sensitively on the parameters of the phase transition, as shown in \Cref{fig:impactParGW}. In particular, the percolation temperature $T_p$ generally determines the characteristic frequency scale\footnote{It is widely accepted best practice to use $T_p$ here~\cite{Athron:2023xlk}, although $T_n$ is also commonly used.}, where earlier transitions (higher $T_p$) correspond to higher present-day frequencies. This is because although the GW signal has more time to redshift, the smaller horizon size at formation ($f_\textrm{initial} \propto 1/H_\ast^{-1}\propto T^2$ in radiation domination) wins against the dilution due to redshifting ($\propto 1/T$); see the discussion around~\cref{eq:GWfreq0} for more details. The inverse duration parameter $\beta$ affects both the amplitude and peak frequency of the signal, with transitions which take longer to complete (smaller $\beta$) generally leading to larger amplitudes and lower peak frequencies. Finally, the strength parameter $\alpha$ determines how much energy is available to source GWs, with stronger transitions producing larger signals. 

Recent observations from NANOGrav~\cite{NANOGrav:2023gor} and the other pulsar timing array collaborations~\cite{EPTA:2023fyk,Xu:2023wog,Reardon:2023gzh} have provided evidence for the existence of a stochastic GW background (again see~\Cref{fig:impactParGW}). While astrophysical sources such as supermassive black hole binaries are viable explanations, cosmological sources like first-order phase transitions remain an intriguing possibility~\cite{NANOGrav:2023hvm} (see also~\Cref{sec: recent results} for recent work on this). Each source predicts a characteristic GW spectrum, and in the case of phase transitions, this spectrum is directly determined by the parameters described above.

It is important to note that within the SM itself, the known phase transitions, the electroweak phase transition (EWPT) and the QCD phase transition (QCDPT), are not first-order, but rather crossovers\footnote{A crossover is, strictly speaking, not even a phase transition -- the phases are `analytically connected', i.e. the order parameter is an analytic function of temperature.}, and, consequently, do not produce strong GW signals~\cite{Ghiglieri:2015nfa}. That the EWPT is indeed a crossover is a nontrivial result that followed from nonperturbative studies carried out in the 1990s, which established that the nature of the transition depends sensitively on the Higgs boson mass~\cite{Kajantie:1995kf, Gurtler:1997hr,Csikor:1998eu}. In particular, for Higgs masses below approximately $75\,\mathrm{GeV}$, the EWPT would have been first-order. However, the experimentally measured Higgs mass of $125\,\mathrm{GeV}$ places the SM unequivocally in the crossover regime. 

Beyond their GW signatures, first-order phase transitions in the early Universe can also play an important role in particle cosmology. Since these transitions proceed through bubble nucleation, they inherently involve a departure from thermal equilibrium, which can have significant consequences for phenomena such as the generation of the baryon asymmetry of the Universe. More specifically, an out-of-equilibrium period corresponds to one of the three Sakharov conditions~\cite{Sakharov:1967dj} that need to be satisfied for successful baryogenesis (see e.g. Ref.~\cite{vandeVis:2025efm} for a recent review). First-order phase transitions can also act as crucial indirect probes of new physics, as the particles responsible for modifying the phase transition dynamics may be too heavy or too weakly coupled to be directly detected in collider experiments. This is especially relevant for dark sectors, where interactions with the SM are expected to be extremely suppressed. GW observations, therefore, offer a complementary avenue to test these scenarios.

To fully characterize the out-of-equilibrium dynamics of a first-order phase transition and the associated GW production, the following key quantities must be determined\footnote{These ingredients perhaps first appeared in a single list in Ref.~\cite{Kamionkowski:1993fg}.} (see also~\Cref{tab:PTparameters}): 
\begin{enumerate}
    \item The critical temperature $T_c$, at which the two phases coexist.
    \item The phase transition strength $\alpha$, which measures the energy released during the transition (sometimes quoted as a latent heat $L$).
    \item The nucleation rate $\Gamma(T)$ (with corresponding nucleation and percolation temperatures $T_n$, $T_p$, and inverse phase transition duration $\beta/H$), which determines when bubbles of the new phase form. 
    \item The bubble wall velocity $v_w$, which controls the dynamics of bubble expansion and the efficiency of energy transfer to the plasma.
\end{enumerate}
\begin{table}[]
    \centering
    % would be nice to use tabularx here but it seems to clash with some other package
    \begin{tabular}{cp{3.8cm}cp{7cm}}
    \hline
    \hline
    parameter & description & & how is it calculated? \\
    \hline
    $T_n$ & nucleation temperature \newline (bubbles start forming) & \rdelim\}{3}[-5pt]{10pt} & \multirow[c]{3}{7cm}[-5pt]{Derived from the nucleation rate $\Gamma(T)$, which can be computed perturbatively, or on the lattice (see~\Cref{sec:nucleation_rate}). $\beta$ is defined in~\Cref{eq:beta_definition} and $T_n$ in~\Cref{eq:one_bubble_per_hubble}.} \\
    $\beta^{-1}$ & characteristic time scale \newline of bubble nucleation & &  \\    
    $v_\mathrm{w}$ & bubble wall velocity & & Can be obtained by solving the coupled scalar field equation of motion and Boltzmann equations (\Cref{sec:wall_velocities}), e.g. with existing packages such as WallGo~\cite{Ekstedt:2024fyq}. \\
    $\alpha$ & phase transition strength & & Usually defined in terms of the trace anomaly difference (\Cref{eq:alpha_theta}), which can be computed nonperturbatively, see~\Cref{sec:latent_heat_and_trace_anomaly}. \\
    \hline
    \hline
\end{tabular}
    \caption{Key parameters that enter into modelling of the nonequilibrium phase transition dynamics, and how they can be calculated. While the nucleation temperature is mentioned here, it may be more appropriate to compute the percolation or completion temperatures from $\Gamma(T)$ and $v_\mathrm{w}$.}
    \label{tab:PTparameters}
\end{table}

\paragraph{Summary.} A cosmological first-order phase transition, which can be parametrized by the quantities specified in~\Cref{tab:PTparameters}, proceeds through the nucleation, expansion, and eventual collision of bubbles of the stable phase within the metastable background. The dynamics of this process depend on both the equilibrium properties of the underlying theory and its out-of-equilibrium evolution, and can generate bulk motion in the surrounding plasma that sources a stochastic GW background. Predicting this signal therefore requires determining the characteristic scales, strength, and dynamics of the transition. In the following sections, we explain how these quantities can be obtained using equilibrium lattice methods and real-time simulations. 
%
%%%%%%%%%%%%%%%%%%%%%%%%%%%%%%%%%%%%%%%%%%%%%%%%%%%%%%%%
%%%%%%%%%%%%%%%%%%%%%%%%%%%%%%%%%%%%%%%%%%%%%%%%%%%%%%%%
%
\section{Simulating phase transitions on the lattice}\label{sec: PTs with lattice Monte Carlo}
The purpose of this section is to introduce the lattice methods that allow for a nonperturbative description of cosmological phase transitions. The basic strategy is to separate the long-distance degrees of freedom that govern the transition from the shorter-distance physics, formulate an effective theory for these modes, and study it numerically on a finite lattice. We will first explain how the relevant three-dimensional theory is constructed and discretized, before introducing Monte Carlo techniques for sampling its equilibrium configurations. We will then show how the resulting probability distributions can be used to locate the critical point and determine the thermodynamic properties of the transition. Finally, we discuss how this framework can be extended to estimate the bubble nucleation rate, thereby connecting the equilibrium description to the onset of the cosmological transition.
%
%%%%%%%%%%%%%%%%%%%%%%%%%%%%%%%%%%%%%%%%%%%%%%%%%%%%%%%%
%
\subsection{Dimensional reduction and 3D lattice simulations}
Thermal field theory provides a natural framework to describe systems at finite temperature by formulating the theory in Euclidean spacetime, where the time direction is compactified with period given by the inverse temperature. At high temperatures, the system exhibits a separation of scales, where the dynamics of processes occurring at distances $\Delta x \gg 1/T$ effectively becomes insensitive to the compact time direction. Thus, from the point of view of long-distance (infrared) physics, the system behaves as a three-dimensional, static theory~\cite{Ginsparg:1980ef}.

\begin{figure}[t!]
    \centering
    \includegraphics[width=0.99\linewidth]{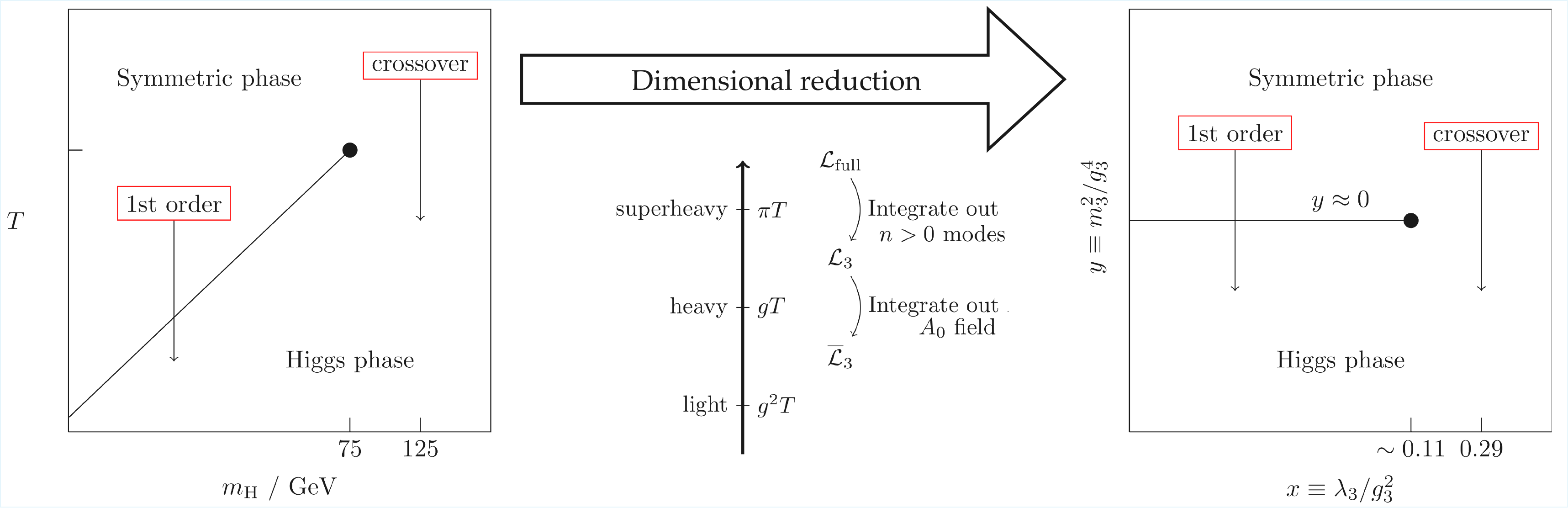}
    \caption{Illustration of dimensional reduction in the SM (see main text for details). The hierarchy sketch is from Ref.~\cite{Niemi:2018asa}.}
    \label{fig:Dim red}
\end{figure}

This observation forms the basis of \textit{dimensional reduction}, where an effective three-dimensional theory is constructed by systematically integrating out the heavy modes of the original four-dimensional theory (see Ref.~\cite{Kajantie:1995dw} for a thorough treatment). In particular, one integrates out the nonzero \textit{Matsubara modes}, whose characteristic energies are $E \sim n\pi T$ with $n \geq 1$. In addition, the temporal components of gauge fields acquire a Debye mass of order $gT$ and can also be integrated out. The remaining light degrees of freedom, such as scalar fields and the spatial components of gauge fields, have typical energy scales of order $g^2 T$ and are retained in the effective theory. This procedure is portrayed in~\Cref{fig:Dim red} using the SM phase diagram as an example, and below we apply the principle to a toy example for illustration.

From a practical standpoint, the resulting hierarchy of scales allows for a controlled approximation where the heavy modes are integrated out analytically using perturbation theory, while the light modes, whose dynamics are dominated by infrared effects, are treated non-perturbatively on the lattice~\cite{Farakos:1994xh,Kajantie:1995dw,Kajantie:1995kf}. This is particularly important because perturbation theory often breaks down in the infrared when there are light modes, leading to poor convergence or even qualitatively incorrect results.

When constructing the effective theory, it is essential to correctly account for the influence of the heavy modes on low-energy observables. This is achieved through a matching procedure, in which Green's functions in the full and effective theories are required to agree up to a given order in perturbation theory. Since the infrared problems arise only from the propagation of light modes, this matching can be consistently performed within perturbation theory. The resulting three-dimensional effective theories can then be studied using lattice simulations. An important advantage of this approach is that different four-dimensional theories can map onto the same class of three-dimensional effective models, allowing results to be reused across different scenarios. In practice, this provides a powerful and flexible framework for studying phase transitions in a wide range of models, including many extensions of the SM. Furthermore, the matching can be performed algorithmically by the package \texttt{DRalgo}~\cite{Ekstedt:2022bff}.

Purely perturbative studies of phase transitions,\footnote{See for details on calculating the finite-$T$ effective potential perturbatively, e.g. the lecture notes by Mariano Quiros \cite{Quiros:1999jp}.} particularly in BSM settings, can be unreliable. At high temperatures, perturbative expansions are typically organized in terms of an effective expansion parameter of the form $\lambda T / m$, where $\lambda$ is the quartic coupling and $m$ is the effective mass of the scalar field. However, near a phase transition, it is often the case that the effective mass becomes parametrically small, $m \ll T$, due to cancellations between tree-level contributions and thermal corrections. As a result, the expansion parameter becomes large, and perturbation theory breaks down or converges very slowly. It is not uncommon for perturbative calculations to differ from nonperturbative lattice results at the level of $\mathcal{O}(10\%)$ or more, see e.g. Ref.~\cite{Niemi:2020hto}, and in some cases even qualitatively. A well-known example of infrared sensitivity arises in non-Abelian gauge theories, where gauge bosons are perturbatively massless in the symmetric phase. This leads to severe infrared divergences that render perturbative methods inadequate. In such cases, lattice simulations provide an essential tool for reliably studying phenomena such as confinement and phase transitions.
\subsubsection{Toy example}
\begin{figure}[t!]
    \centering
    \includegraphics[width=0.49\linewidth]{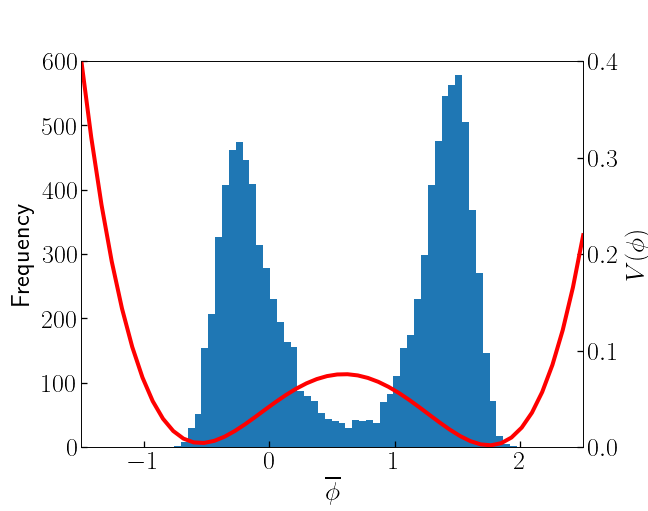}
    \includegraphics[width=0.49\linewidth]{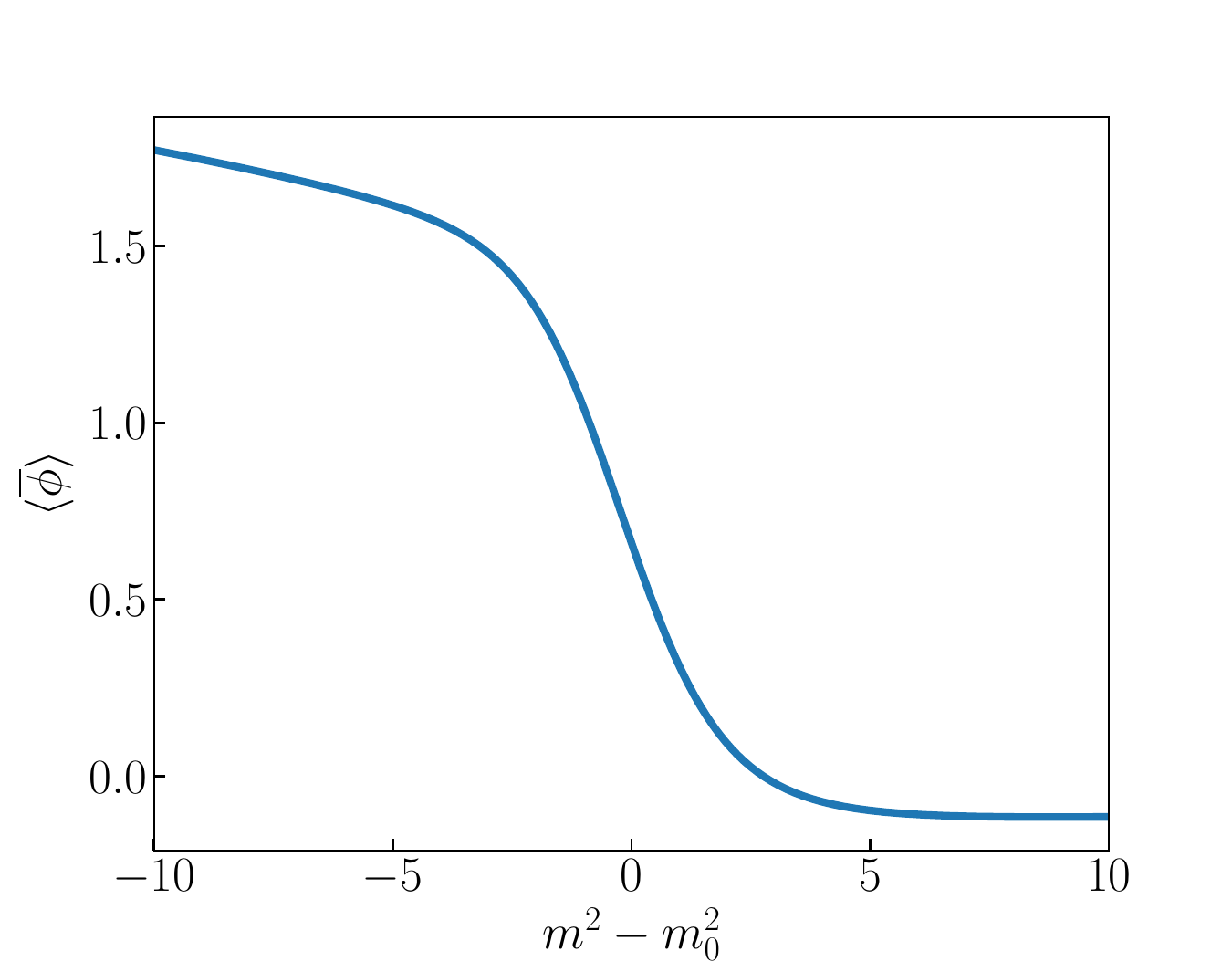}
    \caption{\textit{Left:} the histogram shows the frequency with which the order parameter $\bar\phi$ is realized within the generated configurations. The red line displays the scalar potential. \textit{Right:} order parameter as a function of different bare mass parameters, obtained from the simulations generated for $m_0^2$ via reweighting. We note that the change in the order parameter becomes sharper if the lattice volume is increased. The diagrams were obtained using the worksheets in \appref{app:worksheet1}. }
    \label{fig:WS1}
\end{figure}
To illustrate the ideas behind dimensional reduction, let us consider a simple scalar $\phi^4$ theory\footnote{Despite its simplicity, this model captures many of the essential features relevant for more realistic theories. If we coupled it to the SM, it could be a DM candidate, for example.} at finite temperature, with Lagrangian density (see e.g. Ref.~\cite{Gould:2021dzl} for further details)
\begin{equation}
\mathcal{L}=\frac{1}{2}(\partial_\mu\phi)^2-V(\phi)\,,\end{equation}
and bare scalar potential
\begin{equation}
\label{eq:potentialToyExample}
V(\phi)=\sigma\phi+\frac{1}{2}m^2\phi^2+\frac{1}{3!}g\phi^3+\frac{1}{4!}\lambda\phi^4\,.
\end{equation}
As explained above, to deal with the infrared problem, one can implement high-temperature dimensional reduction based on an effective three-dimensional theory with Lagrangian density
\begin{equation}
\mathcal{L}_3=\frac{1}{2}(\partial_i\phi_3)^2-V_3(\phi_3)\,,
\end{equation}
with scalar potential
\begin{equation}
V_3(\phi_3)=\sigma_3\phi_3+\frac{1}{2}m_3^2\phi_3^2+\frac{1}{3!}g_3\phi_3^3+\frac{1}{4!}\lambda_3\phi_3^4\,,
\end{equation}
which captures the long-distance physics of the original four-dimensional theory. The parameters $\sigma_3, m_3^2, g_3$ and $\lambda_3$ are determined via matching with the 4D model as
\begin{align}
    \sigma_3(T) & = \frac{\sigma}{\sqrt{T}} + \frac{g T^{3/2}}{24}\,, \\
    m_3^2 (T) & = m^2 + \frac{\lambda T^2}{24}\,, \\
    g_3(T) & = \sqrt{T}g\,, \\
    \lambda_3 (T) & = T \lambda \, ,
\end{align}
which is done by computing the correlation functions in both models, and comparing them for momenta $p\sim\sqrt{\lambda} T$ (see for details the so-called ``generic rules'' paper~\cite{Kajantie:1995dw}). A worksheet based on this model is described in~\appref{app:worksheet1}, where, among other things, the corresponding transition probability histogram and order parameter are computed, resulting in plots such as the ones shown in~\Cref{fig:WS1} which will be explained below in more detail.

\paragraph{Summary.} Dimensional reduction separates the perturbative short-distance physics associated with the thermal scale from the infrared dynamics governing the phase transition. Integrating out the heavy thermal modes produces a three-dimensional effective theory whose parameters are fixed by matching to the original four-dimensional theory. The remaining light degrees of freedom can then be treated nonperturbatively on the lattice, providing a controlled framework for studying thermal phase transitions even when ordinary perturbation theory becomes unreliable.
%%%%%%%%%%%%%%%%%%%%%%%%%%%%%%%%%%%%%%%%%%%%%%%%%%%%%%%%
%
\subsection{Setting up the lattice}\label{sec:setting up the lattice}
\begin{figure}[t!]
\includegraphics[width=0.99\linewidth]{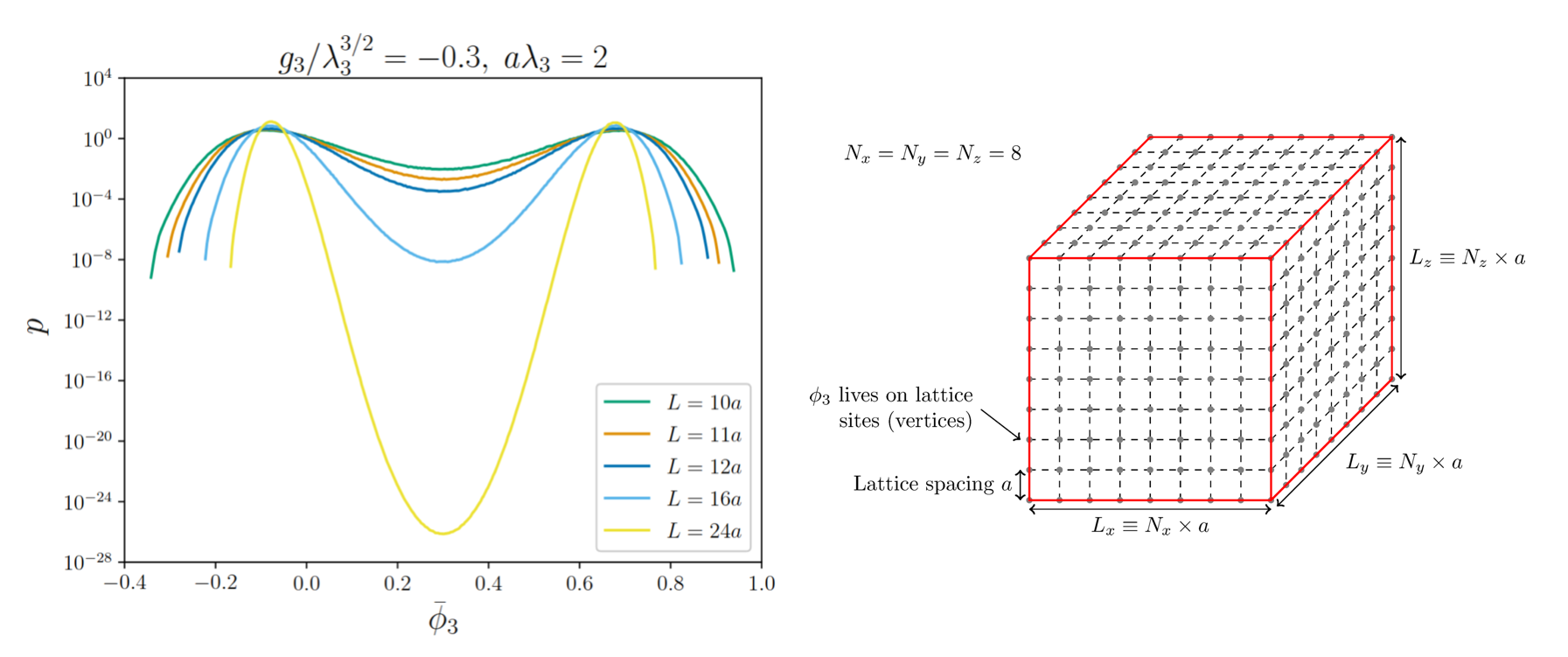}
    \caption{\textit{Left: } Probability distribution at the critical temperature for varying lattice volume, obtained from Ref.~\cite{Gould:2021dzl}, showing that the probability density falls exponentially with volume. Intuitively, the distribution follows the shape of the inverted scalar potential. \textit{Right:} Lattice setup.}
    \label{fig:Lattice}
\end{figure}

Once the effective three-dimensional Lagrangian has been constructed, featuring parameters expressed in terms of the original four-dimensional couplings and the temperature, the next step is to discretize the theory in order to perform lattice simulations. This involves replacing the continuum fields and derivatives by their lattice counterparts, leading to a discretized version of the Euclidean Lagrangian density defined on a finite grid of points as 
\begin{equation}
    \mathcal{L}_{3,\text{lat}}(\mathbf{x})= \frac{1}{2a^2} \sum_{i} \left[\phi_3(\mathbf{x} + \hat{\imath}) - \phi_3(\mathbf{x})\right]^2 + V_{3,\text{lat}}[\phi_3(\mathbf{x})]\,,
\end{equation}
where 
\begin{equation}
     V_{3,\text{lat}}[\phi_3(\mathbf{x})] =  \sigma_{3,\text{lat}} \phi_3(\mathbf{x}) + \frac{1}{2}  m_{3,\text{lat}}^2 \phi_3(\mathbf{x})^2 + \frac{1}{3!} g_3 \phi_3(\mathbf{x})^3 + \frac{1}{4!} \lambda_3 \phi_3 (\mathbf(x))^4 \,.
\end{equation}
To this end, consider a lattice with volume $V = L_x \times L_y \times L_z$, discretized into $N = N_x \times N_y \times N_z$ sites with lattice spacing $a$, such that $L_i = N_i a$, as shown in the right panel of~\Cref{fig:Lattice}. Physical observables are obtained in the continuum and infinite-volume limits, which formally correspond to taking $a \to 0$ and $L_i \to \infty$. In practice, however, the lattice simulations are performed with a fixed value of $a$ but different values of $V$, and then extrapolated numerically to $V\rightarrow \infty$ followed by taking the limit $a \rightarrow 0$. However it is often sufficient to fix $V$ and check that there is no strong dependence on changes in $a$. Also, since the underlying physical system is translation-invariant, periodic boundary conditions are typically imposed on the lattice. This choice minimizes boundary effects and allows for an efficient numerical implementation.

An important step when setting up the lattice simulation is the matching between the lattice theory and the continuum theory. The three-dimensional continuum theory must be renormalized in order to yield physical observables, usually implementing the $\overline{\text{MS}}$ scheme. On the lattice, however, there is an intrinsic ultraviolet cutoff set by the lattice spacing, $\Lambda \sim 1/a$. Because the renormalization procedures differ between the continuum and lattice formulations, one must relate the parameters of the two descriptions through a matching procedure~\cite{Farakos:1994xh,Laine:1995np}. This is achieved by computing a suitable observable in both theories and requiring that they agree. As a result, one obtains relations between the renormalized couplings of the continuum theory and the bare parameters of the lattice theory, ensuring that physical observables are correctly reproduced in the continuum limit.

In addition, care must be taken to control discretization errors by properly extrapolating to $a\to0$, and finite-volume effects, by ensuring the box is large compared to relevant physical scales such as the correlation length (or bubble size, when studying nucleation). This creates a tension where the lattice spacing must be small to capture short-distance physics, while the overall volume must be large to describe macroscopic structures like bubbles. In practice, this severely limits the accessible lattice sizes, especially for multi-canonical simulations, to be introduced in the next section, which are computationally expensive and difficult to parallelize due to their inherently nonlocal weighting. Also, standard techniques such as adaptive grids are usually not suitable in the context of lattice field theory, since maintaining translational invariance is crucial for correctly reproducing the underlying quantum field theory and introducing a nonuniform lattice complicates the extraction of observables. Moreover, the mapping between continuum theories and their lattice discretizations relies on well-defined relations that assume a uniform lattice spacing, so modifying the grid would make this matching highly nontrivial.
\paragraph{Summary.} The full construction proceeds in two steps. First, dimensional reduction relates the parameters of the original four-dimensional theory to those of the three-dimensional continuum effective theory, including temperature dependence implicitly. Second, lattice-continuum matching connects the renormalized parameters of the continuum theory to the bare lattice parameters, introducing dependence on the lattice spacing. Together, these steps provide a systematic framework for studying phase transitions nonperturbatively using lattice simulations.

%%%%%%%%%%%%%%%%%%%%%%%%%%%%%%%%%%%%%%%%%%%%%%%%%%%%%%%%
%
\subsection{Monte Carlo methods}\label{sec: Monte Carlo}
Having constructed and discretized the three-dimensional effective theory, the next step is to extract physical information from it. This requires exploring the space of possible lattice field configurations and determining how frequently each configuration occurs in thermal equilibrium. Since an exhaustive exploration of this high-dimensional space is impossible, lattice calculations rely on Monte Carlo methods to generate a representative statistical ensemble.

The computation of physical observables in lattice field theory requires evaluating expectation values of the form
\begin{equation}
    \langle \mathcal{O} \rangle=\frac{1}{Z}\int \mathcal{D}\phi \;\mathcal{O}[\phi]\,e^{-S_{\mathrm{lat}}[\phi]}\,,\qquad \mathrm{with}\qquad Z = \int \mathcal{D}\phi \; e^{-S_{\mathrm{lat}}[\phi]}\,,
\label{eq:Z}
\end{equation}
and where $S_{\mathrm{lat}}$ is the discretized Euclidean action and $\mathcal{O}(\phi)$ is an observable build from the scalar field $\phi$. These integrals are high-dimensional and cannot be computed directly. However, the integrand is typically strongly peaked around configurations that minimize the action, which motivates the use of importance sampling techniques.

With Monte Carlo methods, the strategy consists of sampling ensembles of field configurations $\{\phi_i\}$ with probability proportional to their Boltzmann weight $e^{-S_{\mathrm{lat}}[\phi_i]}/Z$. Observables are then estimated as averages over this ensemble,
\begin{equation}
\langle \mathcal{O} \rangle\simeq\frac{1}{N_{\mathrm{conf}}}\sum_i \mathcal{O}[\phi_i]\,,
\label{eq:observable}
\end{equation}
with $N_{\rm conf}$ the number of sampled configurations.\footnote{When computing errors in these estimates, it is important to take into account that the sequence $\{\mathcal{O}[\phi_i]\}$ will be autocorrelated.} Importantly, the partition function $Z$ need not be computed explicitly, as it cancels when using relative probabilities on which importance sampling is based.

A widely used method to generate these configurations is the \textit{Metropolis algorithm}~\cite{10.1063/1.1699114},\footnote{Although the algorithm is named after Nicholas Metropolis, two of the co-authors, Arianna W. Rosenbluth and Augusta H. Teller, are thought to have done much of the work~\cite{Gubernatis:2005zz}. It is reported that ``Arianna Rosenbluth `coded the algorithm up within the
limits imposed by machine capability' (likely
with Augusta Teller)'' (quoted in Ref.~\cite{2023NatRP...5..372G}); no mean feat on a 1950s computer.} which constructs a \textit{Markov chain} in configuration space. Starting from an initial configuration $\phi$, a new configuration $\phi'$ is proposed and accepted with probability
\begin{equation}
P = \min\left(1, e^{-\Delta S_{\mathrm{lat}}}\right)\,,
\label{eq:prob}
\end{equation}
where $\Delta S_{\mathrm{lat}} \equiv S_{\mathrm{lat}} [\phi'] - S_{\mathrm{lat}} [\phi]$ is the change in the action between the proposed and current configurations. This procedure ensures that configurations are sampled according to the desired Boltzmann distribution. The principle is intuitive: if the action is reduced, thus describing an energetically favorable scenario, the probability of accepting the configuration automatically becomes 1. If the action is increased, the probability of accepting the configuration becomes suppressed. Like this, the simulation is ``led'' towards sampling configurations around the classical solution more often.

\begin{figure}[t!]
    \centering
    \includegraphics[width=0.9\linewidth]{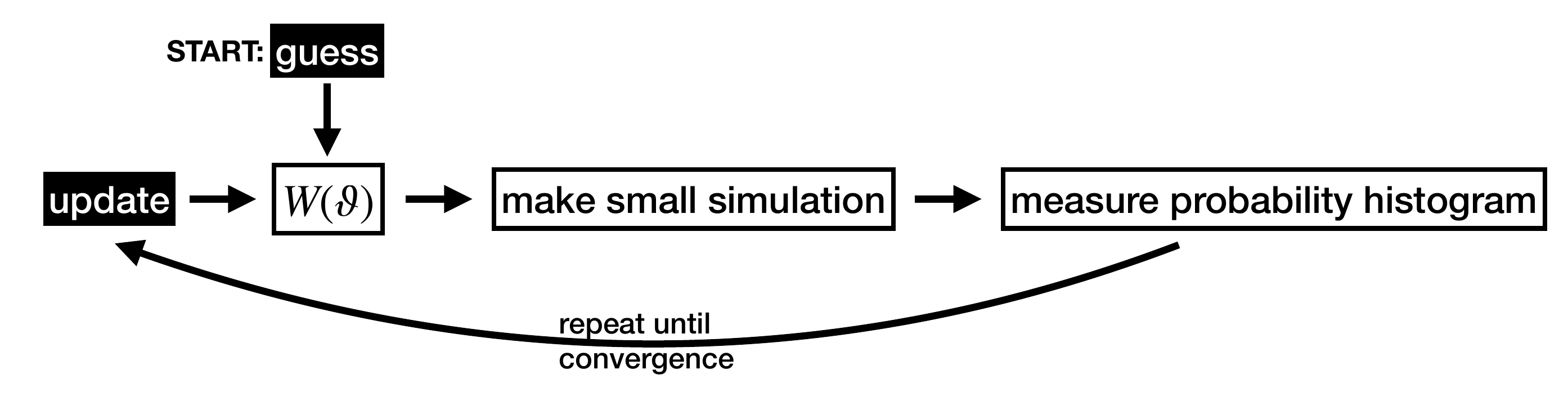}
    \caption{Schematic explanation of the principle behind multi-canonical methods.}
    \label{fig:multicanMethod}
\end{figure}

Near a first-order phase transition, Monte Carlo simulations face some challenges. At the critical temperature, configurations corresponding to intermediate values of the order parameter are exponentially suppressed with increasing volume~\cite{Gould:2021dzl}, as shown in the left panel of~\Cref{fig:Lattice}. As a result, the system may become trapped in one phase and fail to sample the other. This is problematic because the path integral receives contributions from configurations in both phases. To overcome this issue, one can employ \textit{multi-canonical methods}~\cite{Berg:1991cf}, in which the sampling weight is modified according to
\begin{equation}
\exp(-S_{\mathrm{lat}}[\phi])\to \exp(-S_{\mathrm{lat}}[\phi] + W(\vartheta))\,,
\end{equation}
where $W(\vartheta)$ is a weight function depending on an order parameter $\vartheta$. The goal is to enhance the probability of suppressed configurations and flatten the distribution of $\vartheta$. Ideally, one would choose $W(\vartheta) = -\log p_{\mathrm{can}}(\vartheta)$, where $p_{\mathrm{can}}$ is the canonical probability distribution, resulting in a flat histogram of measurements of $\vartheta$ (and then $W$ would be essentially the constrained free energy, see below). However, since $p_{\mathrm{can}}$ is not known a priori, $W(\vartheta)$ must be constructed iteratively. First, with an initial guess for $W(\vartheta)$, a small simulation is performed. Then, the resulting histogram $H(\vartheta)$ is measured and used to update $W(\vartheta)$ so that $H(\vartheta)$ is flattened. This step is repeated until convergence is reached as sketched in~\Cref{fig:multicanMethod}. To recover the canonical ensemble, the effect of $W(\vartheta)$ must then be removed by reweighting~\cite{PhysRevLett.61.2635}.

Reweighting methods are also useful for shortening computational times, since they allow estimating observables at nearby parameter values without the need of running new simulations (indeed, this was the original intended use in Ref.~\cite{PhysRevLett.61.2635}). This is particularly useful when varying parameters such as the temperature, which in the dimensionally reduced theory corresponds to changing the effective couplings. This technique is, however, limited by the fact that it can only be reliably applied to interpolate within regions of configuration space that have already been sampled, and cannot capture entirely new features that were not present in the original ensemble. For instance, a decrease in $\lambda_3$ might shift the minimum to larger field values not sampled by the original lattice simulation. Alternative update algorithms, such as overrelaxation methods (see Ref.~\cite{Fodor:1994ih} for an application in this context), can be combined with Metropolis updates to improve efficiency and reduce autocorrelations. Together, these techniques form a powerful toolkit for exploring the nonperturbative dynamics of phase transitions on the lattice.

\paragraph{Summary.} Monte Carlo methods allow expectation values and probability distributions to be estimated from a representative ensemble of lattice configurations. Standard importance sampling provides the basic framework, while multicanonical methods enable the simulation to probe the strongly suppressed configurations separating coexisting phases. Reweighting can then be used to explore nearby parameter values efficiently. These tools make it possible to reconstruct the order-parameter distribution across the transition, which will be used in the following section to locate the critical point.
%
%%%%%%%%%%%%%%%%%%%%%%%%%%%%%%%%%%%%%%%%%%%%%%%%%%%%%%%%
%
\subsection{Finding the critical point}
The Monte Carlo methods introduced above provide probability distributions of the order parameter at a given point in parameter space. For a first-order phase transition, these distributions encode the relative probability of the two competing phases and can therefore be used to identify the point at which they coexist. In this section, we explain how this condition determines the critical point on the lattice theory and how it can subsequently be related to the critical temperature of the original four-dimensional theory.

In lattice simulations of a first-order phase transition, the probability distribution (histogram) of the order parameter typically exhibits a double-peak structure, corresponding to the coexistence of the two phases. The critical temperature is defined by the condition that the two peaks have equal integrated weight, meaning that the two phases are equally probable in equilibrium (see, again, the left panel of~\Cref{fig:Lattice}). Once the critical point has been located, one can extract the corresponding critical temperature of the original four-dimensional theory through a sequence of matching steps. First, the critical couplings obtained on the lattice are translated into continuum three-dimensional couplings using lattice-continuum matching relations. Then, these continuum three-dimensional parameters are related to the corresponding four-dimensional couplings via the dimensional reduction procedure described above. Finally, one uses the mapping between the parameters of the effective theory and those of the original theory and temperature,
\begin{equation}
    (m_3^2, \lambda_3, g_3^2) \;\longleftrightarrow\; (T, g, \lambda, \ldots)\,,
\end{equation}
to determine the critical temperature $T_c$.

In practice, this mapping is not always one-to-one. A common strategy is therefore to fix the four-dimensional couplings and vary the temperature. This induces a trajectory in the parameter space of the three-dimensional effective theory. By identifying the point along this trajectory that corresponds to the critical couplings determined from the lattice simulation, one can extract the value of the critical temperature. This procedure provides a systematic way to connect nonperturbative lattice results with the physical parameters of the underlying four-dimensional theory. Moreover, the mentioned trajectory can also be used to measure thermodynamic quantities such as latent heat, energy density, pressure, enthalpy, and more, by taking the partial derivative with respect to temperature (see e.g. Refs.~\cite{Farakos:1994xh, Gould:2021dzl,Gould:2026sru} or below around~\Cref{eq:latentheat}).

\paragraph{Summary.} The critical point is identified by tuning the lattice parameters until the two peaks of the order-parameter distribution have equal integrated weight, indicating phase coexistence. Lattice-continuum matching and dimensional reduction then relate these critical lattice parameters to the temperature and couplings of the underlying four-dimensional theory. This procedure determines the critical temperature and provides the coexistence ensemble from which the thermodynamic properties discussed in the following section can be extracted.
%
%%%%%%%%%%%%%%%%%%%%%%%%%%%%%%%%%%%%%%%%%%%%%%%%%%%%%%%%
%
\subsection{Properties at coexistence}\label{sec:propatcoexist}
Once the critical point has been located, the coexistence ensemble contains further information about the thermodynamic properties of the transition. The peaks of the order-parameter distribution describe the two homogeneous phases, while the suppressed region between them corresponds to mixed-phase configurations containing interfaces. By relating their relative probabilities to differences in free energy, one can extract quantities that characterize both the interface and the energy released during the transition.

The histogram of the order parameter contains information not only about the relative abundance of the two phases, but also about the free-energy cost of configurations interpolating between them. More precisely, the probability distribution of an order parameter $\vartheta$ can be written as \cite{Langer:1974cpa}
\begin{equation}\label{eq: P and F}
    P(\vartheta)=\frac{1}{Z}\int \mathcal{D}\phi\,\delta\bigl(\vartheta-\vartheta[\phi]\bigr)e^{-S_{\rm lat}[\phi]}\propto e^{-F(\vartheta)}\,,
\end{equation}
where $\vartheta[\phi]$ denotes the value of the order parameter evaluated on the configuration $\phi$, and $F(\vartheta)$ defines the corresponding dimensionless constrained free energy. Importance sampling only gives access to relative probabilities, which is not a problem since the overall normalization of $P(\vartheta)$ is irrelevant and physical information is contained in free-energy differences,
\begin{equation}
    F(\vartheta_2)-F(\vartheta_1)=-\log\left(\frac{P(\vartheta_2)}{P(\vartheta_1)}\right)\,.
\end{equation}
The peaks of the histogram therefore correspond to the free-energy minima associated with the two homogeneous phases, whereas the suppressed region between them describes mixed-phase configurations with an additional interface free-energy cost. This relation forms (at the critical temperature) the basis for extracting quantities such as the surface tension and latent heat from the lattice data.

\subsubsection{Surface tension in the thin wall approximation}
The surface tension $\sigma$ characterizes the free energy cost of an interface separating two coexisting phases and is a key ingredient in determining the dynamics of the phase transition, particularly in the thin-wall approximation for bubble nucleation.

\begin{figure}[t!]
    \centering
    \includegraphics[width=0.95\linewidth]{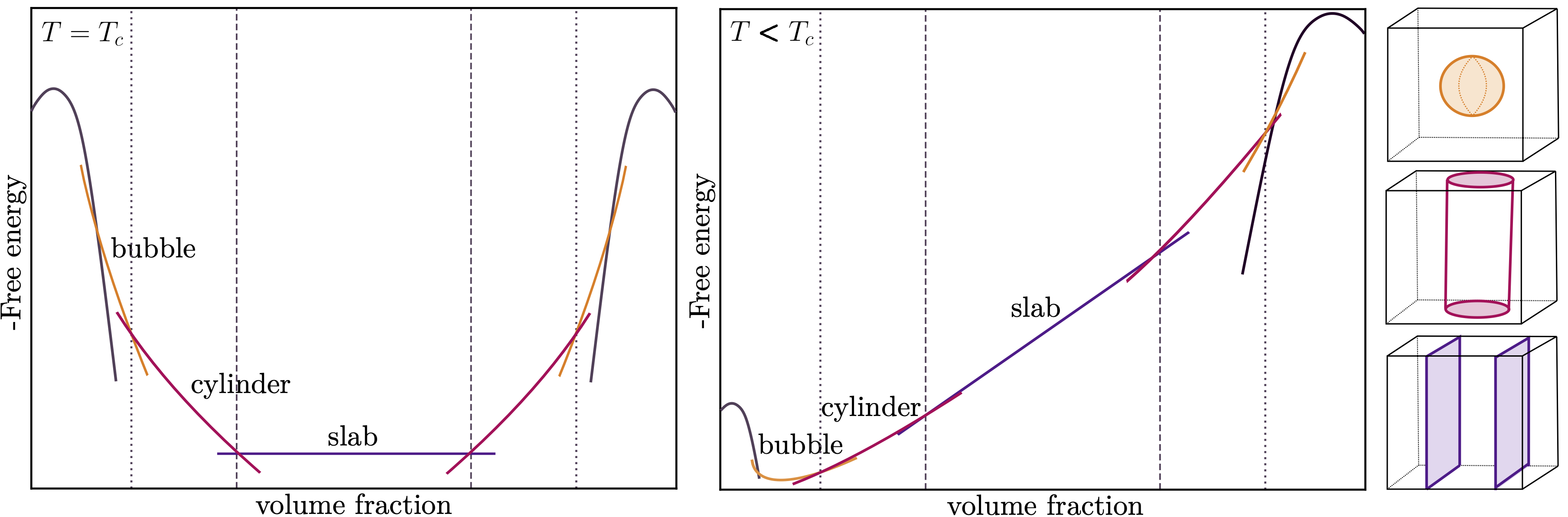}
    \caption{Sketches of the free energy curves for a first-order phase transition, assuming a thin wall approximation, in a finite periodic box. The curves are plotted as a function of the ``volume fraction'', meaning the fraction of the box volume occupied by the ``new'' phase. The plot on the left is for coexistence at the critical temperature, $T=T_\mathrm{c}$, while the plot on the right is below the critical temperature. Each pure phase peak is broadened by Gaussian ``bulk fluctuations'', and then (if a bubble nucleates) the system proceeds through cylinder, slab, ``anti-''cylinder and ``anti-''bubble configurations on its way to the other phase. As the simulation volume is increased, the ``trough'' between the peaks gets deeper, and (for $T<T_c$), the bubble configurations get buried under the ``bulk fluctuations''. Adapted from figure (originally for a superheated transition) by Riikka Seppä~\cite{Rummukainen:2026etj}.}
    \label{fig:interfaces}
\end{figure}

In the thin-wall approximation, one assumes that the interface between the phases is well localized compared to the size of the system. In this regime, the surface tension can be interpreted as the free energy per unit area associated with the boundary between phases. For a given value of the order parameter $\vartheta$, the system will favor configurations that minimize the total free energy, leading to specific geometries for mixed-phase configurations such as spheres, cylinders, or slabs, as shown in~\Cref{fig:interfaces}.

To extract the surface tension from lattice simulations, it is convenient to consider configurations containing a flat interface (a slab) between the two phases. This geometry has a well-defined area $A = L_x L_y$, and in a finite box with periodic boundary conditions there are necessarily two such interfaces. Thus, the excess free energy relative to a pure phase is
\begin{equation}
    \Delta F = 2 \sigma L_x L_y\,.
\end{equation}
Using the relation between probability and free energy in~\Cref{eq: P and F}, the ratio between the probability of observing a slab configuration, corresponding to the minimum of the histogram, and a pure-phase configuration, corresponding to a peak, behaves as
\begin{equation}\label{eq: exp sup slabs}
    \frac{P_{\text{slab}}}{P_{\text{peak}}} \sim e^{-2\sigma L_x L_y}\,.
\end{equation}
Ignoring fluctuations and finite-size effects, this leads to the estimate
\begin{equation}
    \sigma = -\lim_{V \to \infty} \frac{1}{2 L_x L_y} \log \frac{P_{\text{slab}}}{P_{\text{peak}}}\,,
    \label{eq:sigma}
\end{equation}
For a fixed surface tension,~\Cref{eq: exp sup slabs} shows that the probability of observing a mixed-phase slab is exponentially suppressed as the interface area increases. In large volumes, such configurations are consequently sampled very rarely by standard canonical Monte Carlo methods, motivating the use of multicanonical sampling to enhance the suppressed region between the two peaks of the histogram. Conversely, once this probability distribution has been measured,~\Cref{eq:sigma} shows how the surface tension, a physical parameter characterizing the phase transition, can be extracted directly from lattice
observables.
\subsubsection{Latent heat and trace anomaly}
\label{sec:latent_heat_and_trace_anomaly}
Another important thermodynamic quantity is the latent heat $L$, defined as the difference in the enthalpy
between the two coexisting phases; see for details \Cref{sec:thermo}. The latent heat is strictly defined at the critical temperature $T_c$, where the two phases have equal free energy. Physically, it represents the energy released when the system converts from one phase to the other. Away from $T_c$, the total energy change includes an additional contribution from the free energy difference between the phases, so $L$ alone does not capture the full dynamics. 

The latent heat can be related to lattice observables in several ways. One approach is to express it in terms of the temperature derivative of the pressure difference $\Delta p$~\cite{Kajantie:1995kf} (the Clapeyron relation),
\begin{equation}
    \frac{L}{T} = \left.\frac{d\,\Delta p}{dT}\right|_{T_c}\,,\qquad p = \left. \frac{T}{V}\log Z \right|_{T_c} \,,
    \label{eq:latentheat}
\end{equation}
leading to
\begin{equation}
\label{eq:claypeyron_logZ}
    \frac{L}{T} = \left.\frac{T}{V} \frac{d}{dT} \Delta \log Z\right|_{T_c} \approx \frac{T}{V} \frac{d}{dT} \frac{\Delta P}{P} \,.
\end{equation}
where the two phases are treated as separate subsystems, with partition functions $Z_1$ and $Z_2$, so that $\Delta \log Z = \log Z_1 - \log Z_2$. Since the probability of observing a given phase is proportional to its partition function, $P_i \propto Z_i$, the latent heat can be extracted from the temperature dependence of the relative weights of the peaks $\Delta P$ in the histogram.\footnote{The rightmost expression in Eq.~(5.2) of Ref.~\cite{Kajantie:1995kf} contains a typo. Assuming $P_1 = P_2 = \frac{1}{2}$ at $T_c$, we have $\Delta \log P = \frac{\log P_2 + \Delta P}{P_2} \approx \Delta P /P_2 $, or similarly for $P_1$. Since the lattice simulations provide us with an estimate of the observed probability of being in either phase, it is still helpful to cast the expression in terms of probabilities.}

An alternative and often more practical method~\cite{Farakos:1994xh} is to relate the latent heat to derivatives of the free energy density difference $\Delta f \equiv - \Delta p$ to express the result in terms of condensates like $\langle \phi_3^2 \rangle$. Expressing~\Cref{eq:latentheat} as
\begin{equation}
    L = \left.-\frac{\partial \Delta f}{\partial \log T}\right|_{T_c}\,,
\end{equation}
and writing the free energy density in the dimensionally reduced theory as $\Delta f = T\,\Delta \epsilon_{\text{vac}}$, where $\Delta \epsilon_\text{vac}$ is the 3D vacuum energy, one finds that all temperature dependence enters through the effective couplings, such as $m_3^2(T)$ and $\lambda_3(T)$. Applying the chain rule, derivatives with respect to $T$ can be expressed in terms of derivatives of these couplings, which correspond to expectation values of operators in the lattice theory. For instance, since $m_3^2$ multiplies $\phi^2$
\begin{equation}
    \Delta \epsilon_{\mathrm{vac}} = \langle V_{3D}(\phi)\rangle-V_{3D}(0) \sim ... - \, m_3^2/2 \, \langle \phi^2 \rangle + ...\,,
\end{equation}
and one obtains contributions of the form (see e.g. Ref.~\cite{Gould:2021dzl} for more details)
\begin{equation}
    \frac{L}{T}\sim\frac{1}{2}\frac{\partial m_3^2}{\partial \log T}\,\Delta \langle \phi_3^2 \rangle + \cdots.\quad
\end{equation}
This shows that the latent heat is directly related to the discontinuity in condensates between the two phases. Consequently, the size of the discontinuities in the condensates is not merely a qualitative indicator of the strength of the transition, but quantitatively encodes the latent heat released during the transition. This provides a direct link between lattice-measurable quantities and cosmologically relevant parameters, such as the phase transition strength parameter $\alpha$ that enters gravitational wave predictions.

An alternative -- arguably even better -- starting point is the trace anomaly or interaction measure $\Theta$, closely related to the trace of the energy-momentum tensor for a relativistic plasma $\theta = e -3p$, which can equally easily be computed from lattice simulations~\cite{Laine:2015kra,DOnofrio:2015gop,Gould:2026sru}:
\begin{equation}
\label{eq:traceanomaly}
\Theta \equiv \frac{e - 3p}{T^4} = T \frac{\mathrm{d}}{\mathrm{d}T} \frac{p}{T^4}.
\end{equation}
The trace difference $\Delta \theta = T^4 \Delta \Theta$ can be directly related to the `bag constant' in the bag model equation of state, which provides a good, (nearly) model-independent starting point for relating the energy released by the phase transition to the hydrodynamics of expanding bubbles in a plasma (cf.~\Cref{eq:junction_conditions})~\cite{Espinosa:2010hh}, assuming amongst other things that the speed of sound is the same in both phases and the temperature is at most slowly varying~\cite{Giese:2020rtr,Giese:2020znk}. Modern studies of gravitational wave production from phase transitions typically use the trace difference as the starting point for their analyses of the phase transition strength.

\paragraph{Summary.} Lattice simulations at phase coexistence provide a nonperturbative determination of the thermodynamic properties of a first-order phase transition. The order-parameter distribution encodes the free-energy cost of mixed-phase configurations and hence the surface tension, while differences between the two phases determine quantities such as the latent heat and transition strength. These results also provide the ingredients needed to estimate the formation of critical bubbles and the nucleation rate, to which we turn in the following section.
\subsection{Nucleation rate}\label{sec:nucleation_rate}
Having discussed how equilibrium lattice simulations can be used to determine the surface tension and the free-energy difference between the two phases, we now use these quantities to estimate the rate at which bubbles of the stable phase nucleate within the metastable background.

The nucleation rate quantifies the probability per unit volume and time that a bubble of the stable phase forms within the metastable phase.\footnote{For the basic idea underlying this quantity, we refer the reader to Ref.~\cite{PhysRevLett.21.973}. Quantum vacuum decay is discussed in Refs.~\cite{PhysRevD.15.2929,PhysRevD.16.1762}, while its extension to finite temperature can be found in Ref.~\cite{LINDE198137}. A nonperturbative treatment was developed in Ref.~\cite{Moore:2000jw}; see also the recent developments in Refs.~\cite{Gould:2022ran,Gould:2024chm}.} As the Universe cools below the critical temperature $T_c$, the stable phase becomes thermodynamically favored, but the system may remain trapped in the metastable phase because of the free-energy barrier separating the two. The transition proceeds through fluctuations that create bubbles of the stable phase. Their evolution is governed by the competition between the free-energy gained by converting the bubble interior and the surface-energy cost of its wall, giving rise to a critical bubble and to the dominant exponential suppression of the nucleation rate. Vacuum decay occurs through quantum tunneling at zero temperature, whereas thermal fluctuations generally dominate at sufficiently high temperatures. In the following, we focus on thermal nucleation, which is relevant for electroweak-scale phase transitions and many other early-Universe scenarios. The nucleation rate determines when and how rapidly the transition proceeds and thereby influences the characteristic scales and amplitude of the resulting GW spectrum.
\subsubsection{Nucleation rate from the bounce solution}
Consider a scalar field theory with Lagrangian
\begin{equation}
    \mathcal{L} = \frac{1}{2}\partial_\mu \phi \partial^\mu \phi - V(\phi)\,,
\end{equation}
with equation of motion
\begin{equation}
    \frac{\partial^2 \phi}{\partial t^2} - \nabla^2 \phi = V'(\phi)\,.
\end{equation}
We are interested in calculating the probability for the field $\phi$ to tunnel from the false to the true vacuum. Nucleation in the lab was tested recently in cold atom systems in Refs.~\cite{Song:2021pyy,Zenesini:2023afv}, and was found to be in qualitative agreement with the theory.\footnote{However, for $\,^3\mathrm{He}$ there is a long-standing discrepancy between nucleation theory (which predicts the `A'-phase is stable for longer than the lifetime of the universe) and experiment (it decays to the `B' phase in -- at most -- a few hours); see Ref.~\cite{QUEST-DMC:2024crp} for a summary.} Additionally, a direct simulation test was performed in Ref.~\cite{Hirvonen:2025hqn}.
The tunneling process is described semi-classically by the \emph{bounce solution}, obtained by performing a Wick rotation to Euclidean time and extremizing the Euclidean action. At zero temperature, the bounce has $O(4)$ symmetry and satisfies
\begin{equation}
    \frac{d^2 \phi}{d\rho^2} + \frac{3}{\rho}\frac{d\phi}{d\rho} = U'(\phi), \qquad \rho = \sqrt{t^2 + \mathbf{x}^2}\,,
\end{equation}
with boundary conditions
\begin{equation}
    \lim_{\rho \to \infty} \phi(\rho) = \phi_+\qquad\mathrm{and}\qquad \left.\frac{d\phi}{d\rho}\right|_{\rho=0} = 0\,.
\end{equation}
At finite temperature, the Euclidean time direction is compact, and the dominant configurations become time-independent. The symmetry is reduced to $O(3)$, and the relevant action becomes
\begin{equation}
    S_3 = 4\pi \int dr\, r^2 \left[\frac{1}{2}\left(\frac{d\phi}{dr}\right)^2 + V_{\mathrm{eff}}(\phi,T)\right]\,.
\end{equation}
The bounce solution corresponds to a localized, spherically symmetric configuration describing a bubble of true vacuum inside the false vacuum. Importantly, it is not a minimum of the action but a saddle point with exactly one unstable direction corresponding to variations in the bubble radius, as discussed below.
It represents the \emph{critical bubble}, such that smaller bubbles collapse, while larger ones expand.

The nucleation rate takes the semiclassical form
\begin{equation}
    \frac{\Gamma}{V} \sim T^4 \exp\left(-\frac{S_3}{T}\right)\,,
    \label{eq: nucleation rate}
\end{equation}
where the exponential suppression corresponds to the Boltzmann probability of producing a critical bubble, and the prefactor $T^4$ comes from dimensional analysis. More precisely, the full expression includes a prefactor arising from fluctuations around the bounce,
\begin{equation}
    \frac{\Gamma}{V}=\left(\frac{S_3}{2\pi T}\right)^{3/2}\frac{\omega_-}{2\pi T}\left[\frac{\det'(-\partial^2 +V''(\phi_{\text{bounce}}))}{\det(-\partial^2 + V''(\phi_{\text{false}}))}\right]^{-1/2}e^{-S_3/T}\,,
    \label{eq:nuclRateFull}
\end{equation}
where the determinant ratio encodes fluctuations around the bounce, the prime indicates removal of zero modes (translations), $\omega_-$ corresponds to the single unstable mode, and the prefactor $(S_3/2\pi T)^{3/2}$ arises from integration over collective coordinates. One might notice that~\Cref{eq:nuclRateFull} is very similar to the expression for the sphaleron process \cite{Kuzmin:1985mm}. The mechanisms have much in common.

\begin{figure}[t!]
    \centering
    \includegraphics[width=0.325\textwidth]{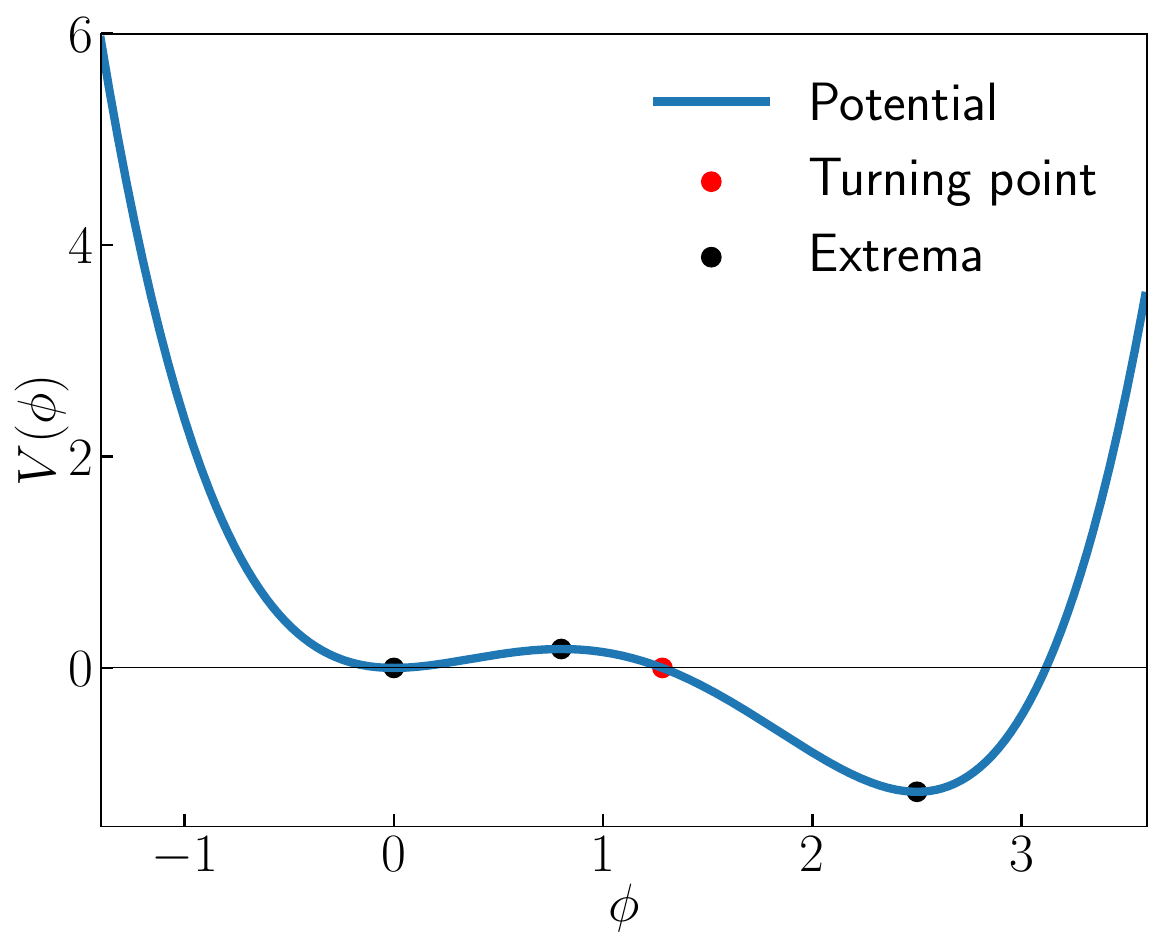}
    \hfill
    \includegraphics[width=0.325\textwidth]{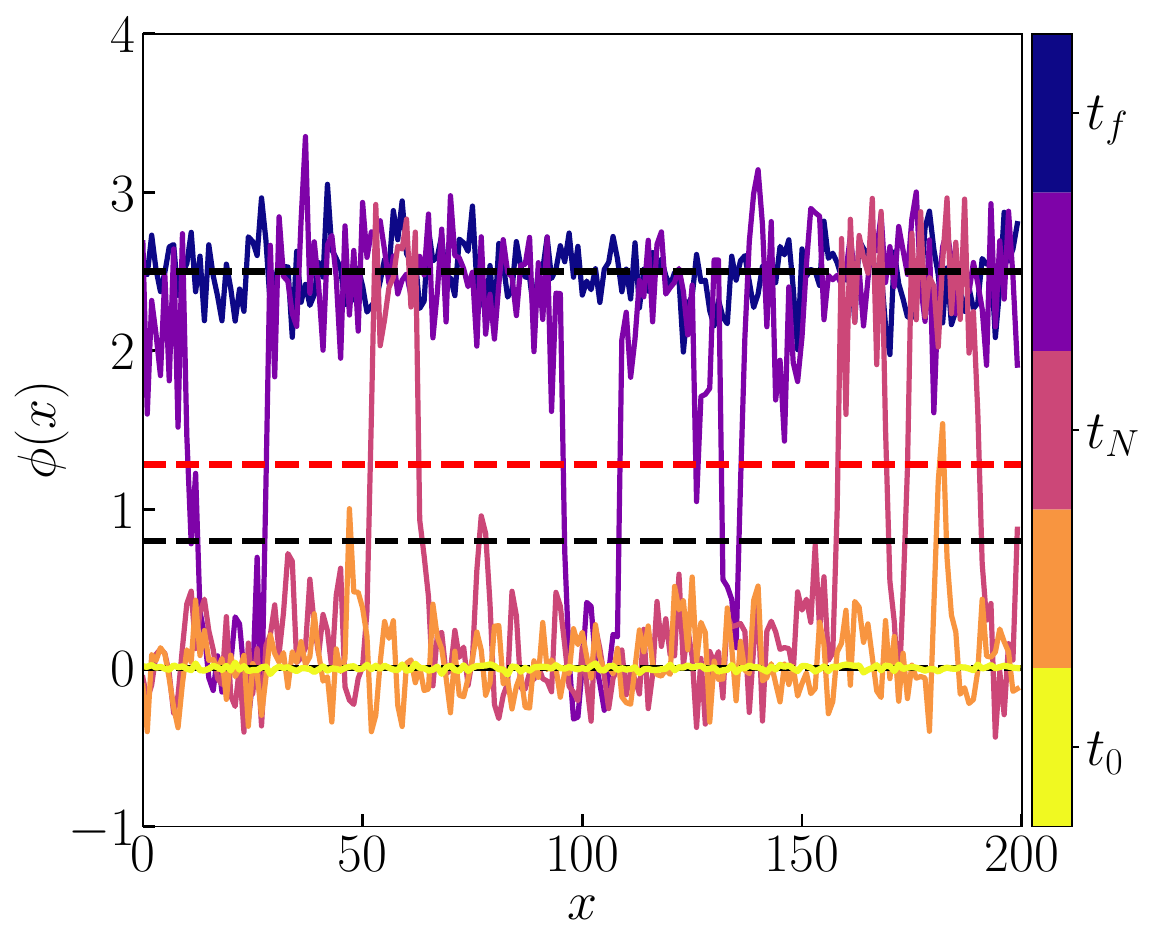}
    \hfill
    \includegraphics[width=0.33\textwidth]{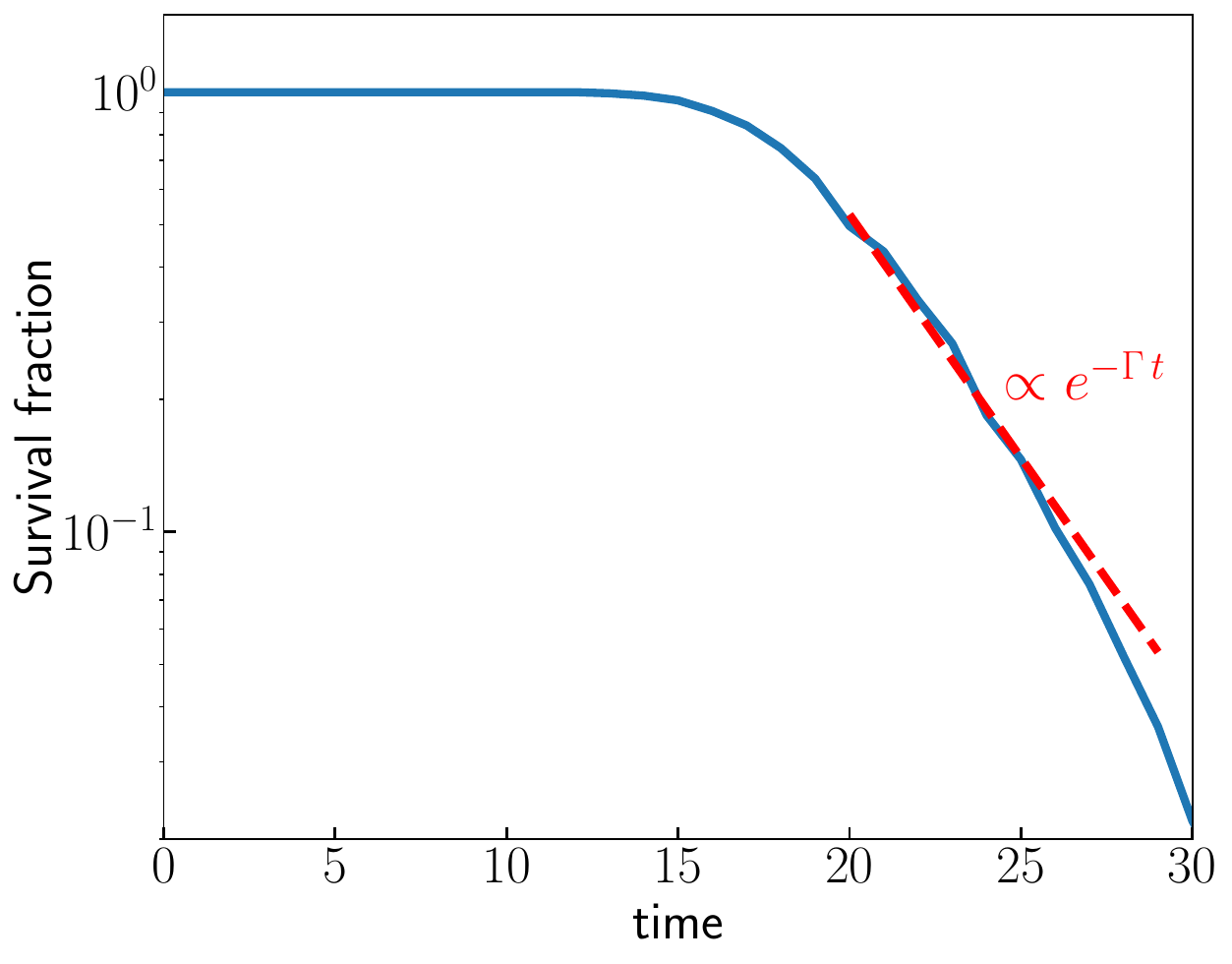}
    \caption{\textit{Left:} Scalar potential with a metastable minimum (left point) and a stable minimum (right point) separated by a potential barrier. The red point corresponds to the maximum field excursion of the bounce solution. \textit{Center:} Field configurations at different times. The initial configuration (yellow) at $t_0$ is cold, but noisy thermal fluctuations allow for field excursions which at $t\sim t_n$ (pink) start to reach past the turning point, and bubbles start to nucleate. At time $t_f$ (blue), the whole Universe has reached the stable minimum and the phase transition ends. \textit{Right:} Fraction of independent simulations that survive until a given time. Due to the chosen initial conditions (cold), the system remains in the metastable phase longer than in realistic (thermalized) scenarios. The exponential decay in the second half of the plot signals how fast the phase transition completes. The plots were obtained using the worksheet in \appref{app:worksheet2}.}
    \label{fig: bounce and nucleation}
\end{figure}

In simulation studies, nucleation is identified operationally as the first time at which a configuration crosses a threshold (e.g., reaches the stable phase minimum in some region). One intuitive approach is `classical-statistical' method: initialise the lattice system in the metastable phase and evolve it (possibly in the presence of thermal noise) until bubbles nucleate~\cite{Alford:1993zf,Borsanyi:2000ua,Batini:2023zpi,Pirvu:2024nbe}. By repeating the simulation many times with different initial conditions and noise realizations, one obtains a distribution of nucleation times. From this, one constructs a survival
probability $P_\mathrm{surv} (t)$, defined as the fraction of simulations that have not yet nucleated by time $t$. The crucial observation is that, for a true nucleation process where the microscopic timescale is short compared to any relevant cosmological timescales, this survival probability should decay exponentially as
\begin{equation}
    P_{\rm surv}(t)\sim e^{-\Gamma t}\,,
    \label{eq: survival prob}
\end{equation}
so that the nucleation rate can be extracted from the slope of $\log P_{\rm surv}(t)$, as shown in the right panel of~\Cref{fig: bounce and nucleation}. This provides a very direct and intuitive
way to measure nucleation rates, where instead of computing free energy barriers, one simply measures how long it takes for bubbles to appear. However, we must emphasize an important subtlety, namely that the early-time behavior of $P_{\rm surv}(t)$ depends sensitively on how the system is initialized, and it is not guaranteed that the system has reached the correct thermal ensemble before nucleation begins~\cite{Pirvu:2024nbe}. This raises nontrivial questions about the reliability of such real-time methods, and motivates a cross-comparison with other techniques, such as where the initial configurations are obtained with multicanonical sampling (see Section~\ref{sec:nuc_from_lattice}). Nevertheless, the `wait and see' real-time approach provides valuable intuition, since nucleation is a stochastic process with a well-defined time distribution, and the exponential suppression of the rate is directly visible in the statistics of rare events.
\subsubsection{Analytical Estimates}
Solving the bounce profile can be quite involved, but there are two limiting cases where the analysis simplifies, which depend on the nucleation\footnote{Here we use $T_n$ as a shorthand; the relevant temperature may in fact be the percolation temperature $T_p$.} temperature $T_n$. For small supercooling ($T_c - T_n \ll T_c$), bubbles are of thin-wall type, with $\tanh$ walls, while for large supercooling ($T_n \ll T_c$) bubbles are of thick-wall type with the wall profiles close to a Gaussian. In the thin-wall regime, the critical bubble has a radius much larger than the thickness of the phase boundary, allowing the interface to be treated as a sharp surface characterized by a surface tension $\sigma$. This approximation is valid near the critical temperature $T_c$, where the nucleation temperature $T_n$ satisfies $T_n \approx T_c$ and the free energy difference between the phases is small. In this limit, the pressure difference between the two phases can be related to the latent heat via the Clapeyron relation per~\Cref{eq:latentheat} (see e.g. Refs.~\cite{PhysRevD.37.1380,Moore:2000jw} for more details)
\begin{equation}
    \frac{L}{T} = \frac{d\,\Delta p}{dT}\quad \Rightarrow \quad\Delta p \simeq L \frac{T - T_c}{T_c}\,,
\end{equation}
for small supercooling. Next, the action (or free energy) of a bubble of radius $r$ is given by\footnote{These are actually the initial terms in an asymptotic expansion~\cite{Mardor:1991dt,Kajantie:1992mh}; the next term in the series is a `curvature' term proportional to the bubble radius.}
\begin{equation}
    S_3(r) = - \frac{4\pi}{3} \Delta p\, r^3 + 4\pi \sigma r^2  \,,
\end{equation}
and extremizing with respect to $r$ ($dS_3(r)/d r = 0$) yields the critical radius
\begin{equation}
    r_c = \frac{2\sigma}{\Delta p}\,,
\end{equation}
for which the action takes the value
\begin{equation}
S   _3 = \frac{16\pi \sigma^3}{3(\Delta p)^2} = \frac{16\pi \sigma^3 T^2}{3 L^2 (T - T_c)^2}\,.
\end{equation}
The nucleation rate then takes the form
\begin{equation}
    \frac{\Gamma}{V} \sim T^4 \exp\left(-\frac{S_3}{T}\right)\approx T^4 \exp\left[-\frac{16\pi}{3}\frac{\sigma^3 T}{L^2 (T - T_c)^2}\right]\,,
\end{equation}
showing the exponential sensitivity to $\sigma$ and $L$. Since both $\sigma$ and $L$ can be extracted nonperturbatively from lattice simulations at $T_c$, this provides a direct connection between equilibrium thermodynamics and bubble nucleation dynamics via the lattice. This can be used for \textit{any} theory for which the latent heat and surface tension can be measured, including strongly coupled theories (see e.g.~\cite{Rummukainen:2026etj}). 
\subsubsection{Nucleation rate from the lattice}
\label{sec:nuc_from_lattice}
While the thin-wall approximation described above provides useful analytic insight, it is not always quantitatively reliable, especially in cases of significant supercooling, since using $S_3/T$ as the exponential parameter is valid only in the high-temperature approximation. In such situations, if bubble configurations can be ``generated'' in a Monte Carlo simulation, they can be used as a starting point to nonperturbatively determine the nucleation rate with the aid of real-time simulations.\footnote{For instance, in the SM, lattice simulations indicate that the true supercooling lies between the one-loop and two-loop result, while the two-loop perturbative surface tension is close to the true result \cite{Gould:2022ran}.} More precisely, the nucleation rate can be understood as the product of two conceptually distinct ingredients, namely the probability of forming a critical bubble and the probability that such a configuration evolves into a successful phase transition.  

It should be emphasized that resolving spherical bubble configurations requires a careful choice of the finite simulation volume. The box must be sufficiently large for the bubble to fit without significant finite-size effects. At the same time it cannot be arbitrarily large, as for a bubble of fixed size, its contribution to a volume-averaged order parameter scales as the fraction of the box occupied by the bubble, $\sim 1/V$, whereas fluctuations of the homogeneous form a peak that broadens as $1/\sqrt{V}$. In a sufficiently large box, the bubble signal is therefore overwhelmed by bulk fluctuations and can no longer be distinguished using a simple global order parameter. This motivates either working in an appropriate range of volumes or constructing a more sensitive pseudo-order parameter (see e.g. Ref.~\cite{Rummukainen:2026etj} for a detailed discussion of this point). Furthermore, for a given value of the order parameter, there is a condensation transition between bulk fluctuation configurations and bubble configurations~\cite{Hallfors:2025key}.

\begin{figure}[t!]
    \centering
    \includegraphics[width=0.95\linewidth]{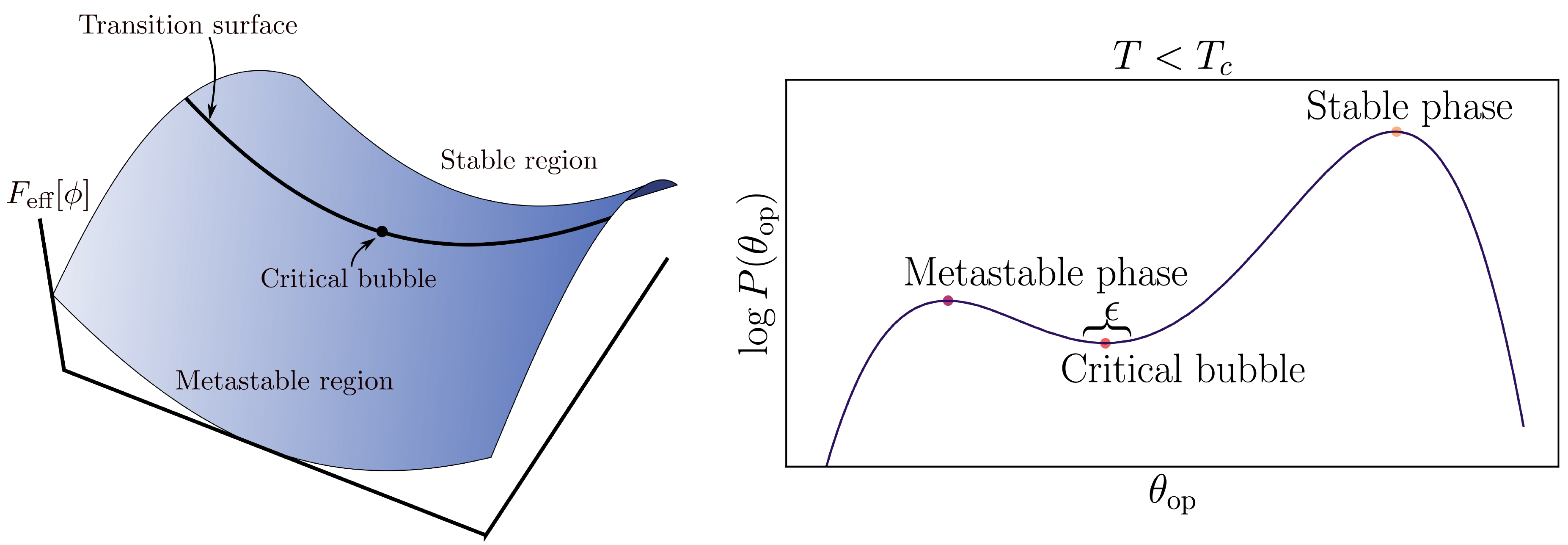}
    \caption{\textit{Left:} The lowest point of the transition surface separating the two phases and defined from the effective free energy corresponds to the critical bubble (obtained from Ref.~\cite{Gould:2021ccf}). \textit{Right:} Probability density of a configuration lying in $\epsilon$ relative to being in the metastable phase, from a draft of a figure by Anna Kormu in Ref.~\cite{Gould:2026sru}.}
    \label{fig:critical bubble}
\end{figure}

The probability $P_c$ of forming a critical bubble is governed by Boltzmann suppression,
\begin{equation}\label{eq:probcritical}
    P_c \sim e^{-S_3/T}\,,
\end{equation}
which measures how often thermal fluctuations produce configurations near the top of the free energy barrier. However, reaching such a configuration does not guarantee nucleation. Since the critical bubble corresponds to the vicinity of an unstable saddle point, as shown in the left panel of~\Cref{fig:critical bubble}, small fluctuations can drive it either toward expansion (true vacuum) or collapse (false vacuum). As a result, the system may cross the barrier multiple times before committing to a transition, analogous to a particle undergoing stochastic motion near the top of a hill.
This motivates writing the nucleation rate $\Gamma$  
as~\cite{Moore:2000jw,Moore:2001vf}
\begin{equation}
    \Gamma V=P_c^\text{normalized} \left\langle \frac{1}{2}\,\mathrm{flux} \times \mathbf{d} \right\rangle\approx P_c^\text{normalized} \frac{1}{2}\langle \mathrm{flux} \rangle \langle \mathbf{d} \rangle\,,
\end{equation}
where the flux measures how quickly configurations cross the barrier and $\mathbf{d}$ (conventionally written boldface) accounts for the probability that a crossing leads to a successful transition. More precisely, $\mathbf{d}$ is defined as the inverse number of crossings before tunneling, with $\mathbf{d}=0$ if the configuration does not tunnel. The factor $\frac{1}{2}$ accounts for the fact we are only interested in trajectories going from the metastable to the stable phase.

\begin{figure}[t!]
    \centering
    \includegraphics[width=0.5\linewidth]{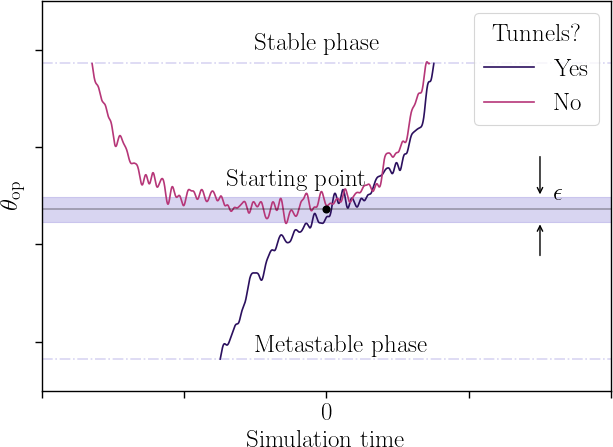}
    \caption{Example trajectories for configurations with initial conditions obeying \eqref{eq: critical bubble candidates}. They are evolved forward and backward in time to understand whether a phase change occurs. Figure by Anna Kormu~\cite{Gould:2026sru}.}
    \label{fig:real_time_trajectories}
\end{figure}

To compute the probability of forming critical bubbles, one considers fluctuations of an order parameter $\vartheta$ and defines
\begin{equation}
    P_c^\text{normalized} =\frac{P(|\vartheta - \vartheta_c| < \epsilon/2)}{\epsilon\, P(\vartheta < \vartheta_c)}\,,
\end{equation}
which measures the likelihood of fluctuating from the metastable phase into a narrow region $\epsilon$ around the critical configuration $\vartheta_c$, as shown in the right panel of~\Cref{fig:critical bubble}. However, configurations near $\vartheta_c$ lie in the exponentially suppressed region between the two phases and are therefore rarely sampled in standard Monte Carlo simulations. To overcome this, one employs multi-canonical methods~\cite{Berg:1992qua}, as described in~\Cref{sec: Monte Carlo}, in which the Boltzmann weight is modified to flatten the probability distribution and enhance sampling in the barrier region. This allows one to efficiently generate configurations satisfying
\begin{equation}
    |\vartheta - \vartheta_c| < \varepsilon/2\,,
    \label{eq: critical bubble candidates}
\end{equation}
which serve as candidate critical bubbles that can then be used as initial conditions for real-time simulations. By evolving them forward and backward in time in a thermal environment (e.g. stochastic Langevin equations of motion), one can determine whether they lead to a transition or return to the metastable phase, as shown in~\Cref{fig:real_time_trajectories}. Thus, $P_c^\text{normalized}$ can be constructed from order parameter histograms, $\langle \mathbf{d}\rangle$ from real-time simulations, and $\langle\rm flux\rangle$ can usually be obtained analytically~\cite{Moore:2001vf}. While $P_c^\text{normalized}$ is obtained non-perturbatively, note that the real-time evolution still depends on a weak coupling assumption, and cannot be applied to strongly coupled theories (c.f. Ref.~\cite{Rummukainen:2026etj}).
In a cosmological setting, it is more useful to characterize the timescale of the phase transition through the parameter
\begin{equation}
    \label{eq:beta_definition}
    \beta \equiv -\frac{dS(t)}{dt}\Big|_{t=t_*} \simeq \frac{\dot{\Gamma}}{\Gamma}\,,
\end{equation}
where $S(t) = S_3(T)/T$, and we denote the time of interest by $t_*$ (and the corresponding temperature $T_*$ -- most often in the literature the nucleation or completion temperatures $T_n$ or $T_f$). Since the nucleation rate grows exponentially as the Universe cools, $\beta$ measures how rapidly the transition proceeds, and $\beta^{-1}$ sets its characteristic duration. Its definition emerges naturally from a Taylor expansion of the action $S(t) \approx S(t_*) + \beta (t-t_*)$, where the linear term is so large the higher order terms can be neglected~\cite{Turner:1992tz} (see also Ref.~\cite{Enqvist:1991xw}).

The phase transition occurs at the nucleation temperature $T_n$ when approximately \textit{one bubble is nucleated per Hubble volume within a Hubble time}, corresponding to 
\begin{equation}
    \int_{t_c}^{T_n} dt \frac{\Gamma(t)}{H(t)^3} = 1
\end{equation}
which, if the nucleation rate is constant, simplifies to
\begin{equation}
    \label{eq:one_bubble_per_hubble}
    \Gamma \sim H^4\qquad\Rightarrow\qquad\frac{S_3(T_*)}{T_*} \sim \mathcal{O}(100)\qquad\text{(during radiation domination)}. 
\end{equation}
This condition reflects the fact that $H^{-1}$ sets the causal timescale and $H^{-3}$ the causal volume, so $H^{-4}$ represents the relevant spacetime volume for independent nucleation events. Importantly, a single bubble is not sufficient to complete the transition, i.e. many bubbles must nucleate across space, expand, and collide.

Taking into account the wall velocity of the bubbles, one can also determine the temperature (and time) at which the bubbles percolate $T_p$, as well as later `completion' times (see Ref.~\cite{Athron:2023xlk} for a detailed discussion). One must take care to avoid double-counting overlapping bubbles in such calculations.

Using the adiabatic expansion of the Universe allows relating time and temperature through
\begin{equation}
    \frac{dT}{dt} = -T H\,,
\end{equation}
which one can then use to express the inverse duration relative to the Hubble rate as
\begin{equation}
    \frac{\beta}{H_*}=T_* \frac{dS}{dT}\Bigg|_{T=T_*}=T_* \frac{d}{dT}\left(\frac{S_3(T)}{T}\right)\Bigg|_{T=T_*}\,.
\end{equation}
Importantly, if $\beta/H_* \lesssim 1$, the nucleation rate grows too slowly and the phase transition does not complete.

\paragraph{Summary.} The nucleation rate is determined by the bounce action,
\begin{equation}
    S(T) = \min\left\{\frac{S_3(T)}{T},\, S_4(T)\right\}\,,
\end{equation}
depending whether thermal ($\sim S_3/T$) or quantum ($\sim S_4$) fluctuation dominate, and its temperature dependence. The key steps to determine the transition dynamics are:
\begin{enumerate}
    \item compute the effective potential $V_{\rm eff}(\phi, T)$\,,
    \item determine the bounce solution and evaluate $S_3(T)/T$ (or $S_4(T)$)\,,
    \item identify the transition temperature $T_*$, then
    \item compute $\beta/H_*$ via the temperature dependence of $S(T)$\,.
\end{enumerate}
The parameter $\beta/H_*$, together with the strength of the transition, plays a central role in determining the resulting gravitational wave signal. 
%
%%%%%%%%%%%%%%%%%%%%%%%%%%%%%%%%%%%%%%%%%%%%%%%%%%
%%%%%%%%%%%%%%%%%%%%%%%%%%%%%%%%%%%%%%%%%%%%%%%%%%
%
\section{Simulating bubble wall dynamics and GW production}\label{sec: PTs real-time}
The equilibrium methods discussed in the previous section determine the thermodynamic properties of the transition, such as the latent heat and surface tension, and provide the information needed to calculate the nucleation rate. They do not, however, describe how the system evolves once a bubble has formed. This subsequent evolution is intrinsically out of equilibrium and requires a real-time treatment. We have already seen how real-time simulations can also provide an alternative approach to nucleation itself: by evolving a field in contact with a thermal bath, individual nucleation events can be observed directly.

After nucleation, a sufficiently large bubble expands into the surrounding metastable phase. In contrast to the equilibrium quantities discussed above, the velocity of its wall is an intrinsically nonequilibrium observable and cannot be extracted directly from Euclidean lattice simulations. The wall is driven outward by the pressure difference between the two phases, associated with the free-energy released during the transition, while its interactions with the surrounding plasma produce friction. In particular, the masses of particles coupled to the scalar field vary across the wall. Particles crossing it therefore exchange momentum with the scalar field, exerting a force that opposes the wall's motion. This physical picture is illustrated in the right panel of~\Cref{fig:wall velocities}. Determining the resulting wall velocity requires modelling the coupled evolution of the scalar field and plasma~\cite{Liu:1992tn,Moore:1995si}.

The same real-time framework provides access to the subsequent production of GWs. Expanding bubbles generate inhomogeneous scalar-field configurations and bulk motion in the plasma, whose anisotropic stresses source tensor perturbations of the spacetime metric. Working in linearized gravity, one isolates the transverse-traceless part of these perturbations, which contains the two physical GW polarizations. The corresponding GW energy density is proportional to the square of the time derivative of the tensor perturbations, in analogy with the dependence of electromagnetic energy on the electric and magnetic fields. Real-time simulations thus connect the nonequilibrium dynamics of the transition directly to the resulting GW spectrum.

In the following, we first discuss how the bubble-wall velocity can be determined by modelling the interaction between the scalar field and the plasma. We then introduce a hydrodynamic description of the plasma and explain how real-time simulations of the coupled system can be used to calculate GW production.
%
%%%%%%%%%%%%%%%%%%%%%%%%%%%%%%%%%%%%%%%%%%%%%%%%%%
%
\subsection{Wall velocities}\label{sec:wall_velocities}
The bubble wall velocity is a key ingredient in determining both the GW spectrum and the efficiency of particle physics mechanisms such as baryogenesis or dark matter production. It controls how energy is partitioned between the scalar field and the plasma, and therefore directly impacts observable signatures of the phase transition.

\begin{figure}[t!]
    \centering
    \includegraphics[width=0.6\linewidth]{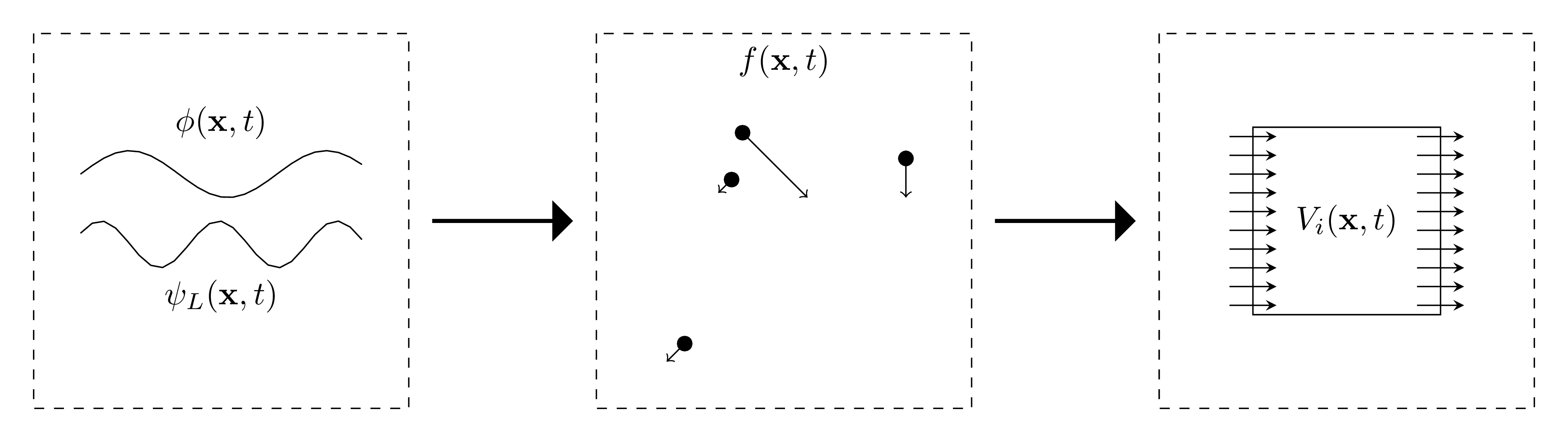}
    \includegraphics[width=0.39\linewidth]{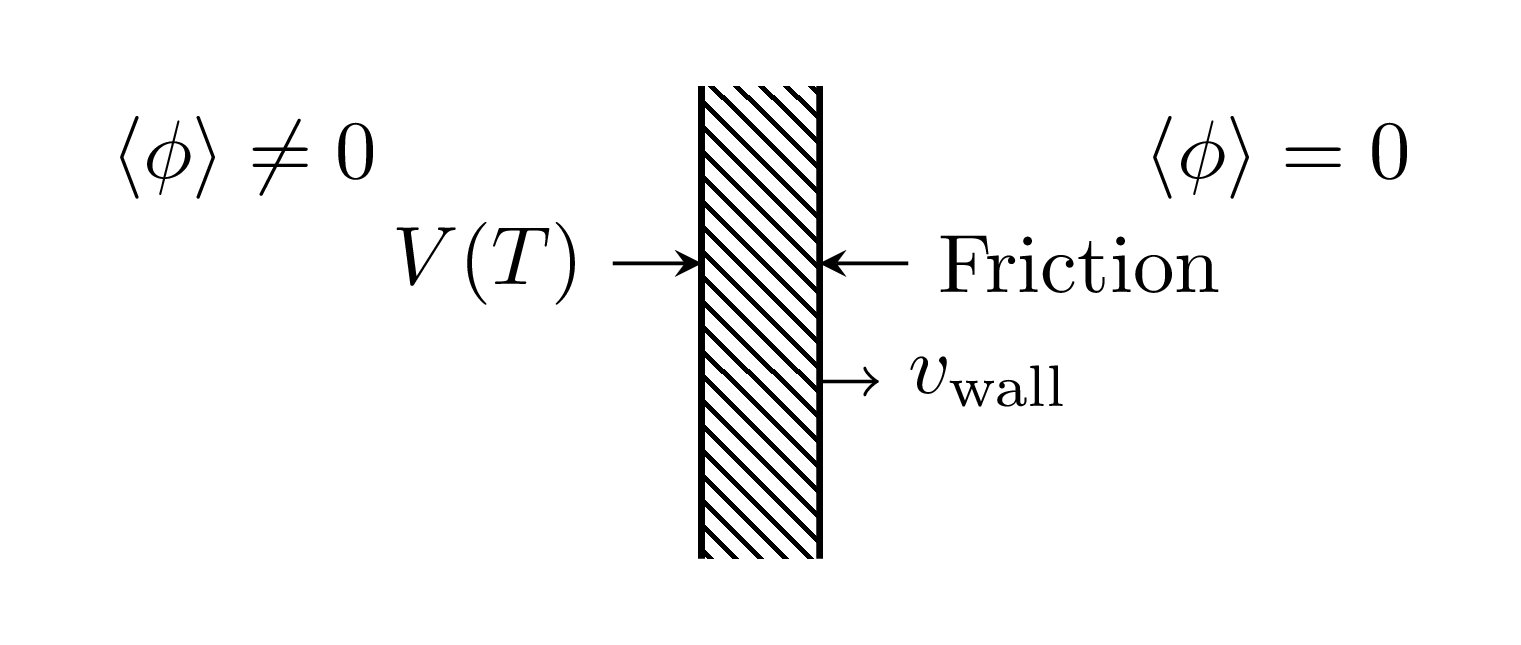}
    \caption{\textit{Left: } Different levels of abstraction in phase transition dynamics, from microscopic physics (quantum field theory) to kinetic theory to the macroscopic picture of hydrodynamics. \textit{Right: } The interplay of the released free energy and the friction from fields interacting with $\phi$ determines the wall velocity, from Ref.~\cite{Weir:2017wfa}.}
    \label{fig:wall velocities}
\end{figure}

The dynamics of the bubble wall are governed by a competition between a driving force and a friction force~\cite{Moore:1995ua,Moore:1995si}. The driving force originates from the free energy difference between the false and true vacua, $\Delta V(T)$, which pushes the wall outward and corresponds to the release of latent heat. Opposing this motion is a friction force arising from interactions with the surrounding plasma, as shown in the right panel of~\Cref{fig:wall velocities}. More specifically, as particles cross the wall, their masses change, leading to a transfer of momentum that slows the wall down. If this friction is sufficiently strong, the wall reaches a terminal velocity $v_{\text{wall}} < c$, where the driving force is balanced by friction. In contrast, if the friction is too weak, the wall continues to accelerate and may approach the speed of light, leading to \emph{runaway bubble walls}.

Although earlier work suggested this runaway behavior might be common, more refined calculations including effects such as transition radiation from gauge bosons indicate that, in realistic extensions of the SM, friction is typically sufficient to prevent indefinite acceleration~\cite{Bodeker:2009qy,Bodeker:2017cim}. This has important consequences for gravitational wave production, since the efficiency with which vacuum energy is converted into bulk plasma motion (and thus into GWs) depends sensitively on the wall velocity. Fast walls do not necessarily imply stronger signals, because if the wall outruns the plasma, less energy is transferred to fluid motion, reducing the dominant gravitational wave sources such as sound waves. In the limiting case of no plasma (vacuum), there is no friction at all, and the wall accelerates indefinitely toward $c$.

A first-principles description of the system involves quantum fields, such as a scalar field $\phi(x,t)$ and fermions $\psi(x,t)$, evolving according to equations of motion derived from an action. Solving the full quantum dynamics is intractable. However, at high temperatures where the wall is much thicker than thermal length scales $T^{-1}$, the relevant degrees of freedom behave approximately as quasiparticles, which allows one to move to a kinetic theory description in terms of phase-space distribution functions $f_i(k,x)$~\cite{Moore:1995ua}. These functions encode the number density of particles with momentum $k$ at position $x$, and can be decomposed as
\begin{equation}
    f _i = f_{\mathrm{eq}} + \delta f_i\,,
    \label{eq: ps distr fct}
\end{equation}
where $f_{\mathrm{eq}}$ is the equilibrium distribution and $\delta f_i$ describes deviations induced by the presence of the bubble wall. The key physical effect is that particle masses depend on the scalar field, $m_i(\phi)$, so a change in background value $\langle \phi \rangle$ induces a change in mass and particles traversing the wall experience a force proportional to gradients of $\phi$. This distorts their distributions, generating a nonzero $\delta f_i$, which feeds back into the scalar field dynamics. The scalar field equation of motion then takes the schematic form
\begin{equation}
    \partial_\mu \partial^\mu \phi + V'_{\mathrm{eff}}(\phi,T)+ \sum_i \frac{d m_i^2}{d\phi}\int \frac{d^3k}{(2\pi)^3 2E_i}\, \delta f_i(k,x)= 0\,,
\end{equation}
with $V'_{\mathrm{eff}}(\phi,T) \equiv \partial V_\text{eff}(\phi,T)/\partial \phi$ the gradient of the finite temperature potential, $\delta f_i(k,x)$ the deviation from equilibrium phase space density of the $i$th species and $m_i$ its effective mass, for instance $m^2 = y^2 \phi^2 / 2$ for fermions. Multiplying the scalar equation of motion by $\partial^\nu\phi$ allows one to express the plasma backreaction as a source in the scalar energy-momentum equation, $\partial_\mu T_\phi^{\mu\nu}=-Q^\nu$. Conversely, taking the energy-momentum moment of the Boltzmann equation gives $\partial_\mu T_{\rm fluid}^{\mu\nu}=Q^\nu$. The two equations therefore describe opposite sides of the same energy--momentum exchange and together
imply
\begin{equation}
    \partial_\mu
    \left(T_\phi^{\mu\nu}+T_{\rm fluid}^{\mu\nu}\right)=0\,.
\end{equation}
The above description is based on field equations of motion. An alternative description based on the evolution of the distribution functions $f_i(\mathbf{x},\mathbf{k})$ can be implemented in terms of the \textit{Boltzmann equation},
\begin{equation}
    \frac{df}{dt}=
\frac{\partial f}{\partial t}+
\dot{\mathbf{x}} \cdot \nabla_{\mathbf{x}} f+\dot{\mathbf{p}} \cdot \nabla_{\mathbf{p}} f=- C[f]\,,
\end{equation}
where $\partial_t f$ describes time evolution, the streaming terms $\dot{\mathbf{x}} \cdot \nabla_{\mathbf{x}} f$ and $\dot{\mathbf{p}} \cdot \nabla_{\mathbf{p}} f$ account for motion in phase space, and $C[f]$ is the collision term, encoding interactions among particles. This provides a semiclassical approximation to the full quantum dynamics, described by the Liouville equations, and is only valid when particles have well-defined momenta. This requires the momentum $k$ to be much higher than the inverse wall thickness $L_w$. Physically, this condition ensures that particle wavelengths are much smaller than the wall thickness, so that the wall appears as a slowly varying background. In this regime, a semiclassical treatment is justified.

\paragraph{Summary.} The bubble-wall velocity is determined by the balance between the free-energy difference driving the expansion of the bubble and the friction generated by interactions with the surrounding plasma. At high temperatures, this interaction can be described semi-classically using Boltzmann equations for the particle distribution functions, whose departures from equilibrium encode the plasma back-reaction on the wall. Energy and momentum lost by the scalar field are transferred to the plasma, ensuring conservation of the total energy-momentum tensor. Depending on the efficiency of this transfer, the wall may reach a terminal velocity or continue to accelerate toward a runaway regime, with important consequences for the phase-transition dynamics and the resulting GW signal. 
%
%%%%%%%%%%%%%%%%%%%%%%%%%%%%%%%%%%%%%%%%%%%%%%%%%%
%
\subsection{The fluid approximation}\label{sec: fluid approx}
In practice, solving the full Boltzmann equation is technically challenging. However, at large enough length scales, this description can be coarse-grained further into relativistic hydrodynamics. More specifically, one can approximate the distribution functions using a \emph{fluid ansatz}, in which deviations from equilibrium are parameterized in terms of a small number of macroscopic variables such as fluid velocity, pressure, and temperature. This allows one to derive effective hydrodynamic equations that capture the essential physics of friction and energy transport. More schematically, as the physical quantities of interest are determined at larger and larger scales, a hierarchy of descriptions emerges,
\begin{equation}
\text{quantum field theory} \;\rightarrow\; \text{kinetic theory} \;\rightarrow\; \text{hydrodynamics}\,,
\end{equation}
which provides a systematic framework for understanding how microscopic interactions generate macroscopic friction and determine the wall velocity. This important notion of scale separation is depicted in the left panel of~\Cref{fig:wall velocities}.

To formulate the hydrodynamic approximation, we begin by adopting a \textit{flow}
ansatz for the particle distribution functions~\cite{Moore:1995si,Konstandin:2014zta}, namely
\begin{equation}
    f_i(k,x)=\frac{1}{e^{\beta(x)\left(u^\mu(x) k_\mu + \mu(x)\right)} \pm 1}\,,
\end{equation}
where $u^\mu(x)$ is the local fluid four-velocity, $\beta(x) = 1/T(x)$ the inverse temperature, and $\mu(x)$ a chemical potential. Substituting this ansatz into the Boltzmann equation leads to relativistic hydrodynamic equations. In particular, one obtains a relativistic \textit{Euler momentum equation} of the schematic form
\begin{equation}\label{eq: fluid eom}
    u^\mu \partial_\mu u_\nu + \partial_\nu p = C\,,
\end{equation}
where $C$ encodes the effects of collisions and interactions with the scalar field background.

Even in thermal equilibrium, the plasma exerts a force on the bubble wall. This arises because the pressure depends on the scalar field through the particle masses, $m_i(\phi)$. Since $\phi$ varies across the wall, the equilibrium pressure differs between phases, generating a net force. This effect is fully captured by the finite-temperature effective potential $V_{\mathrm{eff}}(\phi,T)$ and corresponds to the \emph{driving force} pushing the wall outward. In contrast, genuine friction arises only from deviations from equilibrium, encoded in $\delta f$. These deviations describe how particle distributions are distorted as they traverse the wall and lead to dissipative effects. This separation motivates the local thermal equilibrium (LTE) approximation (see e.g. Refs.~\cite{Laurent:2022jrs,Ai:2023see,Branchina:2025jou} for recent progress)
\begin{equation}
    f(k,x) \simeq f_{\mathrm{eq}}(k;T(x),u(x)) + \delta f\,,
\end{equation}
where $\delta f$ is treated as a small perturbation. The LTE approximation can often serve as a good estimate of the wall velocity in itself.

Within this framework, the complicated microscopic dynamics of the plasma are replaced by a hydrodynamic description in terms of macroscopic variables such as temperature, velocity, and pressure. The wall dynamics are then governed by a balance between the equilibrium driving force (encoded in $V_{\mathrm{eff}}$) and the friction arising from $\delta f$. 

A commonly used phenomenological description is the field-fluid model, in which the scalar field is coupled to a plasma (typically approximated as a perfect fluid). Assuming local thermal equilibrium, the fluid energy-momentum tensor is
\begin{equation}
    T_{\rm fluid}^{\mu\nu} = \sum_i \int\frac{d^3k}{(2\pi)^3E_i}\,k^\mu k^\nu f_i(k)=w u^\mu u^\nu-g^{\mu\nu}p\,,
\end{equation}
where $u^\mu$ is the fluid four-velocity and $w=\epsilon+p$ is the enthalpy density. The microscopic backreaction of the plasma on the bubble wall is modeled by introducing a phenomenological friction coefficient $\eta$ in the scalar equation of motion,
\begin{equation}\label{eq: phi eom}
    \Box\phi+\frac{\partial V_{\rm eff}(\phi,T)}{\partial\phi}=-\eta(\phi,T,v_w)\,u^\mu\partial_\mu\phi\,.
\end{equation}
Here $u^\mu\partial_\mu\phi$ is the rate of change of the scalar field in the local rest frame of the plasma, so the right-hand side acts as a damping term for the motion of the wall. Multiplying~\Cref{eq: phi eom} by $\partial^\nu\phi$ gives the energy-momentum transferred out of the scalar field,
\begin{equation}
    \partial_\mu T_\phi^{\mu\nu}=-Q^\nu\,,\qquad Q^\nu\equiv\eta(\phi,T,v_w)\,u^\mu\partial_\mu\phi\,\partial^\nu\phi\,.
\end{equation}
The plasma receives the same four-momentum,
\begin{equation} \label{eq:fluid_eom}
    \partial_\mu T_{\rm fluid}^{\mu\nu} =\partial_\mu(wu^\mu u^\nu)-\partial^\nu p = Q^\nu\,,
\end{equation}
where the opposite signs of the source terms ensure conservation of the total energy-momentum tensor. A commonly used parametrization of the friction coefficient which can be motivated from the underlying field theory is
\begin{equation}
    \eta(\phi,T)=\widetilde{\eta}\,\frac{\phi^2}{T},
\end{equation}
where $\widetilde{\eta}$ is a dimensionless parameter encoding the microscopic interactions between the wall and the plasma (see e.g. Refs.~\cite{Huber:2013kj,Ekstedt:2025awx}). Taking $\eta$ to be a constant is also common in simulation studies. This model is the basis of spherical and 3D simulations of bubbles expanding in a relativistic plasma.

A particularly useful simplification arises when considering a steady-state configuration in the rest frame of the wall moving with constant velocity $v_{\text{wall}}$. This reduces the full dynamical problem to a set of coupled ordinary differential equations, allowing one to solve for the scalar field profile and fluid variables.

Far away from the wall, either inside or outside of the bubble, gradients of the scalar field vanish, and the friction term becomes negligible. The fluid then satisfies pure energy-momentum conservation,
\begin{equation}
    \partial_\mu T^{\mu\nu}_{\mathrm{fluid}} = 0\,.
\end{equation}
In this regime, the equations contain no intrinsic length scale, implying that solutions must be self-similar. For an expanding bubble, this leads to the scaling variable
\begin{equation}\label{eq: xi_def}
    \xi = \frac{r}{t}\,,
\end{equation}
so that fluid quantities take the form $v(r,t) = v(\xi)$ and $T(r,t) = T(\xi)$. Physically, this means that the fluid profiles around the bubble wall scale with the bubble radius and maintain a fixed shape while expanding in isolation.

We note that in field-fluid models, the wall velocity is an input parameter for both higher-level calculations and simulations. It is generally obtained by a qualitative matching to the Boltzmann equations. Above, we have assumed that the wall reaches a terminal velocity $v < c$. Otherwise, as mentioned before, it becomes a runaway wall, leading to fewer interactions with the plasma and fewer GWs.

\paragraph{Summary.} The fluid approximation replaces the microscopic particle distributions by macroscopic variables such as the local temperature, pressure, and fluid velocity. The interaction between the scalar field and the plasma is then encoded phenomenologically through a friction term that transfers energy and momentum between them while conserving the total energy-momentum tensor. Using energy-momentum conservation at the wall and assuming a terminal wall velocity leads to a steady-state wall profile, while energy-momentum conservation away from the wall gives self-similar fluid profiles that describe the large-scale sound shells surrounding the bubble. These coupled field-fluid equations provide the basis for the real-time simulations of bubble expansion and GW production discussed in the following section.
%%%%%%%%%%%%%%%%%%%%%%%%%%%%%%%%%%%%%%%%%%%%%%%%%%%%%%
%
\subsection{Types of wave fronts}\label{sec: types of wave fronts}
\begin{figure}[t!]
    \centering
    \includegraphics[width=0.32\linewidth]{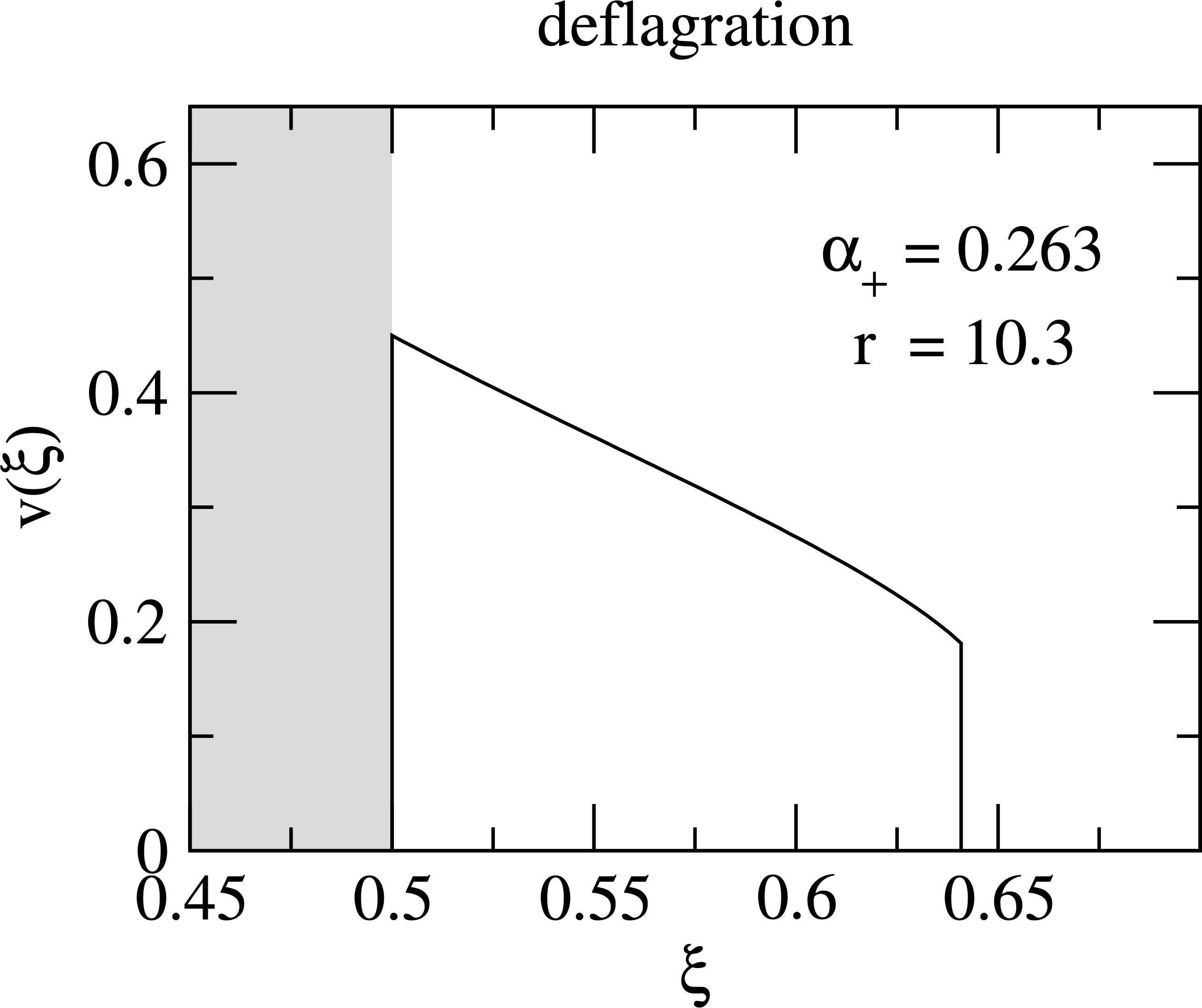}
    \includegraphics[width=0.335\linewidth]{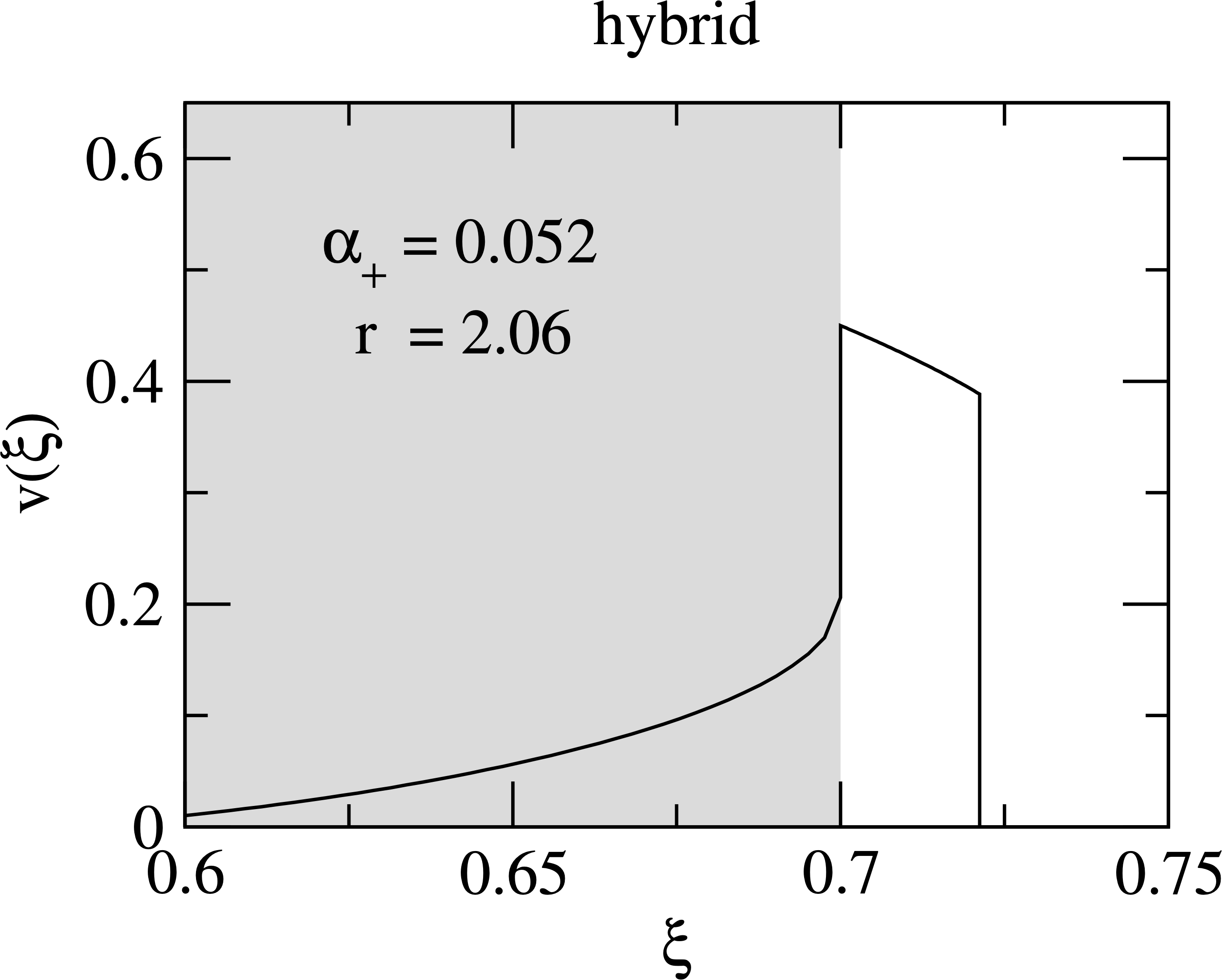}
    \includegraphics[width=0.32\linewidth]{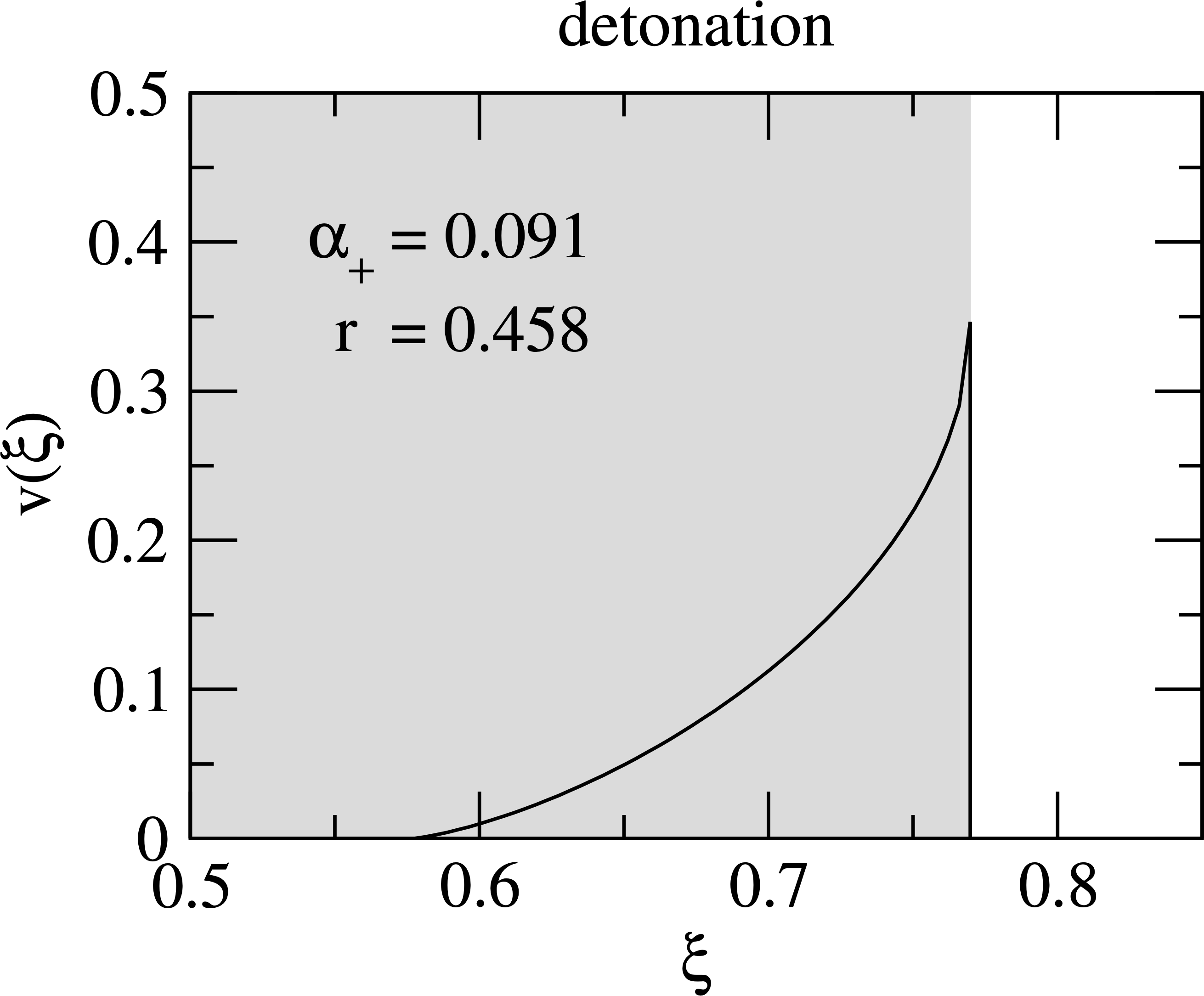}
    \includegraphics[width=0.6\linewidth]{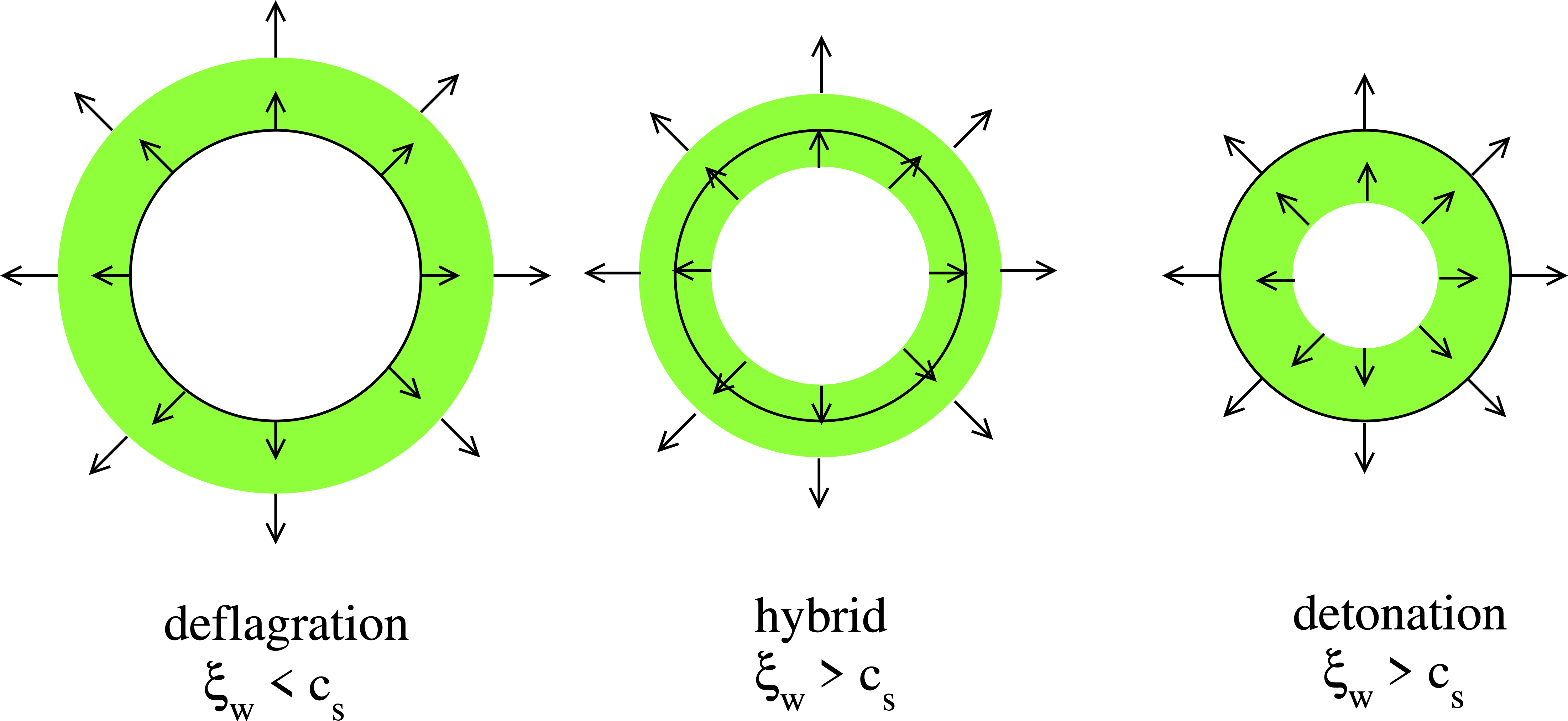}
    \caption{Illustrations of different types of reaction front, obtained from Ref.~\cite{Espinosa:2010hh}}
    \label{fig:wave fronts}
\end{figure}
The efficiency and spatial structure of the fluid motion generated by an expanding bubble depend strongly on how the wall propagates through the plasma. Different hydrodynamic regimes produce qualitatively different velocity, temperature, and enthalpy profiles and therefore lead to different energy budgets and GW sources. In this section, we classify these propagation regimes and show how their fluid profiles follow from energy-momentum conservation and relativistic hydrodynamics.

The bubble wall acts as a reaction front, separating regions with different vacuum expectation values of the scalar field, (say) $\langle \phi \rangle = 0$ outside and $\langle \phi \rangle \neq 0$ inside. This implies different particle masses and thermodynamic properties on either side. Thus, the fluid is both chemically and physically distinct on both sides. This differs from a shock front, which occurs within the same phase and involves abrupt changes in macroscopic quantities such as pressure, temperature, and density, typically accompanied by entropy production. While the bubble wall is a reaction front, it can generate shocks in the surrounding plasma due to the fluid’s dynamical response. The dynamics of the bubble wall can be classified depending on its velocity relative to the speed of sound, namely\footnote{For more details on field-fluid models for wall behavior and energy budget of phase transitions, we refer to Refs.~\cite{Espinosa:2010hh,Giese:2020rtr,Giese:2020znk}.}
\begin{itemize}
    \item \textit{Detonations:} the wall is supersonic, and the fluid in front remains unperturbed since information cannot propagate ahead of the wall. The wall is ``pulling'' the fluid; there is a rarefaction wave behind. 
    \item \textit{Deflagrations:} the wall is subsonic, and pressure disturbances propagate ahead of it, so the fluid is already in motion when it reaches the wall. The wall is ``pushing'' the fluid, generating a compression wave.
    \item \textit{Hybrid solutions:} intermediate cases where the wall is supersonic but still induces a compression wave in front, in addition to a rarefaction wave behind.
\end{itemize}

\begin{figure}[t!]
    \centering
    \includegraphics[width=0.99\linewidth]{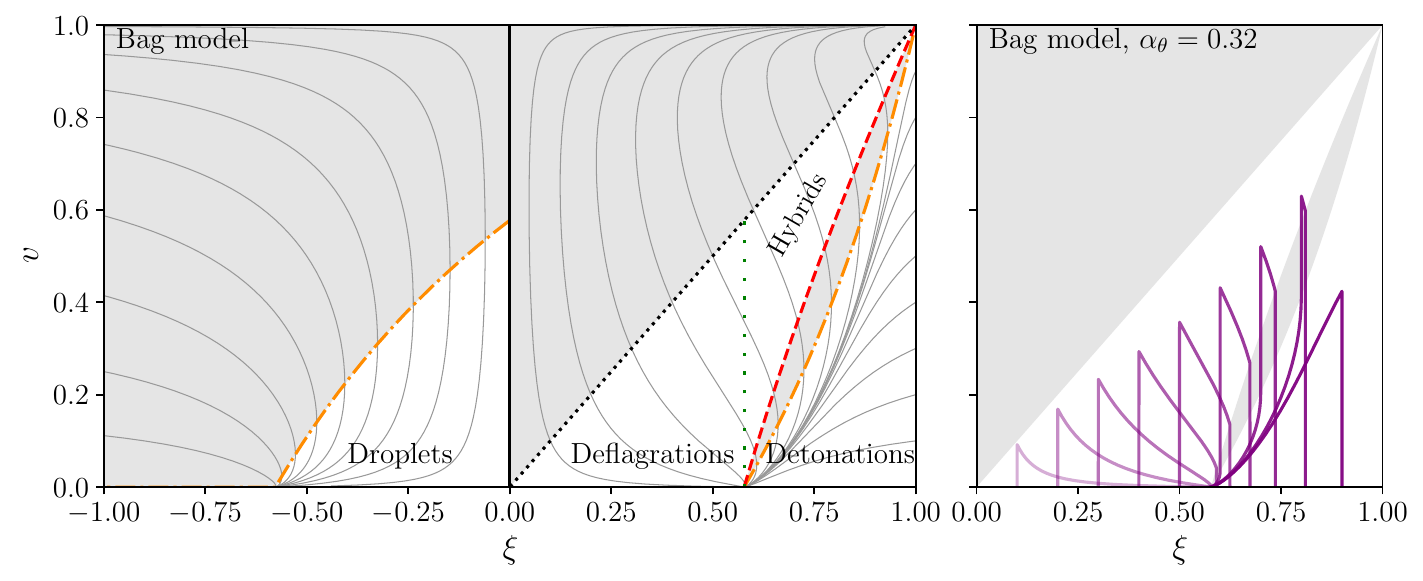}
    \caption{\textit{Left:} Solution space for the fluid velocity profile in~\Cref{eq:fluidVelProf}, based on a similar figure in Ref.~\cite{Cutting:2022zgd}.
    \textit{Right:} Example bubble solution curves for $\alpha  =0.32$, showing deflagrations, hybrids and detonations on the same axes as the left-hand plot. Figure generated using PTtools~\cite{Maki:2025ykv}, assuming a bag model equation of state.
    }
    \label{fig:fluid_profiles}
\end{figure}

These different regimes are summarized in~\Cref{fig:wave fronts} and determine how energy is distributed between the scalar field and the plasma, which is crucial for analyzing GW production. As anticipated above, away from the wall, the fluid equations exhibit scale invariance due to the absence of an intrinsic length scale. As a result, solutions are self-similar and depend only on the variable $\xi = r/t$, a function of distance from the center of the bubble and time since nucleation, as defined in~\Cref{eq: xi_def}. In this regime, the relativistic Euler equations reduce to an ordinary differential equation for the fluid velocity profile $v(\xi)$ in the frame of the bubble center,
\begin{equation}
    \frac{2v}{\xi}=\gamma^2 (1 - v\xi)\left[\frac{\mu^2}{c_s^2} - 1\right]\frac{dv}{d\xi}\,,
    \label{eq:fluidVelProf}
\end{equation}
where $\gamma = (1 - v^2)^{-1/2}$, $c_s$ is the speed of sound in the plasma, and $\mu$ the Lorentz-boosted fluid velocity, i.e.
\begin{equation}
    \mu(\xi,v) = \frac{\xi - v}{1 - \xi v}\,.
\end{equation}
Once $v(\xi)$ is determined, other thermodynamic quantities such as temperature and enthalpy profiles can be obtained. The bubble wall acts as a discontinuity, and energy-momentum conservation,
\begin{equation}
\partial_\mu T^{\mu\nu} = 0\,,
\end{equation}
implies matching conditions across the wall~\cite{Steinhardt:1981ct,Espinosa:2010hh}. In the wall frame, these read
\begin{equation}
\label{eq:junction_conditions}
    w_+ v_+^2 \gamma_+^2 + p_+=w_- v_-^2 \gamma_-^2 + p_-,\qquad w_+ v_+ \gamma_+^2 = w_- v_- \gamma_-^2\,,
\end{equation}
where $w = \epsilon + p$ is the enthalpy density. These equations ensure continuity of momentum and energy flux across the wall and determine the fluid velocities on both sides. To close the system, one must specify an equation of state (e.g.\ the bag model, where $c_s^2 = 1/3$) and a measure of the phase transition strength, typically denoted by $\alpha$. With these ingredients (plus the wall velocity and the metastable phase temperature), we can solve for $v_+$, which gives a starting point on the solution curves in~\Cref{fig:fluid_profiles}. Specifying the starting point and following the curves downwards, we obtain the fluid profile. The fluid velocity is at its greatest in the vicinity of the bubble wall. For a deflagration, the wall `pushes' the plasma ahead of it, so the nontrivial fluid profile lies predominantly outside the bubble, at $\xi>v_{\rm wall}$. For a detonation, the fluid in front of the wall remains unperturbed, while the plasma behind the wall is set into motion. The corresponding profile therefore lies inside the bubble, at $\xi<v_{\rm wall}$. This explains how the solution curves in~\Cref{fig:fluid_profiles} should be positioned relative to the wall and agrees with the configurations shown in the upper panels of~\Cref{fig:wave fronts}.

The largest velocity occurs close to the wall. Therefore, to understand the fluid profile shape, for deflagrations the fluid profile derived from the figure is ``placed'' outside the wall to the right (the fluid is being pushed), while for detonations it is ``placed'' inside the wall to the left (the fluid is being pulled), as seen by comparing with the upper panel of~\Cref{fig:wave fronts}. 

\paragraph{Summary.} An expanding bubble wall is a reaction front whose interaction with the plasma can produce detonation, deflagration, or hybrid hydrodynamic solutions. Away from the wall, the absence of an intrinsic length scale leads to self-similar fluid profiles depending only on $\xi=r/t$. Energy-momentum conservation supplies matching conditions across the wall, while the equation of state and transition strength close the system and determine the fluid velocities and thermodynamic profiles. These different wave-front configurations control where bulk fluid motion develops and how the released energy is distributed, making them essential ingredients in predictions of the resulting GW spectrum.
%
%%%%%%%%%%%%%%%%%%%%%%%%%%%%%%%%%%%%%%%%%%%%%%%%%%%%%%

%
%%%%%%%%%%%%%%%%%%%%%%%%%%%%%%%%%%%%%%%%%%%%%%%%%%%%%%
%
\subsection{Hydrodynamic simulation and GW production}
\begin{figure}[t!]
    \centering
    \includegraphics[width=0.6\linewidth]{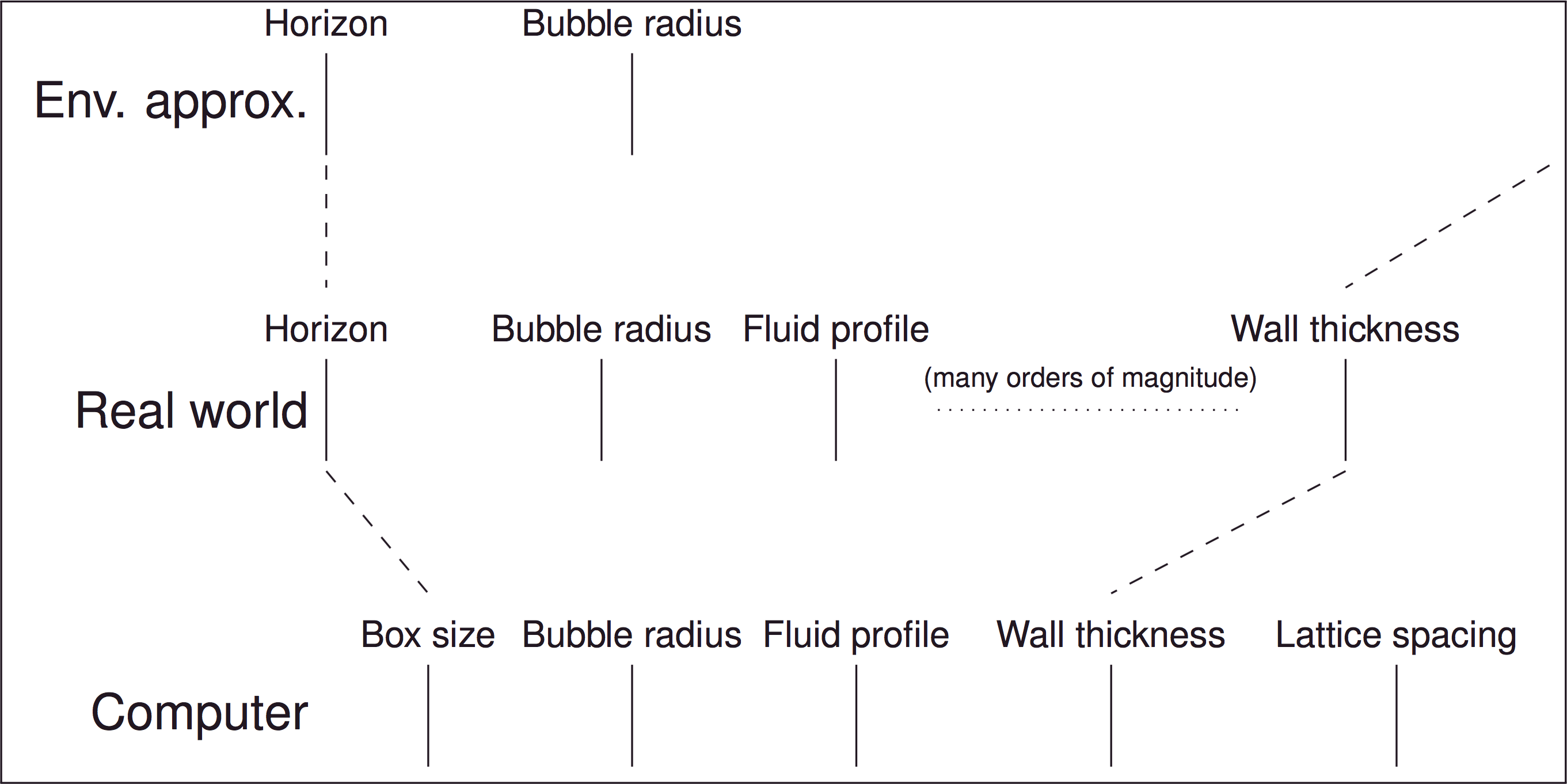}
    \caption{Scales present in phase transitions and corresponding calculations.}
    \label{fig:scales}
\end{figure}

The interaction between the scalar field and the plasma generates reaction fronts, inducing pressure gradients and bulk fluid motion. After bubbles collide, the dominant outcome is the formation of long-lived sound waves in the plasma. These correspond to coherent fluid motion and provide a sustained source of anisotropic stress, making them the primary contributor to GW production. At later times, nonlinear effects cause sound waves to steepen into shocks, eventually leading to turbulence and dissipation. Thus, the energy flow proceeds as
\begin{equation}
\text{vacuum energy} \;\rightarrow\; \text{bulk flow (sound waves)} \;\rightarrow\; \text{shocks/turbulence} \;\rightarrow\; \text{damping}\,.
\end{equation}
Simulating such transitions presents a severe challenge due to the large hierarchy of scales, since the horizon scale $H_*^{-1}$, the bubble size, the fluid profiles, and the microscopic wall thickness can differ by many orders of magnitude. Numerical simulations, however, are limited by finite box sizes and lattice resolution. As a result, it is not possible to capture all scales simultaneously, as shown in~\Cref{fig:scales}, and one must adopt approximations such as focusing on fluid dynamics or using simplified models. Reliable predictions, therefore, require combining simulations with analytical input.

As mentioned above, the scalar field $\phi$ is evolved according to~\Cref{eq: phi eom}. Introducing the conjugate momentum $\pi = \dot{\phi}$, the system can be discretized using a leapfrog scheme, namely
\begin{align}
    \phi(x,t+\delta t) & =\phi(x,t)+\delta t\, \pi(x,t+\delta t/2)\, \\ 
    \pi(x,t+\delta t/2) & =\frac{1}{1-z}\left[(1+z)\pi(x,t-\delta t/2)+\delta t\left(\nabla^2 \phi-\frac{\partial V_{\mathrm{eff}}}{\partial \phi}+\eta\, u^i \partial_i \phi\right)\right]\,,
\end{align}
with $z = -\delta t\, \eta \gamma$; here $\gamma$ is the relativistic gamma factor associated with the fluid $u^i$ at the coordinates of $\phi$ and $\pi$. This scheme ensures stable and accurate evolution of both wave propagation and dissipative effects. On the other hand, the relativistic fluid evolves according to~\Cref{eq: fluid eom}.

Due to the nonlinear and hyperbolic nature of these equations, operator-splitting methods are used, namely, each timestep is decomposed into steps such as~\cite{Wilson:2003aot}:
\begin{enumerate}
    \item pressure acceleration ($-\nabla p$),
    \item velocity update,
    \item pressure work (energy update),
    \item advection of conserved quantities,
    \item velocity update (again),
    \item pressure work (again).
\end{enumerate}
This splitting isolates physical processes (forces, transport, energy exchange) and ensures numerical stability and second-order accuracy\footnote{The SCOTTS code~\cite{SCOTTScode} currently omits the second velocity and pressure work updates, closer to Ref.~\cite{CentrellaWilson2}.}. In the presence of the scalar field one must also take into account the damping term and update the equation of state.

On the gravitational side, the metric perturbations are obtained by solving the linearized Einstein equations,
\begin{equation}
    -\ddot{h}_{ij} + \nabla^2 h_{ij}=16\pi G\, T^{\mathrm{TT}}_{ij}\,,
\end{equation}
with the source given by
\begin{equation}
    T^{\mathrm{source}}_{ij}=\partial_i \phi \partial_j \phi+w\, u_i u_j\,,
\end{equation}
and TT denoting the transverse-traceless component of the tensor. More specifically, the tensor 
\begin{equation}
    \Lambda_{ij,lm} \equiv P_{il}P_{jm} - \tfrac{1}{2} P_{ij}P_{lm}\,,
\end{equation}
defines a projection operator that extracts the transverse-traceless component of any symmetric tensor $S_{lm}$ via $S^{\mathrm{TT}}_{ij} = \Lambda_{ij,lm} S_{lm}$, with 
\begin{equation}
    P_{ij} = \delta_{ij} - \hat{k}_i \hat{k}_j
\end{equation}
the transverse projector, which removes components along the propagation direction $\hat{k}$. Physically, this is essential because only the transverse-traceless part of the energy-momentum tensor sources GWs.
It is common to define the GW power per logarithmic frequency interval
\begin{equation}
    \frac{d \,\rho_\text{GW}}{d \, \log k } =\frac{c^2}{32\pi G V} \frac{k^3}{(2\pi)^3} \int \mathrm{d}\Omega\,\dot{h}_{ij}^\text{TT}(\mathbf{k})\dot{h}_{ij}^\text{TT} (-\mathbf{k}) \,,
\end{equation}
which is sometimes called the \textit{gravitational wave power spectrum} by cosmologists, and computing it within a simulation requires four main steps (we refer the reader to Ref.~\cite{Garcia-Bellido:2007fiu} for more details). First, the harmonic-gauge, position-space wave equation 
\begin{equation}
    \nabla^2 h_{ij} (\mathbf{x},t) - \frac{\partial}{\partial t^2}h_{ij}(\mathbf{x},t) = 8 \pi G T_{ij}^\text{source}(\mathbf{x},t)
\end{equation}
is evolved using the relevant $T_{ij}^{\text{source}}$ of the ``source system''. Second, since the projection to TT-gauge requires computationally expensive Fourier transforms, it is projected only when a measurement is desired as
\begin{equation}
     h^{\text{TT}}_{ij}(\mathbf{k},t_\text{meas}) = \Lambda_{ij,lm}(\hat{\mathbf{k}})h^{lm}(\mathbf{k},t)\,.
\end{equation}
In other words, the wave equation can be solved using e.g. a leapfrog discretization, where
\begin{equation}
    h_{ij}(x,t+\delta t)=h_{ij}(x,t)+\delta t\, \dot{h}_{ij}(x,t+\delta t/2)\,,
\end{equation}
\begin{equation}
    \dot{h}_{ij}(x,t+\delta t/2)=\dot{h}_{ij}(x,t-\delta t/2)+\delta t\left[\nabla^2 h_{ij}+16\pi G\, T_{ij}\right]\,,
\end{equation}
and with the TT-projection performed only at the desired time.
Third, the energy density or the power spectrum is measured through 
\begin{equation}
    \rho_{\mathrm{GW}}=\frac{1}{32\pi G}\left\langle\dot{h}^{\mathrm{TT}}_{ij}\dot{h}^{\mathrm{TT}}_{ij}\right\rangle\,.
    \label{eq:GWenergyDensity}
\end{equation}
Conceptually, the simulation pipeline is
\begin{equation}
    (\phi, u^\mu)\;\longrightarrow\;T_{ij}(x,t)\;\longrightarrow\;h_{ij}(x,t)\;\longrightarrow\;\rho_{\mathrm{GW}}\,.
\end{equation}
Then, as will be explained in \Cref{sec: GWs with LISA}, the resulting GW signal must be red-shifted to the present day to yield the observable quantity $\Omega_{\mathrm{GW}} h^2$.

\paragraph{Summary.} Coupled scalar-field and hydrodynamic simulations describe how the energy released during a first-order phase transition is transferred into bulk fluid motion, long-lived sound waves, and eventually shocks and turbulence. The resulting scalar gradients and fluid flows provide the anisotropic stress that sources tensor perturbations through the linearized Einstein equations. Numerically evolving the field, fluid, and metric perturbations, followed by a transverse-traceless projection, therefore provides the GW energy density and power spectrum at the time of production. Because the full hierarchy of physical scales cannot be resolved simultaneously, these simulations necessarily rely on controlled approximations and complementary analytical input. The resulting spectrum must finally be redshifted to determine the signal observable today.
\subsection{Energy budget in phase transitions}
\label{sec:thermo}
The hydrodynamic solutions discussed above determine how the plasma responds to an expanding bubble, but predicting the resulting GW signal also requires knowing how much energy is released and how that energy is partitioned. These questions are governed by the thermodynamics of the two phases. In this section, we introduce the free-energy and energy-density differences that characterize the transition, define commonly used measures of its strength, and discuss the efficiency with which the released energy is converted into bulk fluid motion.

By now, we have understood how bubbles nucleate, that they expand with a finite velocity, and that fluid shells form around the bubble. The question remaining is to which extent the phase transition heats the plasma. At finite temperature, the relevant thermodynamic quantity is the free energy density $f \equiv -p$ (see \Cref{sec:propatcoexist}). This represents the total energy available to drive the transition and acts as a pressure difference across the wall (but the resultant \textit{force} on the wall will depend on how the particles interact with the wall~\cite{Espinosa:2010hh}). We can also define the entropy density $s$, internal energy $e$ and enthalpy density $w$ for our system through the equations
\begin{equation}
s \equiv \frac{\partial p}{\partial T}, \quad e \equiv T \frac{\partial p}{\partial T} -p, \quad w \equiv T \frac{\partial p}{\partial T}.
\end{equation}

The latent heat is related to the difference in free energy and entropy density via \Cref{eq:latentheat}
\begin{equation}
    L = \left. -T \frac{d}{dT} \Delta f \right|_{T_c}  = T_c \Delta s\,,
\end{equation}
and measures the total energy released per unit volume when converting one phase into the other at coexistence. From the expressions above, we can see that it is in fact an \textsl{enthalpy} difference.

Various definitions of the phase transition strength, $\alpha$, have been used in the literature over the years. In Ref.~\cite{Steinhardt:1981ct}, the ratio
\begin{equation}
\alpha_\epsilon=\frac{\epsilon}{\rho_\text{rad}(T)}= \frac{\epsilon}{a_+ T_+^4} 
\end{equation}
of the vacuum energy $\epsilon$ to the internal (thermal) energy of the plasma was first proposed, in the context of a bag model equation of state:
\begin{align}
p_+ & = \frac{1}{3} a_+ T_+^4 - \epsilon \,, &  e_+  & = a_+ T_+^4 + \epsilon & & \text{in the metastable phase,} \\
p_- & = \frac{1}{3} a_- T_-^4\,, & e_- & = a_- T_-^4 & & \text{in the stable phase,}
\end{align}
where $\pm$ denote the metastable and stable phases respectively, the coefficients $a_\pm$ depend on the effective relativistic degrees of freedom in either phase and we have $a_+ > a_{-}$.

`Energy budget' analyses typically use simplified equations of state like this. Therefore, definitions of $\alpha$ which are better able to match more realistic particle physics models to these simplified models have been developed, keeping in mind that the strength is important for determining the hydrodynamics of the phase transition.

\begin{figure}[t!]
    \centering
    \includegraphics[width=0.6\linewidth]{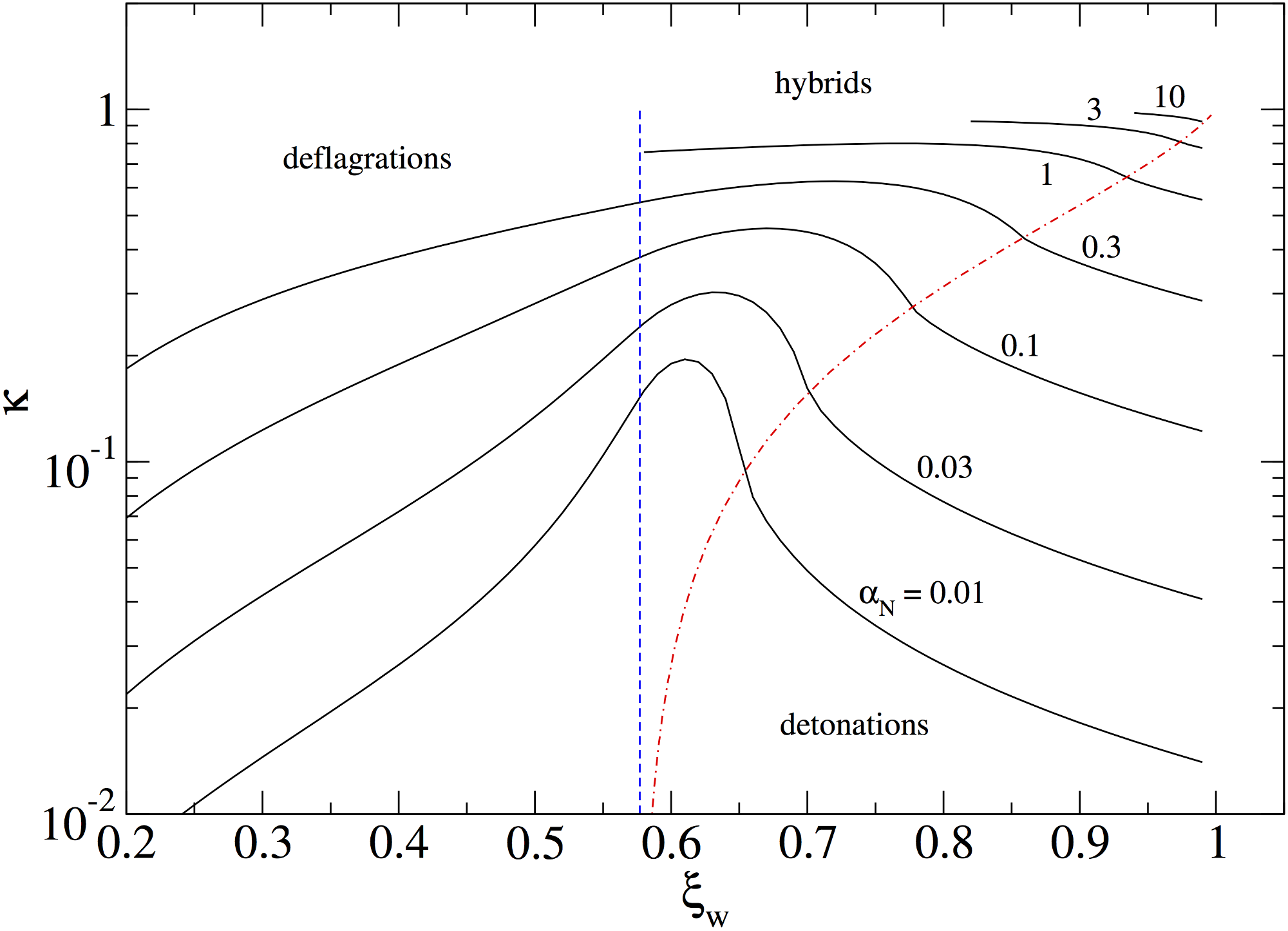}
    \caption{Efficiency curves from Ref.\,\cite{Espinosa:2010hh} for different phase transition strengths $\alpha$.}
    \label{fig:indepKappaAll}
\end{figure}

Besides the bag model-specific $\alpha_\epsilon$, three choices have been widely used in the literature. The first is~\cite{Espinosa:2010hh,Caprini:2019egz}
\begin{equation}
\alpha_e = \frac{\Delta e}{\rho_\text{rad}(T)} \,,
\end{equation}
where $\Delta e$ is the difference in energy between the two phases. Another commonly used definition of the phase transition strength is
\begin{equation}
    \alpha_L =\frac{L(T)}{\rho_{\mathrm{rad}}(T)}
\end{equation}
measuring how much of the energy density of the Universe was stored as latent heat in the phase transition. A third, more robust definition
uses \Cref{eq:traceanomaly}, the \textit{trace anomaly} (the trace of the energy-momentum tensor of a perfect fluid).
\begin{equation}
    \theta = e - 3p\,,
\end{equation}
leading\footnote{Sometimes $\theta$ is defined with a factor of $1/4$, which would need to be compensated for in this definition.} to
\begin{equation}
    \label{eq:alpha_theta}  
    \alpha_\theta=\frac{\Delta \theta}{3 w_+}.
\end{equation}
Note that $\rho_\text{rad} = 3w/4$.
This definition is accessible in nonperturbative calculations~\cite{Gould:2026sru} and is equivalent to $\alpha_\epsilon$ when the bag equation of state is used. As shown in Refs.~\cite{Giese:2020rtr,Giese:2020znk}, it can be generalized straightforwardly to models where the speed of sound is different in the stable phase, at least for detonations. Under some mild assumptions (such as only small temperature changes), such a `template model' is sufficient to fully describe the hydrodynamics of the phase transition.
Importantly, not all released energy is converted into fluid motion, which motivates the definition of the \textit{efficiency} factor $\kappa_f$, which for an isolated bubble profile $v(\xi)$ (c.f. \Cref{eq:fluidVelProf}) with the bag model equation of state, is given by~\cite{Kamionkowski:1993fg,Espinosa:2010hh,Caprini:2019egz}
\begin{equation}
    \kappa_f = \frac{3}{\epsilon v_w^3}\int   w(\xi) v^2 \gamma^2 \xi^2 \, \mathrm{d}\xi
\end{equation}
which measures the fraction of latent heat converted into bulk kinetic energy. The combination $K = \kappa_f \alpha/(1+\alpha)$ determines the fraction of the total energy density that ends up as fluid kinetic energy and therefore sources GWs. Roughly, $\kappa_\mathrm{f} \alpha_T \approx\overline{U}_f^2$, the weighted mean fluid velocity as the transition completes. More accurately, it can be computed either from spherical simulations or by directly solving for it. An example of the latter is shown in~\Cref{fig:indepKappaAll}.
\subsubsection{Reheating in supercooled phase transitions}

\begin{figure}[t!]
    \centering
    \includegraphics[width=0.6\linewidth]{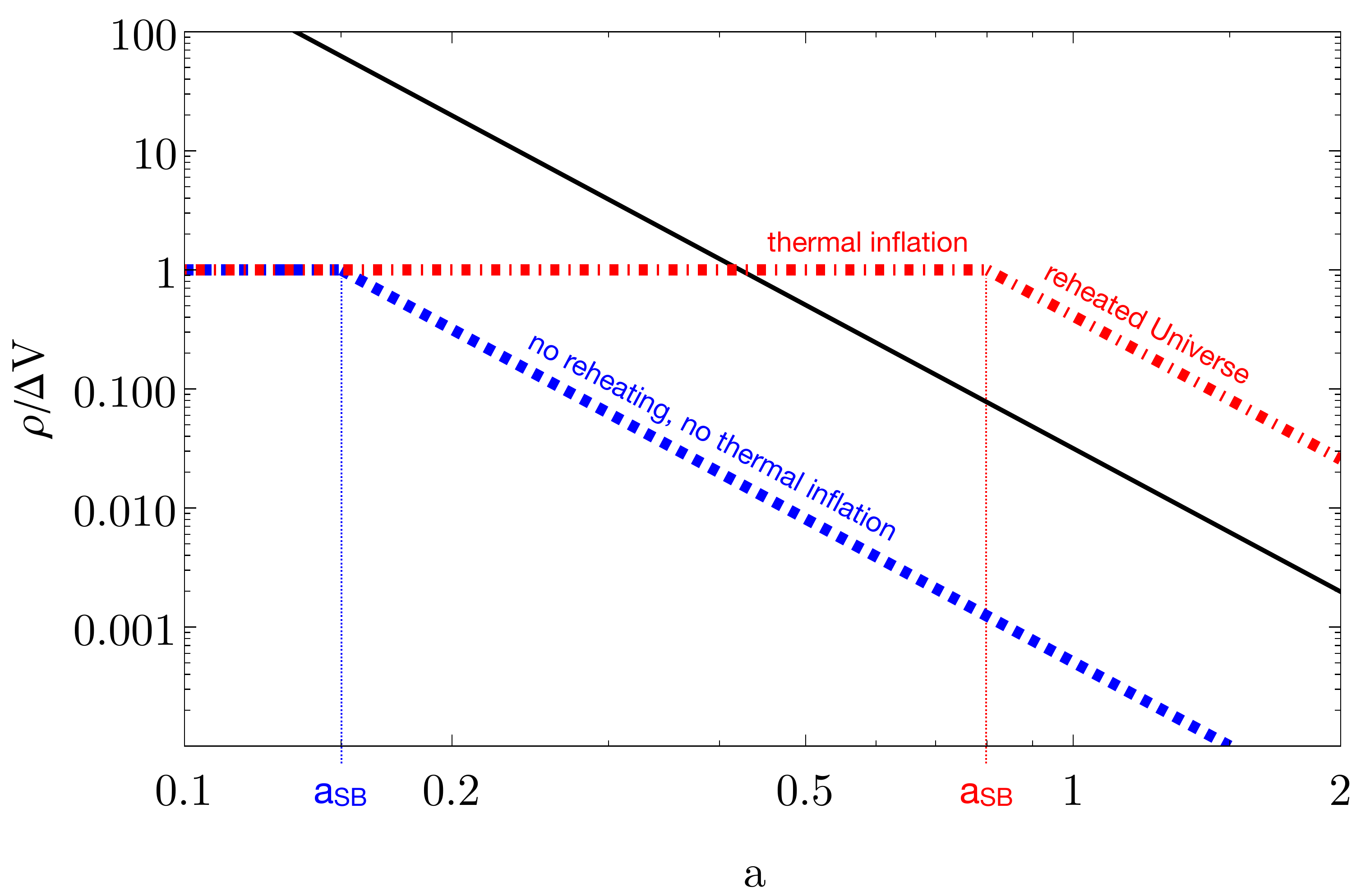}
    \caption{Illustration of the onset of thermal inflation. With small supercooling, always $\Delta V < \rho_\text{SM}$ (blue dashed line), and a standard cosmological history is expected. If the phase transition is strongly supercooled, vacuum energy can start dominating over the radiation energy density of the SM $\rho_\text{SM}$ (black line), the Universe entering a period of thermal inflation (red dotted-dashed line). Once the stored energy is released during the phase transition, the thermal bath will undergo reheating. The scale factor has an arbitrary normalization.}
    \label{fig:thermalInflation}
\end{figure}

Some of the energy released in the phase transition will reheat the plasma. For small supercooling, this is a negligible effect, since $\Delta V \ll \rho_\text{rad}(T_n)$. However, $\Delta V$ is a vacuum energy, and thus it remains constant while $\rho_\text{rad} \sim a^{-4}$ decreases with the scale factor. Thus, for sufficiently long supercooling, it is inevitable that the vacuum energy will start dominating, $\Delta V > \rho_\text{rad}(T_n)$ when $T_n \ll T_c$, and the Universe will enter a vacuum-dominated era called \textit{thermal inflation} (TI) \cite{Lyth:1995hj,Lyth:1995ka}, as illustrated in \Cref{fig:thermalInflation}.

Thermal inflation ends once the field reaches the true minimum, either via tunneling and bubble formation or through the growth of quantum fluctuations \cite{Lewicki:2021xku}.\footnote{It is not always a given that the phase transition completes. For instance, if the Universe expands faster than bubbles of true vacuum move towards each other, they will not meet; see e.g. Ref.~\cite{Athron:2022mmm} for a detailed account on the intricacies of supercooled phase transitions. This is reminiscent of the ``graceful exit'' problem of old inflation~\cite{Guth:1980zm}.} Naively, all available energy will reheat the Universe to temperature $T_{rh}$ as
\begin{equation}
    \Delta V \sim \Delta \rho \sim  T_{rh}^4 \, ,
\end{equation}
but in fact the post-transition temperature is determined only by the thermalized energy. If fractions $\kappa_f$ and $\kappa_\phi$ go into fluid motion and the wall, respectively, the thermal fraction is
\begin{equation}
    \Delta \rho_{\mathrm{thermal}}\sim(1 - \kappa_f - \kappa_\phi)\,\Delta \rho_{\mathrm{released}}\,.
\end{equation}
Thus, larger $\kappa_f$ leads to less reheating initially, although dissipation at later times can convert kinetic energy into heat.
\paragraph{Summary.} The thermodynamics of the two phases determines both the driving force of the transition and the amount of energy available for its subsequent dynamics. The latent heat and the strength parameter $\alpha$ quantify the energy released relative to the background plasma, while the efficiency factors $\kappa_f$ and $\kappa_\phi$ describe how this energy is partitioned between bulk fluid motion and the scalar-field walls. This partition controls both the strength of the resulting GW sources and the initial reheating of the plasma. 
%
%%%%%%%%%%%%%%%%%%%%%%%%%%%%%%%%%%%%%%%%%%%%%%%%%%%%%%
%
\section{Detecting GWs from primordial physics}\label{sec: GWs with LISA}

%%%%%%%%%%%%%%%%%%%%%%%%%%%%%%%%%%%%%%%%%%%%%%%%%%%%%%
%
\subsection{Redshifting the GW signal}
To relate GW signals produced in the early Universe to present-day observables, we must account for the cosmological expansion, which changes the GW frequency. In the following, we state the relevant concepts, see for a review e.g. Ref.\,\cite{Piattella:2018hvi}. 

On large scales, the Universe is well described by the Friedmann--Lema\^itre--Robertson--Walker (FLRW) metric, with a perfect fluid characterized by energy density $\rho$ and pressure $p$. The evolution of the scale factor $a(t)$ is governed by the Friedmann equations,
\begin{equation}
    \frac{\dot{a}^2 + k c^2}{a^2}=\frac{8\pi G \rho + \Lambda c^2}{3}\,,
\end{equation}
\begin{equation}
    \frac{\ddot{a}}{a} = -\frac{4\pi G}{3}\left(\rho + \frac{3p}{c^2}\right) + \frac{\Lambda c^2}{3}
\end{equation}
where $\dot{a} \equiv d a / dt$. In what follows, we assume a flat Universe ($k=0$) with negligible cosmological constant ($\Lambda=0$), appropriate for the radiation-dominated era relevant for early-Universe phase transitions. For a fluid with equation of state parameter $w = p/(\rho c^2)$, the scale factor evolves as
\begin{equation}
    a(t) \propto t^{\frac{2}{3(1+w)}}\,.
\end{equation}
During radiation domination, the equation of state is given by $w = 1/3$ and therefore 
\begin{equation}
    a(t) \propto \sqrt{t}\,,
\end{equation}
which shows that the Universe was expanding as time increased, stretching the GWs.

Now consider GWs produced at time $t_*$ with frequency $f_*$, when the scale factor is $a(t_*)$. Denoting the present time by $t_0$ and the corresponding scale factor by $a(t_0)$, the observed frequency today is redshifted according to
\begin{equation}
    f_0=\frac{a(t_*)}{a(t_0)}\, f_*\,.
\end{equation}
This redshift factor can be computed by making use of entropy conservation, namely
\begin{equation}\label{eq: s consv}
    s(t)\, a(t)^3 = \mathrm{const.}\,,
\end{equation}
where $s$ is the entropy density, which is related to the energy density and pressure by
\begin{equation}
    s = \frac{\rho + p}{T}=(w+1)\frac{\rho}{T}\,.
\end{equation}
The energy densities of relativistic bosons $\rho_b$ and fermions $\rho_f$ are given by 
\begin{equation}
    \rho_b = \frac{\pi^2}{30}g_*  T^4\qquad\mathrm{and}\qquad \rho_f = \frac{7}{8} \frac{\pi^2}{30} g_* T^4\,,
\end{equation}
with $g_*$ the effective number of relativistic degrees of freedom. Note that fermion degrees of freedom contain an additional factor $7/8$, which is related to the difference between Bose-Einstein and Fermi-Dirac distributions. Introducing the effective number of relativistic degrees of freedom contributing to entropy, $g_{*,s}(T)$,\footnote{The label $s$ is added since the definition of degrees of freedom carries different factors for $n,p$ and $\rho$, which however mainly becomes relevant when $m\lesssim T$.} one can then write (for bosons)
\begin{equation}
    s=\frac{2\pi^2}{45} g_{*,s}(T)\, T^3\,,
\end{equation}
and using entropy conservation (\Cref{eq: s consv}), the ratio of scale factors becomes
\begin{equation}
    \frac{a(t_*)}{a(t_0)}=\left(\frac{s(t_0)}{s(t_*)}\right)^{1/3}=\left(\frac{g_{*,s}(T_0)}{g_{*,s}(T_*)}\right)^{1/3}\frac{T_0}{T_*}\,.
\end{equation}
As the number of relativistic degrees of freedom has remained constant since recombination, we take $g_{*,s}(T_0)=3.91$ and set $T_0=2.726\,\mathrm{K}=234.4\,\mu\mathrm{eV}$, the CMB temperature. This leads to the estimate of the GW frequency today
\begin{equation}
    f_0\simeq8.0 \times 10^{-16}\,\left(\frac{100}{g_{*,s}(T_*)}\right)^{1/3}\left(\frac{100\,\mathrm{GeV}}{T_*}\right)\,f_*\,,
\end{equation}
normalized to typical values expected for a phase transition around the EW scale ($T\sim 100$ GeV, $g_\ast \sim 100$). One should note that although a larger initial temperature leads to a larger dilution, the initial frequency is also larger, which dominates the temperature scaling. To estimate the typical frequency $f_*$ at production, one assumes that the characteristic wavelength $\lambda_*$ is set by a relevant macroscopic scale, such as the Hubble radius at the time of the phase transition, so that $\lambda_* \lesssim H_*^{-1}$. The frequency peak of the GW signal is determined by the size of the largest bubbles, which are expected to be of horizon size. Larger bubbles are not possible since they would not be causally connected, but if bubbles only formed with sizes smaller than the horizon, a higher GW peak frequency would be predicted. The Hubble rate during radiation domination is obtained from the Friedmann equation,
\begin{equation}
    H_*^2\equiv \left(\frac{\dot{a}(t_\ast)}{a(t_\ast)}\right)^2=\frac{8\pi G}{3} \rho_*=\frac{8\pi G}{3}\frac{\pi^2}{30} \, g_*(T_*) \, T_*^4\,,
\end{equation}
which yields
\begin{equation}
    H_*=\frac{1}{M_{\mathrm Pl}}\sqrt{\frac{\pi^2}{90}}\sqrt{g_*(T_*)}\, T_*^2\,,
\end{equation}
where $M_\mathrm{Pl} = \sqrt{1/8 \pi G} = 2.44\times 10^{18}\, \mathrm{GeV}$ is the reduced Planck mass.
Expressing the characteristic emission wavelength as a fraction of the Hubble radius, $\lambda_* = B/H_* \propto 1/T_\ast^2$ with $B<1$, the present-day frequency becomes
\begin{equation}
    f_0\simeq2.7 \times 10^{-6}\frac{1}{B}\left(\frac{g_*(T_*)}{100}\right)^{1/6}\left(\frac{T_*}{100\,\mathrm{GeV}}\right)\,\mathrm{Hz}\,.
    \label{eq:GWfreq0}
\end{equation}
This shows that the observed frequency today is directly linked to the temperature of the phase transition and the number of relativistic degrees of freedom.\footnote{Sometimes this is thought of as ``redshifting'' the Hubble rate from the time of interest to today.} For instance, a GW signal sourced at the time of the QCD phase transition, when $T_{\rm QCD}\sim 0.1$ GeV and $g_*(T_{\rm QCD}) \sim 10$, will have a frequency $f_0\sim 10^{-8}$ Hz, which NANOGrav is sensitive to. In contrast, a GW signal sourced around the EW phase transition, where $T_{\rm EW}\sim 100$ GeV and $g_*(T_{\rm EW}) \sim 100$), will have a frequency $f_0\sim 10^{-5}$ Hz, which will be testable by LISA (see e.g. Ref.~\Cref{tab:GWfreq} for an overview of expected frequencies for phase transitions occurring at different epochs).
\begin{table}[t!]
\centering
\begin{tabular}{lccccc}
\hline
\textbf{Event} & \textbf{Time (s)} & \textbf{Temp (GeV)} & $g_*$ & \textbf{Frequency (Hz)} \\
\hline
QCD phase transition & $10^{-3}$ & $0.1$ & $\sim 10$ & $10^{-8}$ \\
EW phase transition  & $10^{-11}$ & $100$ & $\sim 100$ & $10^{-5}$ \\
???                  & $10^{-25}$ & $10^{9}$ & $\gtrsim 100$ & $100$ \\
End of inflation     & $\gtrsim 10^{-36}$ & $\lesssim 10^{16}$ & $\sim 100$ & $\lesssim 10^{8}$ \\
\hline
\end{tabular}
\caption{Cosmological events with characteristic times, temperatures, effective degrees of freedom, and minimal frequencies. From Ref.~\cite{Hindmarsh:2020hop}.}
\label{tab:GWfreq}
\end{table}

Whether a GW signal is observable does not only depend on the frequency but also on the magnitude of the energy density. Since GWs behave as radiation, their energy density redshifts as $a^{-4}$ and can be expressed in relation to the radiation energy density. This implies that the GW energy density today is given by
\begin{equation}
    \rho_{\mathrm{GW},0}=\rho_{\mathrm{GW}}\left(\frac{a(t_*)}{a(t_0)}\right)^4=\rho_{\mathrm{GW}}\left(\frac{g_{*,s}(T_0)}{g_{*,s}(T_*)}\right)^{4/3}\frac{\rho_{\mathrm{rad},0}}{\rho_{\mathrm{rad}}}\frac{g_*(T_*)}{g_*(T_0)}\,.
\end{equation}
It is convenient to express this in terms of the critical density $\rho_c = 3H_0^2/(8\pi G)$ and the normalized density parameters $\Omega_{\mathrm{GW}} = \rho_{\mathrm{GW}}/\rho_c$ and $\Omega_{\mathrm{rad}} = \rho_{\mathrm{rad}}/\rho_c$. Introducing the reduced Hubble parameter\footnote{By parametrizing the Hubble constant in this way, uncertainties related to the Hubble tension, i.e. related to the precise value of $H_0$, do not enter in the calculation.} $h$ via $H_0 = 100\,h\,\mathrm{km\,s^{-1}Mpc^{-1}}$, one obtains
\begin{equation}
    h^2 \Omega_{\mathrm{GW},0}=h^2 \Omega_{\mathrm{rad},0}\left(\frac{g_{*,s}(T_0)}{g_{*,s}(T_*)}\right)^{4/3}\frac{g_*(T_*)}{g_*(T_0)}\frac{\rho_{\mathrm{GW}}}{\rho_{\mathrm{rad}}}\,.
\end{equation}
Using $h^2\Omega_{\mathrm{rad},0} \simeq 4.18 \times 10^{-5}$ (including CMB photons and neutrinos), $g_{*,s}(T_0)=3.91$, $g_*(T_0)=3.36$, and defining the fraction of (radiation era) primordial energy turned into GWs as $C \equiv \rho_{\mathrm{GW}}/\rho_{\mathrm{rad}} \ll 1$, one finds
\begin{equation}
    h^2 \Omega_{\mathrm{GW},0}=4.18 \times 10^{-5} \left(\frac{3.91}{g_{*,s}(T_*)}\right)^{4/3}\frac{g_*(T_*)}{3.36}\, C\,.
\end{equation}
For $g_{*,s}(T_*) \simeq g_*(T_*)$, valid at high temperatures, this simplifies to
\begin{equation}
h^2 \Omega_{\mathrm{GW},0}\approx1.65 \times 10^{-5}\left(\frac{100}{g_*(T_*)}\right)^{1/3}C\,.
\end{equation}
\begin{figure}[t!]
    \centering
    \includegraphics[width=0.6\linewidth]{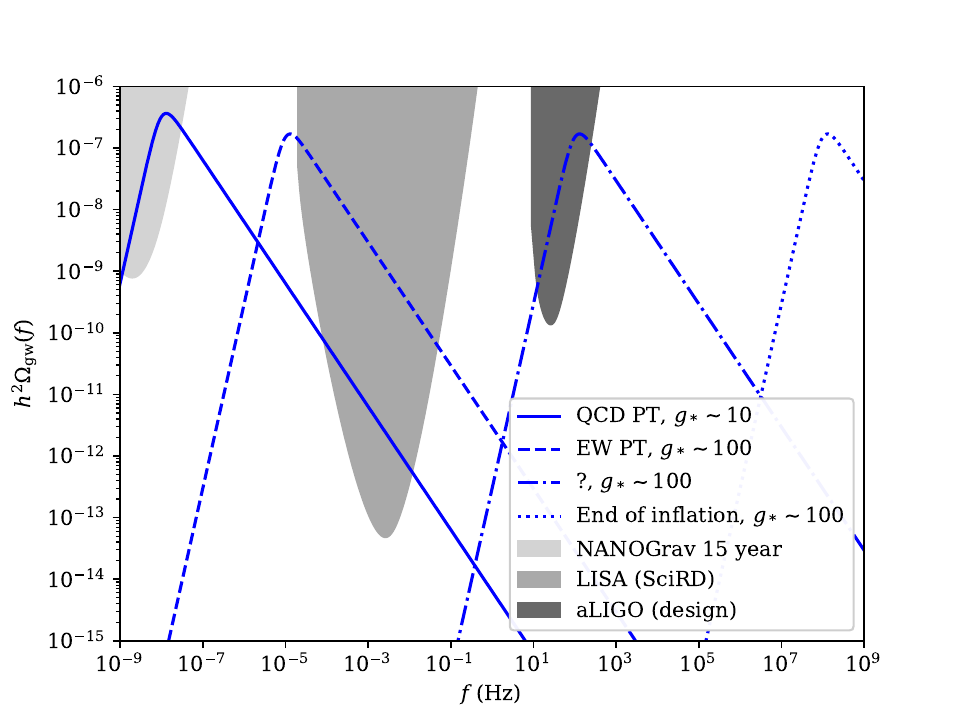}
    \caption{Optimistic examples of GW spectra based on~\Cref{tab:GWfreq}, along with (power-law integrated) sensitivities for various gravitational wave detectors. Here we have naively taken $C=0.02$ based on the value of the efficiency $\tilde{\Omega}_\infty \approx 0.017$ in Ref.~\cite{Correia:2025qif}. The LISA sensitivity will be discussed in detail in~\Cref{sec: GWs with LISA}. Based on a figure from Ref.~\cite{Croon:2024mde}.}
    \label{fig:ideal_sensitivity}
\end{figure}
Then, for an isotropic stochastic background with spectral shape $S(f,f_*)$, one can write
\begin{equation}
    \frac{1}{\rho_{\mathrm{rad}}}\frac{d\rho_{\mathrm{GW}}(f)}{d\ln f}=C\, S(f,f_*)\,,
\end{equation}
which is normalized to 
\begin{equation}
\label{eq:rhogw_norm}
    \frac{\rho_{\mathrm{GW}}}{\rho_{\mathrm{rad}}}=C \int \frac{\mathrm{d}f}{f} S(f,f_*)\,,
\end{equation}
and leads to the present-day spectrum
\begin{equation}
    h^2 \frac{d\,\Omega_{\mathrm{GW},0}}{d\ln f}\approx1.65\times 10^{-5}\left(\frac{100}{g_*(T_*)}\right)^{1/3}C\, S(f,f_*)\,.
\end{equation}
A commonly used (but rudimentary) ansatz for primordial gravitational wave signals is~\cite{Caprini:2009fx}
\begin{equation}
    S(f,f_*)=N\frac{(f/f_*)^3}{1 + (f/f_*)^4}\,,
\end{equation}
with normalization $ N\approx 0.9$ such that the integral in Eq.~\ref{eq:rhogw_norm} is 1, which yields
\begin{equation}
    h^2 \frac{d\,\Omega_{\mathrm{GW},0}}{d\ln f}\approx1.49 \times 10^{-5}\,\left(\frac{100}{g_*(T_*)}\right)^{1/3}
\frac{(f/f_*)^3}{1 + (f/f_*)^4}\, C\,.
\end{equation}
\Cref{fig:ideal_sensitivity} shows example spectra for the benchmark points specified in~\Cref{tab:GWfreq}.

\paragraph{Summary.} Cosmological expansion shifts a primordial GW signal to lower frequencies and reduces its energy density, with $f\propto a^{-1}$ and $\rho_{\rm GW}\propto a^{-4}$. Assuming adiabatic expansion, entropy conservation relates the scale-factor ratio to the production temperature and the effective number of relativistic degrees of freedom, allowing both the frequency and amplitude of the signal to be translated to present-day observables. The transition temperature determines the approximate frequency range of the GW today, while the initial fraction of radiation energy converted into GWs sets the overall amplitude. These relations connect spectra obtained from early-Universe simulations to the sensitivities of present and future GW experiments.
%
%%%%%%%%%%%%%%%%%%%%%%%%%%%%%%%%%%%%%%%%%%%%%%%%%%%%%%
%
\subsection{GWs from primordial physics}
The previous sections described how the dynamics of a first-order phase transition generate tensor perturbations and how the resulting spectrum is redshifted to the present day. Before considering the detailed properties of a particular source, it is useful to identify spectral features that follow more generally from causality and from the characteristic length and time scales of primordial processes. These features can be understood directly from the retarded Green's function solution of the linearized Einstein equations.

In momentum space, the TT metric perturbation is given by (see e.g. Ref.~\cite{Dufaux:2008dn} for more details)
\begin{equation}
    h_{ij}^{\mathrm{TT}}(\mathbf{k}, t)=16\pi G \, \Lambda_{ij,lm}\int_0^t dt'\, \frac{\sin[k(t-t')]}{k} \, T_{lm}(\mathbf{k}, t')\,.
\end{equation}
In the long-wavelength regime, $k \ll k_{\max}$ (where $k_{\max}$ is set by the characteristic scale of the source), the spatial dependence of the source becomes negligible, thus
\begin{equation}
    T_{lm}(\mathbf{k}, t) \simeq T_{lm}(0, t)\,.
\end{equation}
If, in addition, the source evolves on timescales shorter than the GW oscillation timescale $1/k$, the kernel $\sin[k(t-t')]$ varies slowly over the integration and can be approximated as constant. In this limit, the solution simplifies to
\begin{equation}
    h_{ij}^{\mathrm{TT}}(\mathbf{k}, t)\propto\int_0^t dt'\, T_{lm}(0, t')\,,
\end{equation}
and becomes independent of $k$. The GW energy density scales as
\begin{equation}
    \rho_{\mathrm{GW}} \sim k^2 |h(k)|^2\,,
\end{equation}
and including the phase space factor $k^3$, one obtains the universal infrared behavior
\begin{equation}
    \frac{d\rho_{\mathrm{GW}}}{d\log k} \propto k^3\,.
\end{equation}
This $k^3$ scaling is a general consequence of causality, i.e. long-wavelength modes are insensitive to the detailed spatial structure of the source and only probe its overall time dependence. In other words, at sufficiently long sub-horizon scales, all that matters is how long the source is on for.

At higher wavenumbers, but still below peak wavenumber, the behavior changes depending on the time structure of the source. If the source varies slowly compared to the oscillatory kernel, the sine factor can no longer be approximated as constant. Instead, the time integral retains the oscillatory dependence, leading to an additional suppression factor of $1/k$ in the amplitude,
\begin{equation}
    h(k) \sim \frac{1}{k}\,.
\end{equation}
In this case, the energy density scales as, see e.g. Refs.~\cite{Dufaux:2008dn,Caprini:2009fx,Sharma:2023mao},
\begin{equation}
    \frac{d\rho_{\mathrm{GW}}}{d\log k} \propto k\,.
\end{equation}
These generic features appear in a wide range of primordial sources, including first-order phase transitions, and are key to interpreting the shape of the GW spectrum.

\paragraph{Summary.} The shape of a primordial GW spectrum reflects whether a given wavelength can resolve the spatial and temporal structure of its source. At sufficiently small wavenumbers, causality prevents long-wavelength modes from probing the internal structure of a source with finite correlation length, leading to the universal infrared scaling $d\rho_{\rm GW}/d\log k\propto k^3$. At shorter wavelengths, the oscillatory response of the metric becomes sensitive to the duration and coherence of the source, and the spectral scaling can change, yielding the intermediate $k^1$ behavior under the assumptions considered above. The positions of the spectral breaks and the corresponding slopes therefore carry information about the characteristic scales and dynamics of the primordial source.

\begin{figure}[t!]
    \centering
    \includegraphics[width=0.5\linewidth]{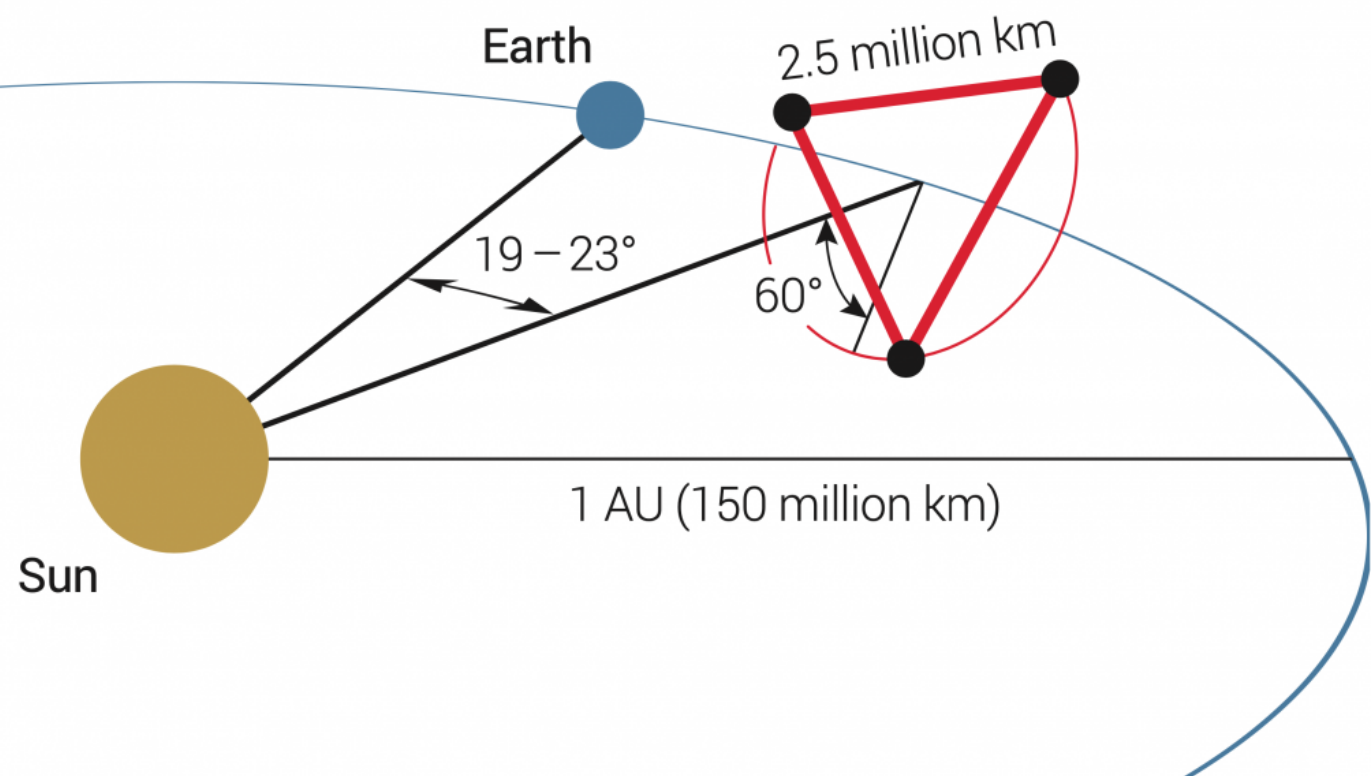}
    %\hfill
    \hspace{1cm}
    \includegraphics[width=0.35\linewidth]{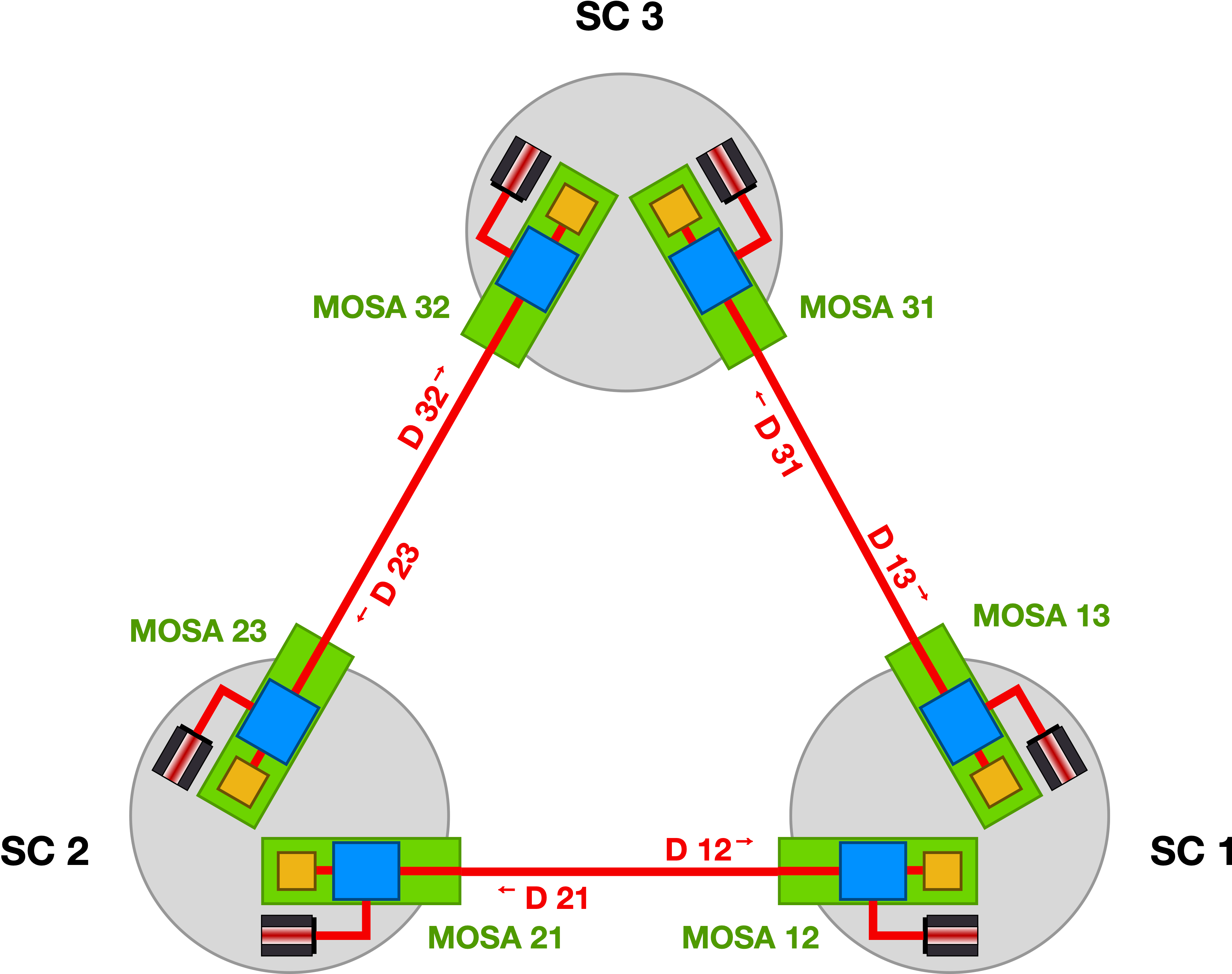}
    \caption{\textit{Left:} Schematic image of the LISA orbit, obtained from Ref.~\cite{LISA:2017pwj}. \textit{Right:} LISA setup (SC: spacecraft; MOSA: movable optical sub-assembly; optical bench in blue and test mass in yellow), obtained from Ref.~\cite{Bayle:2021mue}}
    \label{fig:LISA}
\end{figure}
%
%%%%%%%%%%%%%%%%%%%%%%%%%%%%%%%%%%%%%%%%%%%%%%%%%%%%%%
%
\subsection{LISA}
\begin{figure}[t!]
    \centering
    \includegraphics[width=0.8\linewidth]{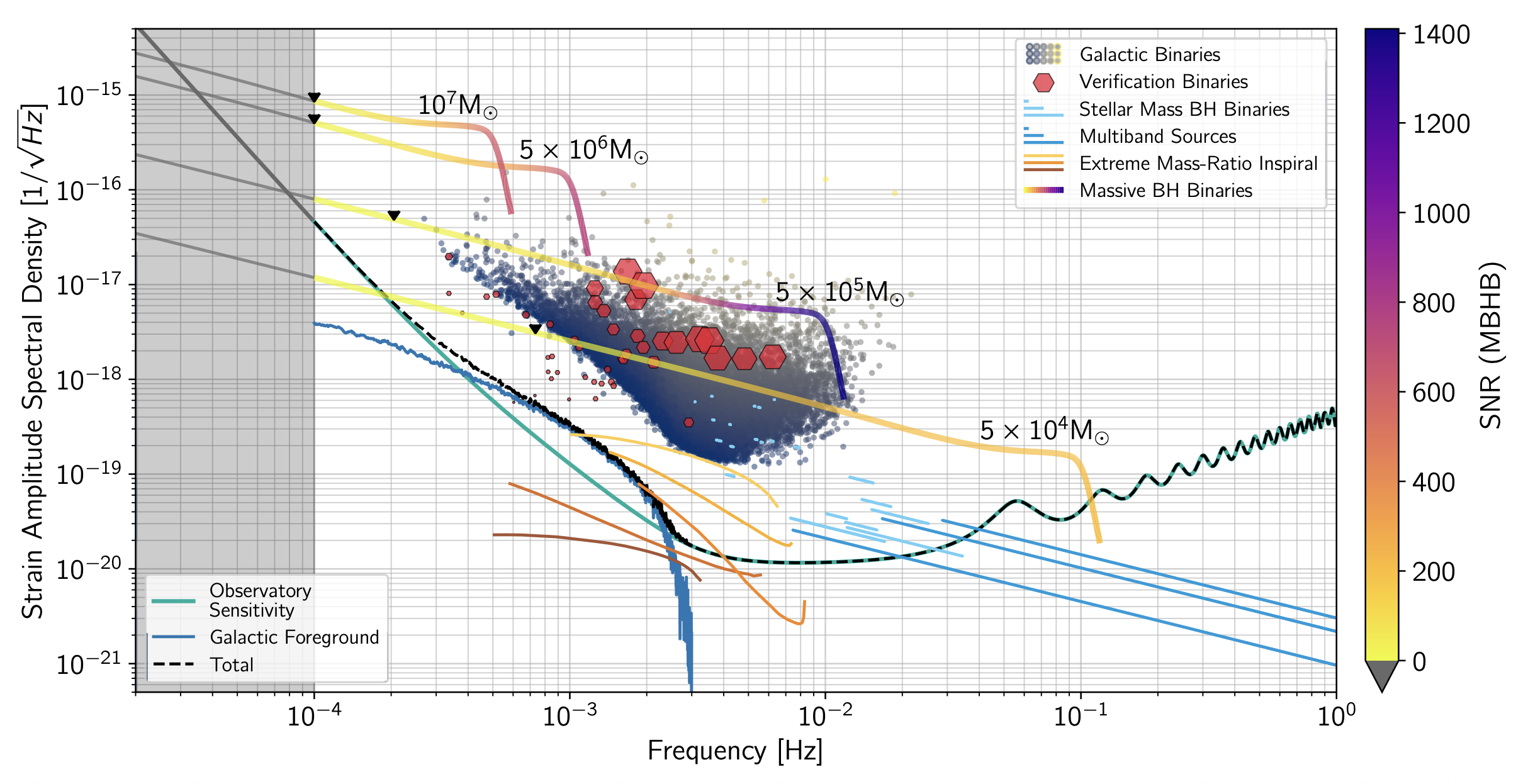}
    \caption{Sensitivity curve of LISA and astrophysical examples of GW sources, obtained from Ref.~\cite{LISA:2024hlh}.}
    \label{fig:LISAsignals}
\end{figure}

The \textit{Laser Interferometer Space Antenna} (LISA)~\cite{2017arXiv170200786A,LISA:2024hlh} is a planned space-based GW observatory, developed as an ESA mission with NASA contributions and currently scheduled for launch in the 2030s. The detector consists of three spacecraft arranged in an equilateral triangle, as depicted in the left panel of~\Cref{fig:LISA}, with arm lengths of approximately $2.5 \times 10^6\,\mathrm{km}$, positioned in Earth's orbit. It operates by measuring time delays of laser beams between freely falling test masses at each vertex of the triangle, effectively reconstructing strain signals from laser interferometry. This large baseline allows LISA to probe GWs in the milli-Hertz frequency range, which is particularly relevant for stochastic GW signals from cosmological phase transitions around the electroweak scale. However, there are also plenty of astrophysical sources of GWs that source signals lying in the LISA frequency range, as shown in~\Cref{fig:LISAsignals}. The LISA science objectives include studying compact binary stars, massive and stellar-mass BHs, but also probing the expansion of the Universe with standard sirens and exploring the fundamental nature of gravity \cite{LISA:2024hlh}. In fact, the compact binary foreground is at risk of obscuring a GW background of cosmological origin, so care will be needed in the data analysis to distinguish astrophysical and cosmological sources.

\subsubsection{Working Principle}
The measurement is based on each spacecraft continuously exchanging laser beams with the other two. To understand this, consider a signal sent from spacecraft $j$ to spacecraft $i$. The emitted laser phase $\Phi_j$ is received as
\begin{equation}
    \Phi_{i \leftarrow j}(t)=\Phi_j\big(t - d_{ij}(t) - H_{ij}(t)\big)\,,
\end{equation}
where $d_{ij}(t)$ is the light travel time between the spacecraft and $H_{ij}(t)$ encodes the additional time delay induced by GWs. Expanding to first order around $t - d_{ij}$,
\begin{equation}
    \Phi_{i \leftarrow j}=\Phi_j(t - d_{ij})-\dot{\Phi}_j(t - d_{ij})\, H_{ij}(t)\,,
\end{equation}
and introducing the \textit{delay operator}~\cite{Bayle:2021mue}
\begin{equation}
    \mathbf{D}_{ij}\, x(t) = x\big(t - d_{ij}(t)\big)\,,
\end{equation}
represented in the right panel of~\Cref{fig:LISA}, this becomes
\begin{equation}
    \Phi_{i \leftarrow j}=\mathbf{D}_{ij} \Phi_j-(\mathbf{D}_{ij} \dot{\Phi}_j)\, H_{ij}.
\end{equation}
Defining the laser frequency $\nu_i = \dot{\Phi}_i$, the received frequency is
\begin{equation}
    \nu_{i \leftarrow j}=\left[1 - \dot{d}_{ij}(t) - \dot{H}_{ij}(t)\right]\left[\nu_j(t - d_{ij}) - \dot{\nu}_j(t - d_{ij})\, H_{ij}(t)\right]\,.
\end{equation}
Neglecting higher-order terms such as $\dot{\nu}_j H_{ij}$, one finds
\begin{equation}
    \nu_{i \leftarrow j}=(1 - \dot{d}_{ij})\, \mathbf{D}_{ij} \nu_j-(\mathbf{D}_{ij} \nu_j)\, \dot{H}_{ij}\,.
\end{equation}
On spacecraft $i$, this signal is compared with the local laser, yielding the inter-spacecraft beatnote frequency
\begin{equation}
    \nu^{\mathrm{isc}}_{ij}=\nu_{i \leftarrow j} - \nu_i=(1 - \dot{d}_{ij})\, \mathbf{D}_{ij} \nu_j-\nu_i-(\mathbf{D}_{ij} \nu_j)\, \dot{H}_{ij}\,.
\end{equation}
There are two main types of instrument noise in this measurement~\cite{Armano:2016bkm}. The first is the so-called \textit{accelerator noise}, which limits the lower frequency sensitivity of LISA and is associated with the test masses, e.g. thermal effects, gravitational forces from surrounding bodies, and electrical forces. The second is due to systematics related to the \textit{optical metrology system} (OMS), such as shot noise, clock noise, beam-pointing instabilities, and residual laser noise, which are the most limiting in the high-frequency regime. Furthermore, as mentioned above, for a cosmological signal there is the danger of an astrophysical signal obscuring the cosmological GW background.

\begin{figure}
    \centering
    \includegraphics[width=0.7\linewidth]{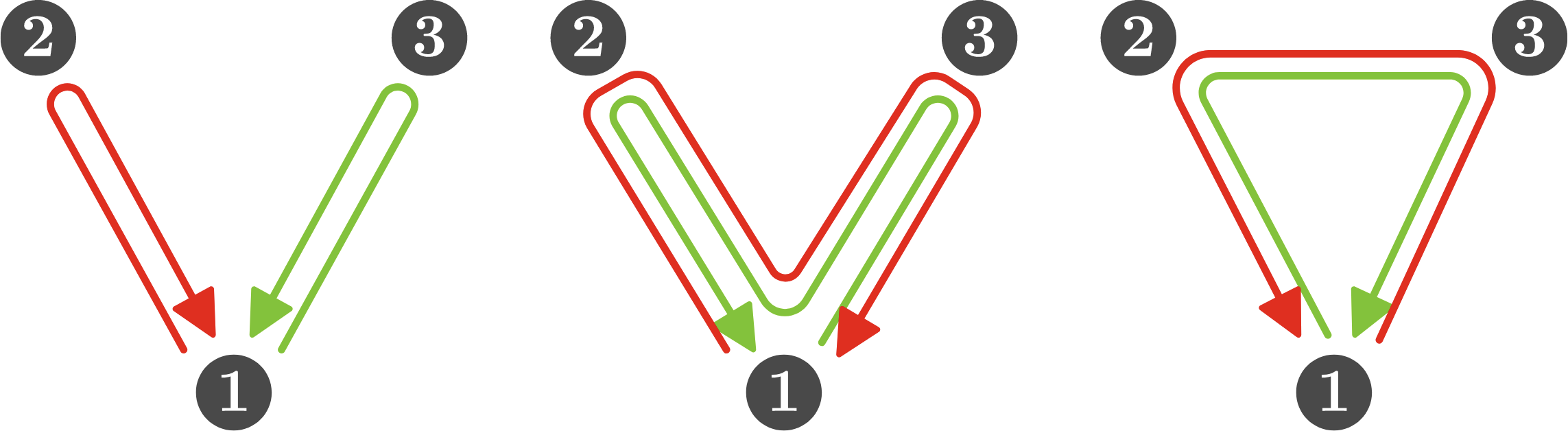}
    \caption{Illustration of time-delay interferometry, obtained from Ref.\,\cite{Bayle:2019dfu}.}
    \label{fig:tdi}
\end{figure}

In practice, the dominant noise source is laser frequency noise, which is many orders of magnitude larger than the GW signal. This follows from the residual noise being proportional to the difference in arm lengths, which is much larger than in terrestrial experiments. Additionally, the long baselines make the received laser signal so weak it cannot be reflected back. To overcome this, LISA employs \emph{time-delay interferometry} (TDI), in which appropriately delayed combinations of the measured signals are constructed to cancel the laser noise, taking advantage of the same laser noise appearing in different measurements~\cite{Tinto:2020fcc}. For instance, one can go between the three spacecraft as $(1 - 2 - 1)$, $(1 - 2 - 1 - 3 - 1)$ or $(1 - 2 - 3 - 1)$, as well as in reverse, which is illustrated in~\Cref{fig:tdi}. These combinations can form Michelson-like variables such as 
\begin{eqnarray} 
    X =\left(\mathbf{D}_{31}\mathbf{D}_{13}\mathbf{D}_{21} \nu_{12} + \mathbf{D}_{31}\mathbf{D}_{13}\nu_{21} + \mathbf{D}_{31}\nu_{13} + \nu_{31}\right) \nonumber \\
	- \left(\nu_{21} + \mathbf{D}_{21}\nu_{12} + \mathbf{D}_{21}\mathbf{D}_{12}\nu_{31} +
	\mathbf{D}_{21}\mathbf{D}_{12}\mathbf{D}_{31}\nu_{13}\right)
\end{eqnarray}
and cyclic permutations $Y, Z$, that can effectively synthesize an equal-arm interferometer in post-processing. Crucially, while the laser noise cancels in these combinations, the GW signal encoded in the terms involving $\dot{H}_{ij}$ is preserved. Finally, since LISA will observe many sources simultaneously, it becomes crucial to be able to separate and fit them with high accuracy, as individual signals can have different orders of magnitude.\footnote{In LIGO, Virgo and KAGRA the fitting is simpler, as the signals tend to be short-lived, so the probability of several strong signals overlapping is much reduced.} 

\paragraph{Summary.} LISA will use laser interferometry between three widely separated spacecraft to probe GWs in the milli-Hertz frequency range, making it particularly sensitive to signals from electroweak-scale phase transitions. The GW-induced variations in the inter-spacecraft light-travel times are encoded in measured beatnote frequencies, but extracting them requires overcoming instrumental noise, most notably laser frequency noise, through time-delay interferometry. Detecting a primordial stochastic background will additionally require the accurate separation of overlapping astrophysical sources and instrumental noise. LISA will therefore provide both a new window onto a broad population of astrophysical systems and a potential probe of otherwise inaccessible early-Universe physics.
%
%%%%%%%%%%%%%%%%%%%%%%%%%%%%%%%%%%%%%%%%%%%%%%%%%%%%%
%%%%%%%%%%%%%%%%%%%%%%%%%%%%%%%%%%%%%%%%%%%%%%%%%%%%%
%
\section{Recent results: nonlinearities and droplets}\label{sec: recent results}
The following is a brief, non-exhaustive tour of recent results in the study of gravitational waves from early universe phase transitions, with a focus on simulations and numerical studies.

\begin{itemize}
\item \textbf{Simulations of strong phase transitions:} Recent advances in numerical simulations have revealed that nonlinear effects play a crucial role in determining the dynamics of first-order phase transitions and their resulting GW signals~\cite{Cutting:2019zws,Caprini:2024gyk,Correia:2025qif}. During the phase transition, nonlinearities already arise at the level of bubble dynamics. The interaction of expanding bubble walls with the surrounding plasma can generate vorticity, even if the initial flow is irrotational. Moreover, bubble collisions can produce complex structures such as fragmented regions and droplets, indicating that the dynamics is far from a simple linear superposition of individual bubbles.

After bubble collisions, the dominant GW source is the bulk fluid motion in the form of sound waves. Initially, this acoustic phase can be described within linear hydrodynamics, and the `sound shell model' has been developed to describe this phase~\cite{Hindmarsh:2016lnk}, offering a concrete prediction for the gravitational wave power spectrum for this phase of GW production. However, this regime only persists for a finite time, set by
\begin{equation}
    \tau_{\mathrm{sh}} \sim \frac{R_*}{\bar{U}}\,,
\end{equation}
where $R_*$ is the characteristic bubble size and $\bar{U}$ a typical fluid velocity. Beyond this timescale, nonlinear effects become important, sound waves steepen into shocks, and the system may transition into a turbulent regime. This turbulence can exhibit Kolmogorov-like cascades (vortical turbulence)~\cite{Auclair:2022jod} or acoustic turbulence (compressible flows), originating from an overlapping field of shocks after the sound waves produced by a phase transition have steepened into shocks~\cite{Dahl:2021wyk,Auclair:2022jod,Dahl:2024eup}. These processes damp the coherent sound waves and reduce the efficiency of GW production from long-lived acoustic sources. To properly determine the GW spectrum, all these processes must be taken into consideration. Because simulations are so short relative to the time taken for the GW source to be damped, the source lifetime is not often clearly seen in the resulting power spectra (but see Ref.~\cite{Sharma:2023mao}). How exactly the low-frequency $k^3$ and $k^1$ power laws will appear in the resulting power spectrum depends on the lifetime of the source.

\item \textbf{Slow-down of bubbles and formation of droplets} For sufficiently strong (large $\alpha_\theta$) deflagrations, the latent heat released during bubble expansion can significantly reheat the plasma in front of the wall. This can have several effects, including the suppression of nucleation~\cite{Ajmi:2022nmq} and (in concert with the pushing effect of overlapping reaction fronts) the slowing of the bubble walls~\cite{Bhusal:2026iuw}. This in turn can lead to the formation of small rounded `droplets' of the high-temperature phase persisting in some places~\cite{Cutting:2019zws,Cutting:2022zgd,Correia:2025qif} (the study of droplets goes back much further, see e.g. Ref.~\cite{Witten:1984rs,Kajantie:1986hq,Kurki-Suonio:1995yaf}). The temperature just ahead of the wall can even exceed the critical temperature $T_c$, meaning the low-temperature global minimum disappears. If the expanding walls stop altogether, the two phases can even coexist~\cite{Witten:1984rs}.

The presence of reheated droplets can have important consequences for early-Universe phenomenology. In particular, they can create extended regions where the wall velocity is moderate. This is relevant for mechanisms such as electroweak baryogenesis, which require relatively slow walls to allow for efficient diffusion and CP-violating processes. Thus, droplet formation may reconcile strong phase transitions with successful baryogenesis. More generally, phase coexistence can lead to novel cosmological relics. For example, long-lived droplets of one phase embedded in another could form stable or metastable objects, such as strongly interacting dark matter ``nuggets'' \cite{Bai:2018dxf,Baker:2019ndr}. These nonlinear and inhomogeneous dynamics may therefore give rise to new observable signatures, although their detailed implications remain an active area of research.

Lastly, the heating of the plasma in front of the walls seems to be connected with increased vortical motion of the plasma~\cite{Cutting:2019zws,Correia:2025qif}, meaning that it is not sufficient to consider only Kolmogorov turbulence as a significant source of rotational motion in the plasma.

Further 3D simulations will be needed to fully understand these phenomena.

\item \textbf{Explaining the PTA (pulsar timing array) signal:}  The NANOGrav pulsar timing array collaboration has, in its 12.5- and 15-year data releases, published observations of a correlated signal derived from measurements of millisecond pulsars~\cite{NANOGrav:2020bcs,NANOGrav:2023gor}. The nature of the correlations -- they are consistent with a Hellings-Downs process -- suggests the signal comes from a stochastic background of nanohertz gravitational waves. Similar results have been reported by other pulsar timing array collaborations~\cite{EPTA:2023fyk,Xu:2023wog,Reardon:2023gzh}. The strongest candidate for such a background would be merging supermassive black holes, but the observed signal is not completely consistent with our understanding of the SMBH dynamics or gravitational wave production~\cite{Agazie:2026tui}.

For this reason, it has been proposed that the discrepancy can be explained by physics beyond the Standard Model~\cite{NANOGrav:2023hvm} such as a low-scale first-order phase transition~\cite{Bringmann:2023opz,Bringmann:2026xcx,Madge:2023dxc,Goncalves:2025uwh}. Further work will be needed to understand the possible phase transition signal (as well as other possible cosmological sources, and of course the expected black hole signal); future PTA data releases are also expected to report that the signal has passed the threshold to be termed a `discovery'.

\begin{figure}[t!]
    \centering
    \includegraphics[width=0.6\linewidth]{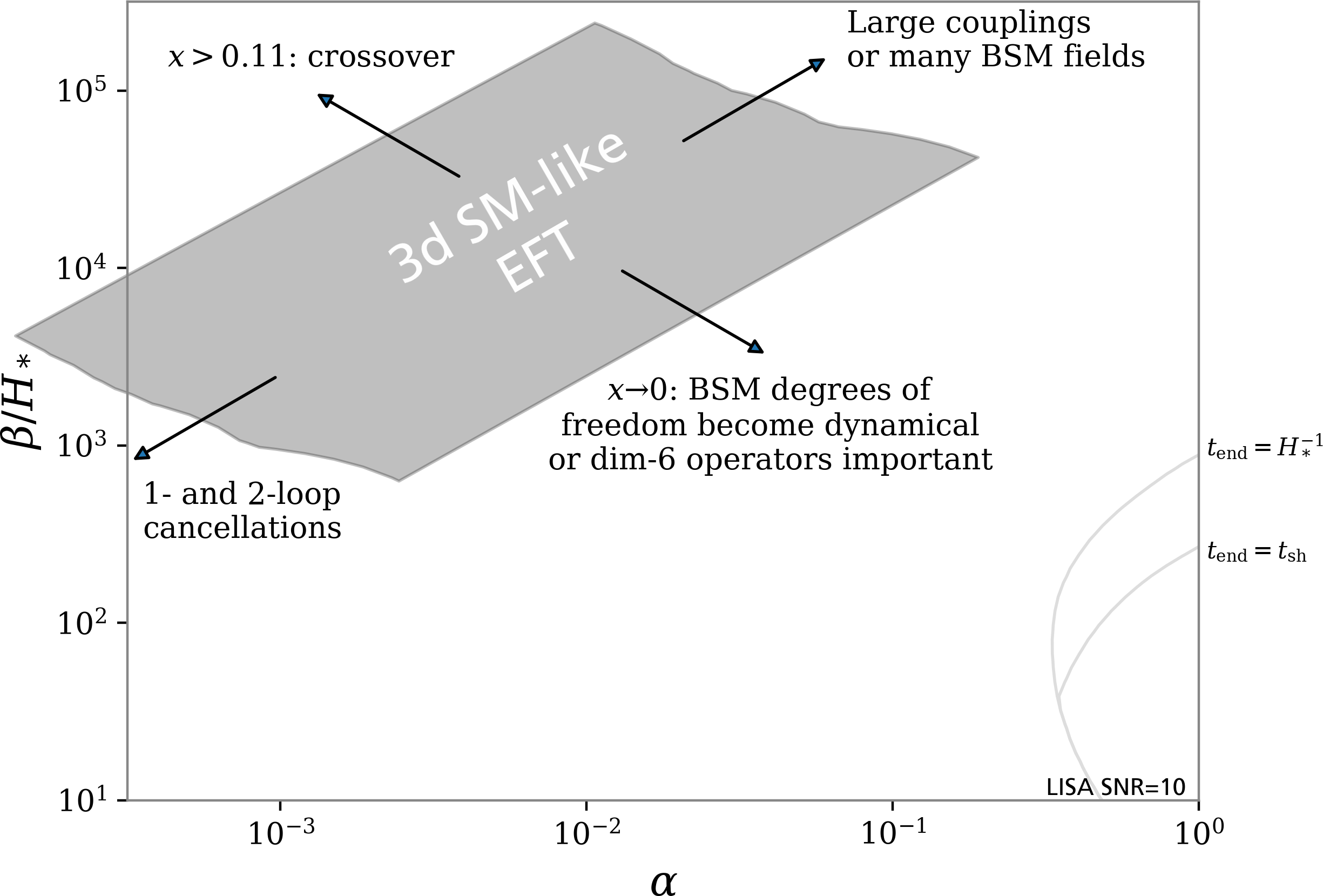}
    \caption{The qualitative effect of modifying the 3d SM-like EFT. To reach the LISA sensitivity range (bottom right corner), light BSM fields have to become dynamical or, alternatively, dimension-6 operators have to become important. Obtained from Ref.~\cite{Gould:2019qek}. }
    \label{fig:snrannotate_alpha}
\end{figure}

\item \textbf{Modelling detectability and foregrounds for LISA} A strong GW signal from a first-order phase transition requires both a sufficiently large strength parameter $\alpha$ and a favorable inverse duration $\beta/H_*$. Observable signals typically arise in the region of large $\alpha$ and small $\beta/H_*$, corresponding to strong and relatively slow transitions. In SM-like theories, the phase transition is typically weak ($\alpha \ll 1$) or even a crossover, and therefore not expected to produce observable GWs. Mechanisms that enhance the strength of the transition include additional light degrees of freedom coupled to the order parameter, larger couplings that enhance the barrier in the effective potential, and higher-dimensional operators (e.g.\ dimension-6 terms) modifying the potential shape. These effects can push the system into the region accessible to detectors such as LISA, although this typically requires significant deviations from SM physics, implying the presence of new particles or interactions. Theories that look SM-like in the IR tend not to cause observable signals~\cite{Gould:2019qek}, as shown in~\Cref{fig:snrannotate_alpha}.

At the same time, the stochastic signal from a foreground of compact binary stars risks obscuring any cosmological background. In order to make realistic predictions of the detectability of a phase transition model, it is important to carefully study what regions of phase transition parameter space can be observed~\cite{Boileau:2022ter,Caprini:2024hue,Hindmarsh:2024ttn}. A search for a cosmological background will eventually need to be incorporated into the `global fit' algorithms for LISA data that seek to recover all the observable source simultaneously~\cite{Rosati:2024lcs}.

\item \textbf{New and existing numerical and simulational tools}: Interest in simulating gravitational wave production from first-order phase transitions, and the inherent nonlinearity of the signal from strong phase transitions in particular, has spurred the development of multiple simulation codes. This also aids in verifying the replicability of key results.
Independent codes include that used in Ref.~\cite{Giblin:2014qia} and the Higgsless codes~\cite{Jinno:2022mie} (see also Ref.~\cite{Caprini:2024gyk}). The SCOTTS code discussed above is publicly available~\cite{SCOTTScode}, while CosmoLattice will provide a hydrodynamics module~\cite{Figueroa:2026esg}. Finally, the Pencil code~\cite{PencilCode:2020eyn} can also be used to compute gravitational wave power spectra from simulations.

There are also several packages which implement the sound shell model, including \mbox{PTtools}~\cite{Maki:2025ykv}, HydróDex~\cite{Barni:2026cxi}, CosmoGW~\cite{RoperPol:2023dzg}, HydroGrav~\cite{Linton:2026fpj} and inverse\_pt~\cite{Barni:2025gnm}.

\end{itemize}

%
%%%%%%%%%%%%%%%%%%%%%%%%%%%%%%%%%%%%%%%%%%%%%%%%%%%%%
%%%%%%%%%%%%%%%%%%%%%%%%%%%%%%%%%%%%%%%%%%%%%%%%%%%%%
%
\section{Summary and conclusions}\label{sec: summary}
The period between inflation and recombination contains physics that is crucial for understanding the Universe we observe today, including reheating, electroweak symmetry breaking, and the generation of the matter-antimatter asymmetry, but remains largely inaccessible to observations based on electromagnetic signals. Primordial GWs offer a unique window into this epoch because, once produced, they propagate essentially unimpeded and can retain information about both visible and dark sectors. Cosmological first-order phase transitions are particularly interesting sources, since they occur in many extensions of the SM and can play an important role in mechanisms such as baryogenesis and dark matter production, and may generate stochastic GW backgrounds observable by future experiments. The aim of these lecture notes is to explain how the microscopic particle physics of such a transition can be connected, through analytical methods and numerical simulations, to a GW signal measurable today.

A first-order phase transition proceeds through the nucleation and expansion of bubbles of the stable phase within a metastable background. Its evolution depends on thermodynamic quantities such as the critical temperature, surface tension, latent heat, and free-energy difference, as well as dynamical quantities such as the nucleation rate, transition duration, and bubble-wall velocity. Together, these determine when bubbles form, how they expand, and how the released energy is distributed between the scalar field and the surrounding plasma.

The equilibrium properties of the transition can be studied nonperturbatively. Dimensional reduction separates the short-distance thermal physics from the infrared modes governing the transition, producing a three-dimensional effective theory suitable for lattice simulations. Monte Carlo methods then provide probability distributions of an order parameter. At a first-order transition, these distributions contain two peaks associated with the coexisting phases and a suppressed region of mixed-phase configurations. The critical point is identified by requiring the peaks to have equal integrated weight, while free-energy differences, the surface tension, and latent heat can be extracted from the histogram. Because mixed-phase configurations become exponentially suppressed with increasing interface area, multicanonical sampling is needed to probe them efficiently.

Below the critical temperature, the free-energy difference favors the stable phase, but the surface-energy cost prevents sufficiently small bubbles from growing. This competition produces a critical bubble and leads to the exponentially suppressed nucleation rate $\Gamma$. In the thin-wall regime, its dominant exponential dependence can be estimated using the surface tension and free-energy difference obtained from equilibrium simulations. From $\Gamma$, the nucleation temperature and the inverse duration parameter $\beta$ can be determined, thereby connecting equilibrium thermodynamics to the onset and characteristic timescale of the cosmological transition.

Once nucleated, bubbles expand through the plasma with a velocity $v_w$ determined by the competition between the pressure difference driving the wall and the friction generated by particles crossing it. This evolution is intrinsically out of equilibrium and cannot be reconstructed from Euclidean lattice simulations alone. At high temperatures, the plasma backreaction can be described through Boltzmann equations for the particle distribution functions. On longer length scales, kinetic theory can be coarse-grained into relativistic hydrodynamics, in which a phenomenological friction term transfers energy and momentum between the scalar field and the fluid while preserving the total energy--momentum tensor. Depending on the resulting wall and fluid velocities, the expansion takes the form of a deflagration, detonation, or hybrid solution, each producing a different fluid profile and energy budget.

Real-time field--fluid simulations follow the subsequent nonlinear evolution. Expanding bubbles generate pressure gradients and coherent fluid shells that overlap when the bubbles collide. The resulting sound waves generally provide the dominant and longest-lived GW source. At later times, they can steepen into shocks, generate turbulence, and eventually dissipate. The scalar gradients and fluid motion source tensor metric perturbations through their anisotropic stress. Numerically, the calculation proceeds as $(\phi,u^\mu)\,\longrightarrow\,T_{ij}\,\longrightarrow\,h_{ij}^{\rm TT}\,\longrightarrow\,\rho_{\rm GW}(k)\,.$ Because the wall thickness, fluid-shell width, bubble separation, and Hubble radius can differ by many orders of magnitude, reliable predictions require combining simulations with controlled approximations and analytical input.

The amplitude of the GW signal depends crucially on the energy budget of the transition. The strength parameter $\alpha$ characterizes the energy released relative to the radiation background, while $\kappa_f$ measures the fraction transferred into bulk fluid motion. The combination $\kappa_f\alpha$ therefore controls the energy available to the dominant acoustic source. More generally, the released free energy is partitioned between thermal energy, bulk motion, and scalar-field wall energy.

Causality also imposes generic features on the spectrum. At wavelengths much larger than the characteristic correlation scale of the source, the modes cannot resolve its spatial structure, leading to the universal infrared behavior $d\rho_{\rm GW}/d\log k\propto k^3$. At shorter wavelengths, the spectral shape becomes sensitive to the duration, coherence, and internal dynamics of the source. Cosmological expansion then redshifts the frequency as $f\propto a^{-1}$ and the GW energy density as $\rho_{\rm GW}\propto a^{-4}$. Entropy conservation relates these quantities to the transition temperature and the effective number of relativistic degrees of freedom. The peak frequency is set by a characteristic macroscopic scale, usually the mean bubble separation, expressed relative to the Hubble radius. Consequently, transitions near the QCD scale can produce nano-Hertz signals accessible to pulsar timing arrays, whereas electroweak-scale transitions naturally populate the milli-Hertz range relevant for LISA.

LISA will probe this range using laser interferometry between three widely separated spacecraft. The GW signal is encoded in small changes in the inter-spacecraft light-travel times, while the laser frequency noise is suppressed through time-delay interferometry. Detecting a primordial stochastic background will additionally require the separation of instrumental noise and overlapping astrophysical foregrounds. Nevertheless, LISA provides a promising opportunity to connect electroweak-scale particle physics to a directly observable cosmological signal.

Besides the possibility of seeing (or constraining) a signal from an electroweak-scale phase transition with LISA, the observations of a signal consistent with a low-frequency gravitational wave background by the pulsar timing array collaborations is an additional source of interest. Since the standard supermassive black hole signal is not fully consistent with observations, attention has turned to possible cosmological sources including a low-scale (dark) first-order phase transition.

Recent simulations emphasize that nonlinear effects can qualitatively modify the expected dynamics. Sound waves may steepen into shocks on a timescale of order $R_*/\overline{U}_f$, limiting the lifetime of the acoustic GW source. Strong transitions can also reheat the plasma sufficiently to produce droplets of the high-temperature phase ahead of the wall.
Such phenomena may affect baryogenesis, produce novel relics, and alter the resulting GW spectrum, but further three-dimensional simulations are needed to quantify their effects.

To sum up, starting from a microscopic theory, a reliable prediction therefore requires constructing its finite-temperature description, determining the equilibrium thermodynamics, computing nucleation and wall propagation, simulating the nonlinear fluid evolution, extracting the primordial GW spectrum, and redshifting it to the present day. This interdisciplinary chain connects quantum field theory, statistical mechanics, kinetic theory, hydrodynamics, cosmology, and GW observations. An observable signal from an electroweak-scale first-order transition would provide evidence for physics beyond the SM, whose electroweak transition is a crossover. Improving the theoretical control of each step will therefore be essential for interpreting future LISA observations and using GWs as quantitative probes of the early Universe.
%%%%%%%%%%%%%%%%%%%%%%%%%%%%%%%%%%%%%%%%%%%%%%%%%%%%%
%
\section*{Acknowledgments}
The authors thank Nabeen Bhusal, Jaakko Hällfors, Giorgio Laverda, Enrico Perboni, Riikka Seppä and Ricardo Waibel for reading the manuscript and providing useful comments. We thank Kari Rummukainen for helpful discussions.
DJW was supported by Research Council of Finland grant nos. 324882, 328958, 349865 and 353131. JPG is supported by the IMPRS-PTFS.

\textbf{AI usage declaration:} The first draft of the worksheet summaries (below) was generated with the help of ChatGPT-5.3; these were then checked and edited. ChatGPT was used for feedback on the wording of draft versions of parts of this document, but the final text is the authors' own.

%%%%%%%%%%%%%%%%%%%%%%%%%%%%%%%%%%%%%%%%%%%%%%%%%%%%%
%%%%%%%%%%%%%%%%%%%%%%%%%%%%%%%%%%%%%%%%%%%%%%%%%%%%%
%
\appendix 
\newpage
\section{Appendix}
%
%%%%%%%%%%%%%%%%%%%%%%%%%%%%%%%%%%%%%%%%%%%%%%%%%%%%%
%
\subsection{Phase Transition Dictionary}
\label{app:PTdict}
\Cref{tab:PTdictionary} contains a list of important parameters related to phase transitions and simulations. Additional symbols used throughout these notes are summarised in~\Cref{tab:symbolOverview}.
\begin{table}[h]
    \centering
    \makebox[\textwidth][c]{%
    \begin{tabular}{|c|c|c|c|}
    \hline
    \textbf{parameter} & \textbf{name} & \textbf{description} & \textbf{see for details} \\
    \hline
    \hline
    \multicolumn{4}{c}{\textit{related to phase transition dynamics}}\\
    \hline
    \hline
    $\vartheta$ & order parameter & \makecell{used to distinguish \\ between the phases} & \Cref{sec:PTprimer}\\
    \hline
    $T_c$ & critical temperature  & \makecell{$T$ when the minima \\ are degenerate} & \Cref{sec:PTprimer}\\
    \hline
    $T_n$ & nucleation temperature &\makecell{$T$ when bubbles \\ start forming} & \Cref{sec:PTprimer}, \Cref{tab:PTparameters}\\
    \hline
    $\Gamma$ & nucleation rate & \makecell{rate at which \\ bubbles form}& \Cref{sec:nucleation_rate}\\
    \hline
    $T_p$ & percolation temperature &\makecell{$T$ when phase \\ transition completes} & \Cref{sec:PTprimer}, \Cref{tab:PTparameters}\\
    \hline
    $\Delta V$ & potential difference  & \makecell{energy difference between \\stable and metastable minima }& \Cref{sec:PTprimer}\\
    \hline
    $\alpha$ & phase transition strength & \makecell{measures energy density \\ stored in phase transition} & \Cref{sec:thermo}, \Cref{tab:PTparameters}\\
    \hline
    $L$ & latent heat & \makecell{difference in enthalpy \\in the two phases} & \Cref{sec:propatcoexist} \\
    \hline
    $\beta^{-1}$ & duration of PT & \makecell{characteristic time scale \\ of bubble nucleation}& \Cref{eq:beta_definition}, \Cref{sec:PTprimer}\\
    \hline$\sigma$ & surface tension & \makecell{free energy cost of interface \\ separating two coexist.
phases}& \Cref{eq:sigma}, \Cref{sec:propatcoexist}\\
\hline
    $v_w$ & bubble wall velocity& bubble wall velocity&\Cref{tab:PTparameters}, \cref{sec:PTprimer}\\
    \hline

$L_w$ & bubble wall thickness & bubble wall thickness & \Cref{sec:wall_velocities}\\
\hline
\hline
\multicolumn{4}{c}{\textit{related to lattice simulations}}\\
\hline
\hline
$a$ & lattice spacing & \makecell{distance between\\lattice sites} & \Cref{sec:setting up the lattice}\\
\hline
$N_x, N_y, N_z$ & lattice sites & \makecell{lattice length is \\ $L_i =N_i \times a$}& \Cref{sec:setting up the lattice}\\
\hline
$P_\mathrm{surv} (t)$ & survival probability & \makecell{fraction of simulations that 
\\ have not nucleated by time $t$} & \Cref{eq: survival prob} \\
\hline
$N_\mathrm{conf}$ & number of generated configurations & \makecell{is averaged over \\ to obtain observables} & \Cref{sec: Monte Carlo}\\ 
\hline
$W$ & weight function & \makecell{used to enhance
the \\ prob. of suppressed config.}& \Cref{sec: Monte Carlo}\\
\hline
$P_c$ & \makecell{probability of forming\\a critical bubble} & \makecell{measures how often thermal\\fluct. produce config. near\\top of the free
energy barrier}& \Cref{eq:probcritical} \\
    \hline
\end{tabular}
}
    \caption{Phase transition parameters.}
    \label{tab:PTdictionary}
    
\end{table}
\begin{table}[]
    \centering
    \begin{tabular}{||c|c||c|c||}
    \hline
        $H$ & Hubble parameter & $Z$ & partition function \\
        $(H_\ast)^{-1} $ & horizon scale & $f_i$ & phase space distribution functions \\
        $a$ & scale factor & $s$ & entropy density \\
        $\rho$ & energy density & $p$ & pressure \\
        $g_\ast$ & degrees of freedom & $w$ & enthalpy density\\
        $\xi$ & \makecell{scaling variable \\ in bubble dynamics} & $F$ & free energy \\
        $f$ & frequency & $\eta$ & friction coefficient \\
        $\Delta \epsilon_\mathrm{vac}$ & 3D vacuum energy & $C$ & collision term  \\
        \hline
    \end{tabular}
    \caption{Overview of additional symbols used throughout these notes.}
    \label{tab:symbolOverview}
\end{table}
\newpage
%
%%%%%%%%%%%%%%%%%%%%%%%%%%%%%%%%%%%%%%%%%%%%%%%%%%%%%
%
\subsection{Work Sheets}
% \href{https://archive.softwareheritage.org/swh:1:rev:fccaa8a9526a9a8f68f891d4a98e1a9f4e663b27}{Permalink to worksheets} 
The worksheets are available on GitHub (\href{https://github.com/davidjamesweir/2026-lecture-demos}{github.com/davidjamesweir/2026-lecture-demos}) as well as being archived by Software Heritage~\cite{worksheets}.
\subsubsection{Worksheet 1: Monte Carlo}
This code implements a toy Monte Carlo simulation of a single-component real scalar field on a three-dimensional lattice. Its main purpose is to illustrate in a simple way how lattice Monte Carlo methods can be used to study a first-order phase transition. The theory studied is a real scalar field with the toy model potential from \Cref{eq:potentialToyExample}, i.e. 
\begin{equation}
V(\phi)=\sigma_3 \phi+ \frac{1}{2} m^2 \phi^2+ \frac{1}{3!}g_3 \phi^3+ \frac{1}{4!} \lambda \phi^4\,.
\end{equation}
The field is placed on a periodic three-dimensional lattice, and spatial derivatives are represented using a discretized nearest-neighbor Laplacian. This has been studied in detail in papers including:
\begin{itemize}
\item Oliver Gould, \href{https://arxiv.org/abs/2101.05528}{``Real scalar phase transitions: a nonperturbative analysis''}
\item Oliver Gould, Anna Kormu and David J. Weir \href{https://arxiv.org/abs/2404.01876}{``A nonperturbative test of nucleation calculations for strong phase transitions''}
\end{itemize}
The code used in those papers \href{https://bitbucket.org/og113/scalnuc}{scalnuc} is a good reference for a C implementation of a ``full-scale'' simulation of this theory, 
along with some crucial enhancements which make the code usable for research problems (such as the multicanonical algorithm and support for computing the lattice-continuum relations).
The overrelaxation implementation below is borrowed from \href{https://bitbucket.org/og113/scalnuc}{scalnuc}.

The code includes the following main components:
\begin{enumerate}
    \item \textbf{Parameter definition:}  
    A data structure stores the lattice size, spacing, couplings, and random number generator.

    \item \textbf{Theory setup:}  
    Functions are defined for the local scalar potential, the lattice Laplacian, and the local contribution of a site to the action.

    \item \textbf{Lattice initialization:}  
    Two starting configurations are provided
    \begin{itemize}
        \item a \emph{cold} start, where all field values are zero,
        \item a \emph{warm} start, where field values are random.
    \end{itemize}

    \item \textbf{Monte Carlo updates:}  
    The code implements
    \begin{itemize}
        \item a Metropolis update, which proposes local field changes and accepts them according to the Boltzmann weight,
        \item an optional overrelaxation update, used to improve decorrelation.
    \end{itemize}

    \item \textbf{Checkerboard sweeps:}  
    Sites are updated in a checkerboard pattern so that neighboring sites are not updated in sequence. This is both algorithmically cleaner and more suitable for possible parallelization.

    \item \textbf{Measurement of observables:}  
    The simulation records quantities such as
    \[
    \overline{\phi}, \qquad
    \overline{\phi^2}, \qquad
    \overline{\phi^4},
    \]
    as well as the total action and the average potential energy.

    \item \textbf{Running an example simulation:}  
    A concrete parameter set is chosen on a \(5^3\) lattice to produce a very strong phase transition (allowing us to work with a relatively small box size).

    \item \textbf{Visualization:}  
    The code plots:
    \begin{itemize}
        \item the bare scalar potential,
        \item time series of measured observables,
        \item an animation of a lattice slice together with the current average field value,
        \item histograms of the order parameter and the action.
    \end{itemize}

    \item \textbf{Reweighting analysis:}  
    Using the measured monomials, the code constructs reweighting factors that estimate how observables and histograms change when parameters such as \(m^2\), \(\sigma_3\), or \(\lambda\) are shifted slightly.

    \item \textbf{Interactive exploration:}  
    An interactive widget allows the user to vary reweighting parameters and see how the distribution of the order parameter changes.
\end{enumerate}
\label{app:worksheet1}
\subsubsection{Worksheet 2: Wall Velocity}
This code implements a toy numerical study of thermal nucleation in a one-dimensional scalar field theory coupled to a thermal bath. Its main goal is to illustrate how a metastable state decays through the formation of a critical bubble, following the ideas of \href{https://inspirehep.net/literature/362218}{Alford, Feldman, and Gleiser, Phys.\ Rev.\ D 47 (1993) R2168}. In short, the code is a simple simulation of metastable decay by thermal activation.

The field is a scalar \(\phi(x,t)\) defined on a one-dimensional periodic lattice. The code uses a rescaled potential
\begin{equation}
V(\phi)=\frac14 \phi^2(\phi-2)^2 - \epsilon \phi^3\,,
\end{equation}
where the cubic term breaks the symmetry and makes one minimum metastable. The code also defines
\begin{itemize}
    \item the derivative of the potential \(dV/d\phi\),
    \item the extrema of the potential,
    \item and a special field value called the \emph{turning point}, used later in the nucleation criterion.
\end{itemize}

The system is evolved with a damped, noisy equation of motion, corresponding to a field interacting with a thermal environment.

The code contains the following main ingredients.
\begin{enumerate}
    \item \textbf{Parameter definition.}  
    A \texttt{Parameters} dataclass stores the lattice size, lattice spacing, cubic coupling, time step, damping coefficient, temperature parameter, and random number generator.

    \item \textbf{Potential and its derivatives.}  
    Functions are defined for:
    \begin{itemize}
        \item the scalar potential \(V(\phi)\),
        \item its derivative \(dV/d\phi\),
        \item the extrema of the potential,
        \item and the turning-point field value relevant for bubble nucleation.
    \end{itemize}

    \item \textbf{Real-time stochastic evolution.}  
    The field is evolved using leapfrog-style update equations for the field \(\phi\) and its conjugate momentum \(\pi\). The momentum update includes:
    \begin{itemize}
        \item a lattice Laplacian term,
        \item a damping term proportional to \(\tilde\eta\),
        \item the force from the potential,
        \item and Gaussian noise from the thermal bath.
    \end{itemize}
    This is effectively a discretized Langevin-type dynamics.

    \item \textbf{Initial conditions.}  
    The simulation starts from a cold initial condition,
    \[
    \phi(x,0)=0, \qquad \pi(x,0)=0,
    \]
    corresponding to the metastable phase.

    \item \textbf{Short demonstration run.}  
    The code performs a short simulation, stores snapshots of the field profile, and creates an animation showing the field as a function of lattice position. This makes the nucleation of bubbles visually apparent.

    \item \textbf{Smoothing algorithm.}  
    To detect bubbles more robustly, the code defines a simple smoothing function that averages the field over a sliding window of lattice sites. This reduces small-scale thermal noise.

    \item \textbf{Nucleation criterion.}  
    A run is declared to have nucleated when the maximum of the smoothed field exceeds the turning-point field value:
    \[
    \max_x \phi_{\mathrm{smoothed}}(x) > \phi_{\mathrm{tp}}.
    \]
    This is the code's practical definition of bubble formation.

    \item \textbf{Run-until-nucleated routine.}  
    A function repeatedly evolves the system until either:
    \begin{itemize}
        \item the nucleation criterion is satisfied, in which case it returns the nucleation time \(\tau_{\mathrm{nuc}}\), or
        \item a maximum number of steps is reached, in which case it returns no nucleation event.
    \end{itemize}

    \item \textbf{Distribution of nucleation times.}  
    The code repeats the whole simulation many times with independent random seeds, producing a sample of nucleation times. These times are then analyzed statistically.

    \item \textbf{Histogram and survival plot.}  
    The code plots:
    \begin{itemize}
        \item a histogram of nucleation times,
        \item and a survival-fraction curve, showing the fraction of runs that have not yet nucleated by time \(t\).
    \end{itemize}
    The survival plot is displayed on a logarithmic vertical scale.

    \item \textbf{Temperature dependence.}  
    The code then varies the thermal parameter \(\theta\), repeats the nucleation study for several values, and estimates a characteristic nucleation time for each one. It plots this characteristic time against \(1/\theta\), in the style of a figure from the reference paper.
\end{enumerate}
\label{app:worksheet2}
%
%%%%%%%%%%%%%%%%%%%%%%%%%%%%%%%%%%%%%%%%%%%%%%%%%%%%%
%%%%%%%%%%%%%%%%%%%%%%%%%%%%%%%%%%%%%%%%%%%%%%%%%%%%%
%
\bibliographystyle{JHEP} %unsrt    %JHEP
\apptocmd{\thebibliography}{\justifying}{}{} 
\bibliography{bib}

\providecommand{\href}[2]{#2}\begingroup\raggedright\begin{thebibliography}{100}

\bibitem{Domenech:2023fuz}
G.~Dom{\`e}nech, \emph{{Lectures on Gravitational Wave Signatures of Primordial
  Black Holes}},  7, 2023 [\href{https://arxiv.org/abs/2307.06964}{{\ttfamily
  2307.06964}}].

\bibitem{LIGOScientific:2016aoc}
{\scshape LIGO Scientific, Virgo} collaboration, \emph{{Observation of
  Gravitational Waves from a Binary Black Hole Merger}},
  \href{https://doi.org/10.1103/PhysRevLett.116.061102}{\emph{Phys. Rev. Lett.}
  {\bfseries 116} (2016) 061102}
  [\href{https://arxiv.org/abs/1602.03837}{{\ttfamily 1602.03837}}].

\bibitem{EPTA:2023fyk}
{\scshape EPTA, InPTA:} collaboration, \emph{{The second data release from the
  European Pulsar Timing Array - III. Search for gravitational wave signals}},
  \href{https://doi.org/10.1051/0004-6361/202346844}{\emph{Astron. Astrophys.}
  {\bfseries 678} (2023) A50}
  [\href{https://arxiv.org/abs/2306.16214}{{\ttfamily 2306.16214}}].

\bibitem{Reardon:2023gzh}
D.J.~Reardon et~al., \emph{{Search for an Isotropic Gravitational-wave
  Background with the Parkes Pulsar Timing Array}},
  \href{https://doi.org/10.3847/2041-8213/acdd02}{\emph{Astrophys. J. Lett.}
  {\bfseries 951} (2023) L6}
  [\href{https://arxiv.org/abs/2306.16215}{{\ttfamily 2306.16215}}].

\bibitem{NANOGrav:2023gor}
{\scshape NANOGrav} collaboration, \emph{{The NANOGrav 15 yr Data Set: Evidence
  for a Gravitational-wave Background}},
  \href{https://doi.org/10.3847/2041-8213/acdac6}{\emph{Astrophys. J. Lett.}
  {\bfseries 951} (2023) L8}
  [\href{https://arxiv.org/abs/2306.16213}{{\ttfamily 2306.16213}}].

\bibitem{Xu:2023wog}
H.~Xu et~al., \emph{{Searching for the Nano-Hertz Stochastic Gravitational Wave
  Background with the Chinese Pulsar Timing Array Data Release I}},
  \href{https://doi.org/10.1088/1674-4527/acdfa5}{\emph{Res. Astron.
  Astrophys.} {\bfseries 23} (2023) 075024}
  [\href{https://arxiv.org/abs/2306.16216}{{\ttfamily 2306.16216}}].

\bibitem{LISA:2024hlh}
{\scshape LISA} collaboration, \emph{{LISA Definition Study Report}},
  \href{https://arxiv.org/abs/2402.07571}{{\ttfamily 2402.07571}}.

\bibitem{Rummukainen:2026etj}
K.~Rummukainen, R.~Sepp{\"a} and D.J.~Weir, \emph{{Lattice study of the
  critical bubble in the SU(8) deconfinement transition}},
  \href{https://doi.org/10.1103/tknb-nbmt}{\emph{Phys. Rev. D} {\bfseries 114}
  (2026) 014515} [\href{https://arxiv.org/abs/2603.22088}{{\ttfamily
  2603.22088}}].

\bibitem{Correia:2025qif}
J.~Correia, M.~Hindmarsh, K.~Rummukainen and D.J.~Weir, \emph{{Gravitational
  waves from strong first-order phase transitions}},
  \href{https://doi.org/10.1103/8wmq-f635}{\emph{Phys. Rev. D} {\bfseries 112}
  (2025) 123546} [\href{https://arxiv.org/abs/2505.17824}{{\ttfamily
  2505.17824}}].

\bibitem{correia_2025_15481610}
J.R.~Correia, M.~Hindmarsh, K.~Rummukainen and D.~Weir, \emph{{Deflagration
  video from "Gravitational waves from strong first order phase transitions"
  }},  May, 2025.
\newblock 10.5281/zenodo.15481610.

\bibitem{BinderRepProgPhys}
K.~{Binder}, \emph{{Theory of first-order phase transitions}},
  \href{https://doi.org/10.1088/0034-4885/50/7/001}{\emph{Reports on Progress
  in Physics} {\bfseries 50} (1987) 783}.

\bibitem{Linde:1981zj}
A.D.~Linde, \emph{{Decay of the False Vacuum at Finite Temperature}},
  \href{https://doi.org/10.1016/0550-3213(83)90072-X}{\emph{Nucl. Phys. B}
  {\bfseries 216} (1983) 421}.

\bibitem{Wainwright:2011kj}
C.L.~Wainwright, \emph{{CosmoTransitions: Computing Cosmological Phase
  Transition Temperatures and Bubble Profiles with Multiple Fields}},
  \href{https://doi.org/10.1016/j.cpc.2012.04.004}{\emph{Comput. Phys. Commun.}
  {\bfseries 183} (2012) 2006}
  [\href{https://arxiv.org/abs/1109.4189}{{\ttfamily 1109.4189}}].

\bibitem{Shante01051971}
V.K.~Shante and S.~Kirkpatrick, \emph{An introduction to percolation theory},
  \href{https://doi.org/10.1080/00018737100101261}{\emph{Advances in Physics}
  {\bfseries 20} (1971) 325}
  [\href{https://arxiv.org/abs/https://doi.org/10.1080/00018737100101261}{{\ttfamily
  https://doi.org/10.1080/00018737100101261}}].

\bibitem{Athron:2023xlk}
P.~Athron, C.~Bal{\'a}zs, A.~Fowlie, L.~Morris and L.~Wu, \emph{{Cosmological
  phase transitions: From perturbative particle physics to gravitational
  waves}}, \href{https://doi.org/10.1016/j.ppnp.2023.104094}{\emph{Prog. Part.
  Nucl. Phys.} {\bfseries 135} (2024) 104094}
  [\href{https://arxiv.org/abs/2305.02357}{{\ttfamily 2305.02357}}].

\bibitem{NANOGrav:2023hvm}
{\scshape NANOGrav} collaboration, \emph{{The NANOGrav 15 yr Data Set: Search
  for Signals from New Physics}},
  \href{https://doi.org/10.3847/2041-8213/acdc91}{\emph{Astrophys. J. Lett.}
  {\bfseries 951} (2023) L11}
  [\href{https://arxiv.org/abs/2306.16219}{{\ttfamily 2306.16219}}].

\bibitem{Ghiglieri:2015nfa}
J.~Ghiglieri and M.~Laine, \emph{{Gravitational wave background from Standard
  Model physics: Qualitative features}},
  \href{https://doi.org/10.1088/1475-7516/2015/07/022}{\emph{JCAP} {\bfseries
  07} (2015) 022} [\href{https://arxiv.org/abs/1504.02569}{{\ttfamily
  1504.02569}}].

\bibitem{Kajantie:1995kf}
K.~Kajantie, M.~Laine, K.~Rummukainen and M.E.~Shaposhnikov, \emph{{The
  Electroweak phase transition: A Nonperturbative analysis}},
  \href{https://doi.org/10.1016/0550-3213(96)00052-1}{\emph{Nucl. Phys. B}
  {\bfseries 466} (1996) 189}
  [\href{https://arxiv.org/abs/hep-lat/9510020}{{\ttfamily hep-lat/9510020}}].

\bibitem{Gurtler:1997hr}
M.~Gurtler, E.-M.~Ilgenfritz and A.~Schiller, \emph{{Where the electroweak
  phase transition ends}},
  \href{https://doi.org/10.1103/PhysRevD.56.3888}{\emph{Phys. Rev. D}
  {\bfseries 56} (1997) 3888}
  [\href{https://arxiv.org/abs/hep-lat/9704013}{{\ttfamily hep-lat/9704013}}].

\bibitem{Csikor:1998eu}
F.~Csikor, Z.~Fodor and J.~Heitger, \emph{{Endpoint of the hot electroweak
  phase transition}},
  \href{https://doi.org/10.1103/PhysRevLett.82.21}{\emph{Phys. Rev. Lett.}
  {\bfseries 82} (1999) 21}
  [\href{https://arxiv.org/abs/hep-ph/9809291}{{\ttfamily hep-ph/9809291}}].

\bibitem{Sakharov:1967dj}
A.D.~Sakharov, \emph{{Violation of CP Invariance, C asymmetry, and baryon
  asymmetry of the universe}},
  \href{https://doi.org/10.1070/PU1991v034n05ABEH002497}{\emph{Pisma Zh. Eksp.
  Teor. Fiz.} {\bfseries 5} (1967) 32}.

\bibitem{vandeVis:2025efm}
J.~van~de Vis, J.~de~Vries and M.~Postma, \emph{{Bubble Trouble: a Review on
  Electroweak Baryogenesis}},
  \href{https://arxiv.org/abs/2508.09989}{{\ttfamily 2508.09989}}.

\bibitem{Bringmann:2023opz}
T.~Bringmann, P.F.~Depta, T.~Konstandin, K.~Schmidt-Hoberg and C.~Tasillo,
  \emph{{Does NANOGrav observe a dark sector phase transition?}},
  \href{https://doi.org/10.1088/1475-7516/2023/11/053}{\emph{JCAP} {\bfseries
  11} (2023) 053} [\href{https://arxiv.org/abs/2306.09411}{{\ttfamily
  2306.09411}}].

\bibitem{Kamionkowski:1993fg}
M.~Kamionkowski, A.~Kosowsky and M.S.~Turner, \emph{{Gravitational radiation
  from first order phase transitions}},
  \href{https://doi.org/10.1103/PhysRevD.49.2837}{\emph{Phys. Rev. D}
  {\bfseries 49} (1994) 2837}
  [\href{https://arxiv.org/abs/astro-ph/9310044}{{\ttfamily
  astro-ph/9310044}}].

\bibitem{Ekstedt:2024fyq}
A.~Ekstedt, O.~Gould, J.~Hirvonen, B.~Laurent, L.~Niemi, P.~Schicho et~al.,
  \emph{{How fast does the WallGo? A package for computing wall velocities in
  first-order phase transitions}},
  \href{https://doi.org/10.1007/JHEP04(2025)101}{\emph{JHEP} {\bfseries 04}
  (2025) 101} [\href{https://arxiv.org/abs/2411.04970}{{\ttfamily
  2411.04970}}].

\bibitem{Ginsparg:1980ef}
P.H.~Ginsparg, \emph{{First Order and Second Order Phase Transitions in Gauge
  Theories at Finite Temperature}},
  \href{https://doi.org/10.1016/0550-3213(80)90418-6}{\emph{Nucl. Phys. B}
  {\bfseries 170} (1980) 388}.

\bibitem{Kajantie:1995dw}
K.~Kajantie, M.~Laine, K.~Rummukainen and M.E.~Shaposhnikov, \emph{{Generic
  rules for high temperature dimensional reduction and their application to the
  standard model}},
  \href{https://doi.org/10.1016/0550-3213(95)00549-8}{\emph{Nucl. Phys. B}
  {\bfseries 458} (1996) 90}
  [\href{https://arxiv.org/abs/hep-ph/9508379}{{\ttfamily hep-ph/9508379}}].

\bibitem{Farakos:1994xh}
K.~Farakos, K.~Kajantie, K.~Rummukainen and M.E.~Shaposhnikov, \emph{{3-d
  physics and the electroweak phase transition: A Framework for lattice Monte
  Carlo analysis}},
  \href{https://doi.org/10.1016/0550-3213(95)80129-4}{\emph{Nucl. Phys. B}
  {\bfseries 442} (1995) 317}
  [\href{https://arxiv.org/abs/hep-lat/9412091}{{\ttfamily hep-lat/9412091}}].

\bibitem{Niemi:2018asa}
L.~Niemi, H.H.~Patel, M.J.~Ramsey-Musolf, T.V.I.~Tenkanen and D.J.~Weir,
  \emph{{Electroweak phase transition in the real triplet extension of the SM:
  Dimensional reduction}},
  \href{https://doi.org/10.1103/PhysRevD.100.035002}{\emph{Phys. Rev. D}
  {\bfseries 100} (2019) 035002}
  [\href{https://arxiv.org/abs/1802.10500}{{\ttfamily 1802.10500}}].

\bibitem{Ekstedt:2022bff}
A.~Ekstedt, P.~Schicho and T.V.I.~Tenkanen, \emph{{DRalgo: A package for
  effective field theory approach for thermal phase transitions}},
  \href{https://doi.org/10.1016/j.cpc.2023.108725}{\emph{Comput. Phys. Commun.}
  {\bfseries 288} (2023) 108725}
  [\href{https://arxiv.org/abs/2205.08815}{{\ttfamily 2205.08815}}].

\bibitem{Quiros:1999jp}
M.~Quiros, \emph{{Finite temperature field theory and phase transitions}},  in
  \emph{{ICTP Summer School in High-Energy Physics and Cosmology}},
  pp.~187--259, 1, 1999 [\href{https://arxiv.org/abs/hep-ph/9901312}{{\ttfamily
  hep-ph/9901312}}].

\bibitem{Niemi:2020hto}
L.~Niemi, M.J.~Ramsey-Musolf, T.V.I.~Tenkanen and D.J.~Weir,
  \emph{{Thermodynamics of a Two-Step Electroweak Phase Transition}},
  \href{https://doi.org/10.1103/PhysRevLett.126.171802}{\emph{Phys. Rev. Lett.}
  {\bfseries 126} (2021) 171802}
  [\href{https://arxiv.org/abs/2005.11332}{{\ttfamily 2005.11332}}].

\bibitem{Gould:2021dzl}
O.~Gould, \emph{{Real scalar phase transitions: a nonperturbative analysis}},
  \href{https://doi.org/10.1007/JHEP04(2021)057}{\emph{JHEP} {\bfseries 04}
  (2021) 057} [\href{https://arxiv.org/abs/2101.05528}{{\ttfamily
  2101.05528}}].

\bibitem{Laine:1995np}
M.~Laine, \emph{{Exact relation of lattice and continuum parameters in
  three-dimensional SU(2) + Higgs theories}},
  \href{https://doi.org/10.1016/0550-3213(95)00356-W}{\emph{Nucl. Phys. B}
  {\bfseries 451} (1995) 484}
  [\href{https://arxiv.org/abs/hep-lat/9504001}{{\ttfamily hep-lat/9504001}}].

\bibitem{10.1063/1.1699114}
N.~Metropolis, A.W.~Rosenbluth, M.N.~Rosenbluth, A.H.~Teller and E.~Teller,
  \emph{Equation of state calculations by fast computing machines},
  \href{https://doi.org/10.1063/1.1699114}{\emph{The Journal of Chemical
  Physics} {\bfseries 21} (1953) 1087}.

\bibitem{Gubernatis:2005zz}
J.E.~Gubernatis, \emph{{Marshall Rosenbluth and the Metropolis algorithm}},
  \href{https://doi.org/10.1063/1.1887186}{\emph{Phys. Plasmas} {\bfseries 12}
  (2005) 057303}.

\bibitem{2023NatRP...5..372G}
I.~{Georgescu}, \emph{{The early days of Monte Carlo methods}},
  \href{https://doi.org/10.1038/s42254-023-00608-w}{\emph{Nature Reviews
  Physics} {\bfseries 5} (2023) 372}.

\bibitem{Berg:1991cf}
B.A.~Berg and T.~Neuhaus, \emph{{Multicanonical algorithms for first order
  phase transitions}},
  \href{https://doi.org/10.1016/0370-2693(91)91256-U}{\emph{Phys. Lett. B}
  {\bfseries 267} (1991) 249}.

\bibitem{PhysRevLett.61.2635}
A.M.~Ferrenberg and R.H.~Swendsen, \emph{{New Monte Carlo technique for
  studying phase transitions}},
  \href{https://doi.org/10.1103/PhysRevLett.61.2635}{\emph{Phys. Rev. Lett.}
  {\bfseries 61} (1988) 2635}.

\bibitem{Fodor:1994ih}
Z.~Fodor and K.~Jansen, \emph{{Overrelaxation algorithm for coupled gauge Higgs
  systems}}, \href{https://doi.org/10.1016/0370-2693(94)90951-2}{\emph{Phys.
  Lett. B} {\bfseries 331} (1994) 119}
  [\href{https://arxiv.org/abs/hep-lat/9403024}{{\ttfamily hep-lat/9403024}}].

\bibitem{Gould:2026sru}
O.~Gould, A.~Kormu and D.J.~Weir, \emph{{Convergence of nucleation rate
  calculations for first-order phase transitions}},
  \href{https://arxiv.org/abs/2612.15173}{{\ttfamily 2612.15173}}.

\bibitem{Langer:1974cpa}
J.S.~Langer, \emph{{Metastable states}},
  \href{https://doi.org/10.1016/0031-8914(74)90226-2}{\emph{Physica} {\bfseries
  73} (1974) 61}.

\bibitem{Laine:2015kra}
M.~Laine and M.~Meyer, \emph{{Standard Model thermodynamics across the
  electroweak crossover}},
  \href{https://doi.org/10.1088/1475-7516/2015/07/035}{\emph{JCAP} {\bfseries
  07} (2015) 035} [\href{https://arxiv.org/abs/1503.04935}{{\ttfamily
  1503.04935}}].

\bibitem{DOnofrio:2015gop}
M.~D'Onofrio and K.~Rummukainen, \emph{{Standard Model cross-over on the
  lattice}}, \href{https://doi.org/10.1103/PhysRevD.93.025003}{\emph{Phys. Rev.
  D} {\bfseries 93} (2016) 025003}
  [\href{https://arxiv.org/abs/1508.07161}{{\ttfamily 1508.07161}}].

\bibitem{Espinosa:2010hh}
J.R.~Espinosa, T.~Konstandin, J.M.~No and G.~Servant, \emph{{Energy Budget of
  Cosmological First-order Phase Transitions}},
  \href{https://doi.org/10.1088/1475-7516/2010/06/028}{\emph{JCAP} {\bfseries
  06} (2010) 028} [\href{https://arxiv.org/abs/1004.4187}{{\ttfamily
  1004.4187}}].

\bibitem{Giese:2020rtr}
F.~Giese, T.~Konstandin and J.~van~de Vis, \emph{{Model-independent energy
  budget of cosmological first-order phase transitions{\textemdash}A sound
  argument to go beyond the bag model}},
  \href{https://doi.org/10.1088/1475-7516/2020/07/057}{\emph{JCAP} {\bfseries
  07} (2020) 057} [\href{https://arxiv.org/abs/2004.06995}{{\ttfamily
  2004.06995}}].

\bibitem{Giese:2020znk}
F.~Giese, T.~Konstandin, K.~Schmitz and J.~van~de Vis, \emph{{Model-independent
  energy budget for LISA}},
  \href{https://doi.org/10.1088/1475-7516/2021/01/072}{\emph{JCAP} {\bfseries
  01} (2021) 072} [\href{https://arxiv.org/abs/2010.09744}{{\ttfamily
  2010.09744}}].

\bibitem{PhysRevLett.21.973}
J.S.~Langer, \emph{Theory of nucleation rates},
  \href{https://doi.org/10.1103/PhysRevLett.21.973}{\emph{Phys. Rev. Lett.}
  {\bfseries 21} (1968) 973}.

\bibitem{PhysRevD.15.2929}
S.~Coleman, \emph{Fate of the false vacuum: Semiclassical theory},
  \href{https://doi.org/10.1103/PhysRevD.15.2929}{\emph{Phys. Rev. D}
  {\bfseries 15} (1977) 2929}.

\bibitem{PhysRevD.16.1762}
C.G.~Callan and S.~Coleman, \emph{Fate of the false vacuum. ii. first quantum
  corrections}, \href{https://doi.org/10.1103/PhysRevD.16.1762}{\emph{Phys.
  Rev. D} {\bfseries 16} (1977) 1762}.

\bibitem{LINDE198137}
A.~Linde, \emph{Fate of the false vacuum at finite temperature: Theory and
  applications},
  \href{https://doi.org/https://doi.org/10.1016/0370-2693(81)90281-1}{\emph{Physics
  Letters B} {\bfseries 100} (1981) 37}.

\bibitem{Moore:2000jw}
G.D.~Moore and K.~Rummukainen, \emph{{Electroweak bubble nucleation,
  nonperturbatively}},
  \href{https://doi.org/10.1103/PhysRevD.63.045002}{\emph{Phys. Rev. D}
  {\bfseries 63} (2001) 045002}
  [\href{https://arxiv.org/abs/hep-ph/0009132}{{\ttfamily hep-ph/0009132}}].

\bibitem{Gould:2022ran}
O.~Gould, S.~G{\"u}yer and K.~Rummukainen, \emph{{First-order electroweak phase
  transitions: A nonperturbative update}},
  \href{https://doi.org/10.1103/PhysRevD.106.114507}{\emph{Phys. Rev. D}
  {\bfseries 106} (2022) 114507}
  [\href{https://arxiv.org/abs/2205.07238}{{\ttfamily 2205.07238}}].

\bibitem{Gould:2024chm}
O.~Gould, A.~Kormu and D.J.~Weir, \emph{{Nonperturbative test of nucleation
  calculations for strong phase transitions}},
  \href{https://doi.org/10.1103/PhysRevD.111.L051901}{\emph{Phys. Rev. D}
  {\bfseries 111} (2025) L051901}
  [\href{https://arxiv.org/abs/2404.01876}{{\ttfamily 2404.01876}}].

\bibitem{Song:2021pyy}
B.~Song, S.~Dutta, S.~Bhave, J.-C.~Yu, E.~Carter, N.~Cooper et~al.,
  \emph{{Realizing discontinuous quantum phase transitions in a strongly
  correlated driven optical lattice}},
  \href{https://doi.org/10.1038/s41567-021-01476-w}{\emph{Nature Phys.}
  {\bfseries 18} (2022) 259}
  [\href{https://arxiv.org/abs/2105.12146}{{\ttfamily 2105.12146}}].

\bibitem{Zenesini:2023afv}
A.~Zenesini, A.~Berti, R.~Cominotti, C.~Rogora, I.G.~Moss, T.P.~Billam et~al.,
  \emph{{Observation of false vacuum decay via bubble formation in
  ferromagnetic superfluids}},
  \href{https://doi.org/https://doi.org/10.1038/s41567-023-02345-4}{\emph{Nature
  Physics} (2023) 1} [\href{https://arxiv.org/abs/2305.05225}{{\ttfamily
  2305.05225}}].

\bibitem{QUEST-DMC:2024crp}
{\scshape QUEST-DMC} collaboration, \emph{{A-B Transition in Superfluid $^3$He
  and Cosmological Phase Transitions}},
  \href{https://doi.org/10.1007/s10909-024-03151-9}{\emph{J. Low Temp. Phys.}
  {\bfseries 215} (2024) 495}
  [\href{https://arxiv.org/abs/2401.07878}{{\ttfamily 2401.07878}}].

\bibitem{Hirvonen:2025hqn}
J.~Hirvonen and O.~Gould, \emph{{Langer{\textquoteright}s Nucleation Rate
  Reproduced on the Lattice}},
  \href{https://doi.org/10.1103/c75g-xbw4}{\emph{Phys. Rev. Lett.} {\bfseries
  136} (2026) 081601} [\href{https://arxiv.org/abs/2505.22732}{{\ttfamily
  2505.22732}}].

\bibitem{Kuzmin:1985mm}
V.A.~Kuzmin, V.A.~Rubakov and M.E.~Shaposhnikov, \emph{{On the Anomalous
  Electroweak Baryon Number Nonconservation in the Early Universe}},
  \href{https://doi.org/10.1016/0370-2693(85)91028-7}{\emph{Phys. Lett. B}
  {\bfseries 155} (1985) 36}.

\bibitem{Alford:1993zf}
M.G.~Alford, H.~Feldman and M.~Gleiser, \emph{{Thermal activation of metastable
  decay: Testing nucleation theory}},
  \href{https://doi.org/10.1103/PhysRevD.47.R2168}{\emph{Phys. Rev. D}
  {\bfseries 47} (1993) R2168}.

\bibitem{Borsanyi:2000ua}
S.~Borsanyi, A.~Patkos, J.~Polonyi and Z.~Szep, \emph{{Fate of the classical
  false vacuum}}, \href{https://doi.org/10.1103/PhysRevD.62.085013}{\emph{Phys.
  Rev. D} {\bfseries 62} (2000) 085013}
  [\href{https://arxiv.org/abs/hep-th/0004059}{{\ttfamily hep-th/0004059}}].

\bibitem{Batini:2023zpi}
L.~Batini, A.~Chatrchyan and J.~Berges, \emph{{Real-time dynamics of false
  vacuum decay}},
  \href{https://doi.org/10.1103/PhysRevD.109.023502}{\emph{Phys. Rev. D}
  {\bfseries 109} (2024) 023502}
  [\href{https://arxiv.org/abs/2310.04206}{{\ttfamily 2310.04206}}].

\bibitem{Pirvu:2024nbe}
D.~P{\^\i}rvu, A.~Shkerin and S.~Sibiryakov, \emph{{Thermal false vacuum decay
  in (1+1) dimensions: Evidence for nonequilibrium dynamics}},
  \href{https://doi.org/10.1142/S0217751X24450076}{\emph{Int. J. Mod. Phys. A}
  {\bfseries 39} (2024) 2445007}
  [\href{https://arxiv.org/abs/2408.06411}{{\ttfamily 2408.06411}}].

\bibitem{PhysRevD.37.1380}
G.M.~Fuller, G.J.~Mathews and C.R.~Alcock, \emph{Quark-hadron phase transition
  in the early universe: Isothermal baryon-number fluctuations and primordial
  nucleosynthesis}, \href{https://doi.org/10.1103/PhysRevD.37.1380}{\emph{Phys.
  Rev. D} {\bfseries 37} (1988) 1380}.

\bibitem{Mardor:1991dt}
I.~Mardor and B.~Svetitsky, \emph{{Bubble free energy at the quark - hadron
  phase transition}},
  \href{https://doi.org/10.1103/PhysRevD.44.878}{\emph{Phys. Rev. D} {\bfseries
  44} (1991) 878}.

\bibitem{Kajantie:1992mh}
K.~Kajantie, L.~Karkkainen and K.~Rummukainen, \emph{{The Free energy of
  spherical bubbles in lattice SU(3) gauge theory}},
  \href{https://doi.org/10.1016/0370-2693(92)90169-5}{\emph{Phys. Lett. B}
  {\bfseries 286} (1992) 125}
  [\href{https://arxiv.org/abs/hep-lat/9204013}{{\ttfamily hep-lat/9204013}}].

\bibitem{Hallfors:2025key}
J.~H{\"a}llfors and K.~Rummukainen, \emph{{Expanded ensemble method for bubble
  nucleation}}, \href{https://doi.org/10.1103/b61n-q1qq}{\emph{Phys. Rev. D}
  {\bfseries 111} (2025) 114512}
  [\href{https://arxiv.org/abs/2502.14610}{{\ttfamily 2502.14610}}].

\bibitem{Gould:2021ccf}
O.~Gould and J.~Hirvonen, \emph{{Effective field theory approach to thermal
  bubble nucleation}},
  \href{https://doi.org/10.1103/PhysRevD.104.096015}{\emph{Phys. Rev. D}
  {\bfseries 104} (2021) 096015}
  [\href{https://arxiv.org/abs/2108.04377}{{\ttfamily 2108.04377}}].

\bibitem{Moore:2001vf}
G.D.~Moore, K.~Rummukainen and A.~Tranberg, \emph{{Nonperturbative computation
  of the bubble nucleation rate in the cubic anisotropy model}},
  \href{https://doi.org/10.1088/1126-6708/2001/04/017}{\emph{JHEP} {\bfseries
  04} (2001) 017} [\href{https://arxiv.org/abs/hep-lat/0103036}{{\ttfamily
  hep-lat/0103036}}].

\bibitem{Berg:1992qua}
B.A.~Berg and T.~Neuhaus, \emph{{Multicanonical ensemble: A New approach to
  simulate first order phase transitions}},
  \href{https://doi.org/10.1103/PhysRevLett.68.9}{\emph{Phys. Rev. Lett.}
  {\bfseries 68} (1992) 9}
  [\href{https://arxiv.org/abs/hep-lat/9202004}{{\ttfamily hep-lat/9202004}}].

\bibitem{Turner:1992tz}
M.S.~Turner, E.J.~Weinberg and L.M.~Widrow, \emph{{Bubble nucleation in first
  order inflation and other cosmological phase transitions}},
  \href{https://doi.org/10.1103/PhysRevD.46.2384}{\emph{Phys. Rev. D}
  {\bfseries 46} (1992) 2384}.

\bibitem{Enqvist:1991xw}
K.~Enqvist, J.~Ignatius, K.~Kajantie and K.~Rummukainen, \emph{{Nucleation and
  bubble growth in a first order cosmological electroweak phase transition}},
  \href{https://doi.org/10.1103/PhysRevD.45.3415}{\emph{Phys. Rev. D}
  {\bfseries 45} (1992) 3415}.

\bibitem{Liu:1992tn}
B.-H.~Liu, L.D.~McLerran and N.~Turok, \emph{{Bubble nucleation and growth at a
  baryon number producing electroweak phase transition}},
  \href{https://doi.org/10.1103/PhysRevD.46.2668}{\emph{Phys. Rev. D}
  {\bfseries 46} (1992) 2668}.

\bibitem{Moore:1995si}
G.D.~Moore and T.~Prokopec, \emph{{How fast can the wall move? A Study of the
  electroweak phase transition dynamics}},
  \href{https://doi.org/10.1103/PhysRevD.52.7182}{\emph{Phys. Rev. D}
  {\bfseries 52} (1995) 7182}
  [\href{https://arxiv.org/abs/hep-ph/9506475}{{\ttfamily hep-ph/9506475}}].

\bibitem{Moore:1995ua}
G.D.~Moore and T.~Prokopec, \emph{{Bubble wall velocity in a first order
  electroweak phase transition}},
  \href{https://doi.org/10.1103/PhysRevLett.75.777}{\emph{Phys. Rev. Lett.}
  {\bfseries 75} (1995) 777}
  [\href{https://arxiv.org/abs/hep-ph/9503296}{{\ttfamily hep-ph/9503296}}].

\bibitem{Bodeker:2009qy}
D.~Bodeker and G.D.~Moore, \emph{{Can electroweak bubble walls run away?}},
  \href{https://doi.org/10.1088/1475-7516/2009/05/009}{\emph{JCAP} {\bfseries
  05} (2009) 009} [\href{https://arxiv.org/abs/0903.4099}{{\ttfamily
  0903.4099}}].

\bibitem{Bodeker:2017cim}
D.~Bodeker and G.D.~Moore, \emph{{Electroweak Bubble Wall Speed Limit}},
  \href{https://doi.org/10.1088/1475-7516/2017/05/025}{\emph{JCAP} {\bfseries
  05} (2017) 025} [\href{https://arxiv.org/abs/1703.08215}{{\ttfamily
  1703.08215}}].

\bibitem{Weir:2017wfa}
D.J.~Weir, \emph{{Gravitational waves from a first order electroweak phase
  transition: a brief review}},
  \href{https://doi.org/10.1098/rsta.2017.0126}{\emph{Phil. Trans. Roy. Soc.
  Lond. A} {\bfseries 376} (2018) 20170126}
  [\href{https://arxiv.org/abs/1705.01783}{{\ttfamily 1705.01783}}].

\bibitem{Konstandin:2014zta}
T.~Konstandin, G.~Nardini and I.~Rues, \emph{{From Boltzmann equations to
  steady wall velocities}},
  \href{https://doi.org/10.1088/1475-7516/2014/09/028}{\emph{JCAP} {\bfseries
  09} (2014) 028} [\href{https://arxiv.org/abs/1407.3132}{{\ttfamily
  1407.3132}}].

\bibitem{Laurent:2022jrs}
B.~Laurent and J.M.~Cline, \emph{{First principles determination of bubble wall
  velocity}}, \href{https://doi.org/10.1103/PhysRevD.106.023501}{\emph{Phys.
  Rev. D} {\bfseries 106} (2022) 023501}
  [\href{https://arxiv.org/abs/2204.13120}{{\ttfamily 2204.13120}}].

\bibitem{Ai:2023see}
W.-Y.~Ai, B.~Laurent and J.~van~de Vis, \emph{{Model-independent bubble wall
  velocities in local thermal equilibrium}},
  \href{https://doi.org/10.1088/1475-7516/2023/07/002}{\emph{JCAP} {\bfseries
  07} (2023) 002} [\href{https://arxiv.org/abs/2303.10171}{{\ttfamily
  2303.10171}}].

\bibitem{Branchina:2025jou}
C.~Branchina, A.~Conaci, L.~Delle~Rose and S.~De~Curtis, \emph{{Electroweak
  phase transition and bubble wall velocity in local thermal equilibrium}},
  \href{https://doi.org/10.1103/lkht-1nv1}{\emph{Phys. Rev. D} {\bfseries 112}
  (2025) 095008} [\href{https://arxiv.org/abs/2504.21213}{{\ttfamily
  2504.21213}}].

\bibitem{Huber:2013kj}
S.J.~Huber and M.~Sopena, \emph{{An efficient approach to electroweak bubble
  velocities}},  \href{https://arxiv.org/abs/1302.1044}{{\ttfamily 1302.1044}}.

\bibitem{Ekstedt:2025awx}
A.~Ekstedt, T.~Konstandin and J.~van~de Vis, \emph{{Scalar damping in
  cosmological phase transitions}},
  \href{https://doi.org/10.1088/1475-7516/2026/06/068}{\emph{JCAP} {\bfseries
  06} (2026) 068} [\href{https://arxiv.org/abs/2512.16663}{{\ttfamily
  2512.16663}}].

\bibitem{Steinhardt:1981ct}
P.J.~Steinhardt, \emph{{Relativistic Detonation Waves and Bubble Growth in
  False Vacuum Decay}},
  \href{https://doi.org/10.1103/PhysRevD.25.2074}{\emph{Phys. Rev. D}
  {\bfseries 25} (1982) 2074}.

\bibitem{Cutting:2022zgd}
D.~Cutting, E.~Vilhonen and D.J.~Weir, \emph{{Droplet collapse during strongly
  supercooled transitions}},
  \href{https://doi.org/10.1103/PhysRevD.106.103524}{\emph{Phys. Rev. D}
  {\bfseries 106} (2022) 103524}
  [\href{https://arxiv.org/abs/2204.03396}{{\ttfamily 2204.03396}}].

\bibitem{Maki:2025ykv}
M.~M{\"a}ki, \emph{{The effect of sound speed on the gravitational wave
  spectrum of first order phase transitions in the early universe}},  {Master's
  thesis}, 11, 2025, [\href{https://arxiv.org/abs/2511.20436}{{\ttfamily
  2511.20436}}].

\bibitem{Wilson:2003aot}
J.R.~Wilson and G.J.~Mathews, \emph{{Relativistic Numerical Hydrodynamics}},
  Cambridge Monographs on Mathematical Physics, Cambridge University Press
  (2003),
  \href{https://doi.org/10.1017/CBO9780511615917}{10.1017/CBO9780511615917}.

\bibitem{SCOTTScode}
D.J.~Weir et~al., ``{SCOTTS source code}.'' https://github.com/CFT-HY/SCOTTS.

\bibitem{CentrellaWilson2}
J.~{Centrella} and J.R.~{Wilson}, \emph{{Planar numerical cosmology. II - The
  difference equations and numerical tests}},
  \href{https://doi.org/10.1086/190927}{\emph{ApJS} {\bfseries 54} (1984) 229}.

\bibitem{Garcia-Bellido:2007fiu}
J.~Garcia-Bellido, D.G.~Figueroa and A.~Sastre, \emph{{A Gravitational Wave
  Background from Reheating after Hybrid Inflation}},
  \href{https://doi.org/10.1103/PhysRevD.77.043517}{\emph{Phys. Rev. D}
  {\bfseries 77} (2008) 043517}
  [\href{https://arxiv.org/abs/0707.0839}{{\ttfamily 0707.0839}}].

\bibitem{Caprini:2019egz}
C.~Caprini et~al., \emph{{Detecting gravitational waves from cosmological phase
  transitions with LISA: an update}},
  \href{https://doi.org/10.1088/1475-7516/2020/03/024}{\emph{JCAP} {\bfseries
  03} (2020) 024} [\href{https://arxiv.org/abs/1910.13125}{{\ttfamily
  1910.13125}}].

\bibitem{Lyth:1995hj}
D.H.~Lyth and E.D.~Stewart, \emph{{Cosmology with a TeV mass GUT Higgs}},
  \href{https://doi.org/10.1103/PhysRevLett.75.201}{\emph{Phys. Rev. Lett.}
  {\bfseries 75} (1995) 201}
  [\href{https://arxiv.org/abs/hep-ph/9502417}{{\ttfamily hep-ph/9502417}}].

\bibitem{Lyth:1995ka}
D.H.~Lyth and E.D.~Stewart, \emph{{Thermal inflation and the moduli problem}},
  \href{https://doi.org/10.1103/PhysRevD.53.1784}{\emph{Phys. Rev. D}
  {\bfseries 53} (1996) 1784}
  [\href{https://arxiv.org/abs/hep-ph/9510204}{{\ttfamily hep-ph/9510204}}].

\bibitem{Lewicki:2021xku}
M.~Lewicki, O.~Pujol{\`a}s and V.~Vaskonen, \emph{{Escape from supercooling
  with or without bubbles: gravitational wave signatures}},
  \href{https://doi.org/10.1140/epjc/s10052-021-09669-6}{\emph{Eur. Phys. J. C}
  {\bfseries 81} (2021) 857}
  [\href{https://arxiv.org/abs/2106.09706}{{\ttfamily 2106.09706}}].

\bibitem{Athron:2022mmm}
P.~Athron, C.~Bal{\'a}zs and L.~Morris, \emph{{Supercool subtleties of
  cosmological phase transitions}},
  \href{https://doi.org/10.1088/1475-7516/2023/03/006}{\emph{JCAP} {\bfseries
  03} (2023) 006} [\href{https://arxiv.org/abs/2212.07559}{{\ttfamily
  2212.07559}}].

\bibitem{Guth:1980zm}
A.H.~Guth, \emph{{The Inflationary Universe: A Possible Solution to the Horizon
  and Flatness Problems}},
  \href{https://doi.org/10.1103/PhysRevD.23.347}{\emph{Phys. Rev. D} {\bfseries
  23} (1981) 347}.

\bibitem{Piattella:2018hvi}
O.F.~Piattella, \emph{{Lecture Notes in Cosmology}}, UNITEXT for Physics,
  Springer, Cham (2018),
  \href{https://doi.org/10.1007/978-3-319-95570-4}{10.1007/978-3-319-95570-4},
  [\href{https://arxiv.org/abs/1803.00070}{{\ttfamily 1803.00070}}].

\bibitem{Hindmarsh:2020hop}
M.B.~Hindmarsh, M.~L{\"u}ben, J.~Lumma and M.~Pauly, \emph{{Phase transitions
  in the early universe}},
  \href{https://doi.org/10.21468/SciPostPhysLectNotes.24}{\emph{SciPost Phys.
  Lect. Notes} {\bfseries 24} (2021) 1}
  [\href{https://arxiv.org/abs/2008.09136}{{\ttfamily 2008.09136}}].

\bibitem{Croon:2024mde}
D.L.~Croon and D.J.~Weir, \emph{{Gravitational waves from phase transitions}},
  \href{https://doi.org/10.1080/00107514.2024.2423496}{\emph{Contemp. Phys.}
  {\bfseries 65} (2024) 75} [\href{https://arxiv.org/abs/2410.21509}{{\ttfamily
  2410.21509}}].

\bibitem{Caprini:2009fx}
C.~Caprini, R.~Durrer, T.~Konstandin and G.~Servant, \emph{{General Properties
  of the Gravitational Wave Spectrum from Phase Transitions}},
  \href{https://doi.org/10.1103/PhysRevD.79.083519}{\emph{Phys. Rev. D}
  {\bfseries 79} (2009) 083519}
  [\href{https://arxiv.org/abs/0901.1661}{{\ttfamily 0901.1661}}].

\bibitem{Dufaux:2008dn}
J.-F.~Dufaux, G.~Felder, L.~Kofman and O.~Navros, \emph{{Gravity Waves from
  Tachyonic Preheating after Hybrid Inflation}},
  \href{https://doi.org/10.1088/1475-7516/2009/03/001}{\emph{JCAP} {\bfseries
  03} (2009) 001} [\href{https://arxiv.org/abs/0812.2917}{{\ttfamily
  0812.2917}}].

\bibitem{Sharma:2023mao}
R.~Sharma, J.~Dahl, A.~Brandenburg and M.~Hindmarsh, \emph{{Shallow relic
  gravitational wave spectrum with acoustic peak}},
  \href{https://doi.org/10.1088/1475-7516/2023/12/042}{\emph{JCAP} {\bfseries
  12} (2023) 042} [\href{https://arxiv.org/abs/2308.12916}{{\ttfamily
  2308.12916}}].

\bibitem{LISA:2017pwj}
{\scshape LISA} collaboration, \emph{{Laser Interferometer Space Antenna}},
  \href{https://arxiv.org/abs/1702.00786}{{\ttfamily 1702.00786}}.

\bibitem{Bayle:2021mue}
J.-B.~Bayle, O.~Hartwig and M.~Staab, \emph{{Adapting time-delay interferometry
  for LISA data in frequency}},
  \href{https://doi.org/10.1103/PhysRevD.104.023006}{\emph{Phys. Rev. D}
  {\bfseries 104} (2021) 023006}
  [\href{https://arxiv.org/abs/2103.06976}{{\ttfamily 2103.06976}}].

\bibitem{2017arXiv170200786A}
P.~{Amaro-Seoane}, H.~{Audley}, S.~{Babak}, J.~{Baker}, E.~{Barausse},
  P.~{Bender} et~al., \emph{{Laser Interferometer Space Antenna}},
  \href{https://doi.org/10.48550/arXiv.1702.00786}{\emph{arXiv e-prints} (2017)
  arXiv:1702.00786} [\href{https://arxiv.org/abs/1702.00786}{{\ttfamily
  1702.00786}}].

\bibitem{Armano:2016bkm}
M.~Armano et~al., \emph{{Sub-Femto- g Free Fall for Space-Based Gravitational
  Wave Observatories: LISA Pathfinder Results}},
  \href{https://doi.org/10.1103/PhysRevLett.116.231101}{\emph{Phys. Rev. Lett.}
  {\bfseries 116} (2016) 231101}.

\bibitem{Tinto:2020fcc}
M.~Tinto and S.V.~Dhurandhar, \emph{{Time-delay interferometry}},
  \href{https://doi.org/10.1007/s41114-020-00029-6}{\emph{Living Rev. Rel.}
  {\bfseries 24} (2021) 1}.

\bibitem{Bayle:2019dfu}
J.-B.~Bayle, \emph{{Simulation and Data Analysis for LISA : Instrumental
  Modeling, Time-Delay Interferometry, Noise-Reduction Permormance Study, and
  Discrimination of Transient Gravitational Signals}}, Ph.D. thesis, APC,
  Paris, 2019.

\bibitem{Cutting:2019zws}
D.~Cutting, M.~Hindmarsh and D.J.~Weir, \emph{{Vorticity, kinetic energy, and
  suppressed gravitational wave production in strong first order phase
  transitions}},
  \href{https://doi.org/10.1103/PhysRevLett.125.021302}{\emph{Phys. Rev. Lett.}
  {\bfseries 125} (2020) 021302}
  [\href{https://arxiv.org/abs/1906.00480}{{\ttfamily 1906.00480}}].

\bibitem{Caprini:2024gyk}
C.~Caprini, R.~Jinno, T.~Konstandin, A.~Roper~Pol, H.~Rubira and I.~Stomberg,
  \emph{{Gravitational waves from first-order phase transitions: from weak to
  strong}}, \href{https://doi.org/10.1007/JHEP07(2025)217}{\emph{JHEP}
  {\bfseries 07} (2025) 217}
  [\href{https://arxiv.org/abs/2409.03651}{{\ttfamily 2409.03651}}].

\bibitem{Hindmarsh:2016lnk}
M.~Hindmarsh, \emph{{Sound shell model for acoustic gravitational wave
  production at a first-order phase transition in the early Universe}},
  \href{https://doi.org/10.1103/PhysRevLett.120.071301}{\emph{Phys. Rev. Lett.}
  {\bfseries 120} (2018) 071301}
  [\href{https://arxiv.org/abs/1608.04735}{{\ttfamily 1608.04735}}].

\bibitem{Auclair:2022jod}
P.~Auclair, C.~Caprini, D.~Cutting, M.~Hindmarsh, K.~Rummukainen, D.A.~Steer
  et~al., \emph{{Generation of gravitational waves from freely decaying
  turbulence}},
  \href{https://doi.org/10.1088/1475-7516/2022/09/029}{\emph{JCAP} {\bfseries
  09} (2022) 029} [\href{https://arxiv.org/abs/2205.02588}{{\ttfamily
  2205.02588}}].

\bibitem{Dahl:2021wyk}
J.~Dahl, M.~Hindmarsh, K.~Rummukainen and D.J.~Weir, \emph{{Decay of acoustic
  turbulence in two dimensions and implications for cosmological gravitational
  waves}}, \href{https://doi.org/10.1103/PhysRevD.106.063511}{\emph{Phys. Rev.
  D} {\bfseries 106} (2022) 063511}
  [\href{https://arxiv.org/abs/2112.12013}{{\ttfamily 2112.12013}}].

\bibitem{Dahl:2024eup}
J.~Dahl, M.~Hindmarsh, K.~Rummukainen and D.J.~Weir, \emph{{Primordial acoustic
  turbulence: Three-dimensional simulations and gravitational wave
  predictions}}, \href{https://doi.org/10.1103/PhysRevD.110.103512}{\emph{Phys.
  Rev. D} {\bfseries 110} (2024) 103512}
  [\href{https://arxiv.org/abs/2407.05826}{{\ttfamily 2407.05826}}].

\bibitem{Ajmi:2022nmq}
M.A.~Ajmi and M.~Hindmarsh, \emph{{Thermal suppression of bubble nucleation at
  first-order phase transitions in the early Universe}},
  \href{https://doi.org/10.1103/PhysRevD.106.023505}{\emph{Phys. Rev. D}
  {\bfseries 106} (2022) 023505}
  [\href{https://arxiv.org/abs/2205.04097}{{\ttfamily 2205.04097}}].

\bibitem{Bhusal:2026iuw}
N.~Bhusal, S.~Blasi, T.~Konstandin, E.~Perboni and J.~van~de Vis,
  \emph{{Slow-down of expanding bubbles in the early Universe}},
  \href{https://doi.org/10.1088/1475-7516/2026/07/068}{\emph{JCAP} {\bfseries
  07} (2026) 068} [\href{https://arxiv.org/abs/2603.22397}{{\ttfamily
  2603.22397}}].

\bibitem{Witten:1984rs}
E.~Witten, \emph{{Cosmic Separation of Phases}},
  \href{https://doi.org/10.1103/PhysRevD.30.272}{\emph{Phys. Rev. D} {\bfseries
  30} (1984) 272}.

\bibitem{Kajantie:1986hq}
K.~Kajantie and H.~Kurki-Suonio, \emph{{Bubble Growth and Droplet Decay in the
  Quark Hadron Phase Transition in the Early Universe}},
  \href{https://doi.org/10.1103/PhysRevD.34.1719}{\emph{Phys. Rev. D}
  {\bfseries 34} (1986) 1719}.

\bibitem{Kurki-Suonio:1995yaf}
H.~Kurki-Suonio and M.~Laine, \emph{{On bubble growth and droplet decay in
  cosmological phase transitions}},
  \href{https://doi.org/10.1103/PhysRevD.54.7163}{\emph{Phys. Rev. D}
  {\bfseries 54} (1996) 7163}
  [\href{https://arxiv.org/abs/hep-ph/9512202}{{\ttfamily hep-ph/9512202}}].

\bibitem{Bai:2018dxf}
Y.~Bai, A.J.~Long and S.~Lu, \emph{{Dark Quark Nuggets}},
  \href{https://doi.org/10.1103/PhysRevD.99.055047}{\emph{Phys. Rev. D}
  {\bfseries 99} (2019) 055047}
  [\href{https://arxiv.org/abs/1810.04360}{{\ttfamily 1810.04360}}].

\bibitem{Baker:2019ndr}
M.J.~Baker, J.~Kopp and A.J.~Long, \emph{{Filtered Dark Matter at a First Order
  Phase Transition}},
  \href{https://doi.org/10.1103/PhysRevLett.125.151102}{\emph{Phys. Rev. Lett.}
  {\bfseries 125} (2020) 151102}
  [\href{https://arxiv.org/abs/1912.02830}{{\ttfamily 1912.02830}}].

\bibitem{NANOGrav:2020bcs}
{\scshape NANOGrav} collaboration, \emph{{The NANOGrav 12.5 yr Data Set: Search
  for an Isotropic Stochastic Gravitational-wave Background}},
  \href{https://doi.org/10.3847/2041-8213/abd401}{\emph{Astrophys. J. Lett.}
  {\bfseries 905} (2020) L34}
  [\href{https://arxiv.org/abs/2009.04496}{{\ttfamily 2009.04496}}].

\bibitem{Agazie:2026tui}
G.~Agazie et~al., \emph{{The NANOGrav 15 yr Data Set: Piecewise Power-law
  Reconstruction of the Gravitational-wave Background}},
  \href{https://doi.org/10.3847/2041-8213/ae7086}{\emph{Astrophys. J. Lett.}
  {\bfseries 1004} (2026) L40}
  [\href{https://arxiv.org/abs/2601.09481}{{\ttfamily 2601.09481}}].

\bibitem{Bringmann:2026xcx}
T.~Bringmann, T.~Konstandin, J.~Matuszak, K.~Schmidt-Hoberg and C.~Tasillo,
  \emph{{Tuning the violins: dark sector phase transition models for the PTA
  signal}},  \href{https://arxiv.org/abs/2602.09092}{{\ttfamily 2602.09092}}.

\bibitem{Madge:2023dxc}
E.~Madge, E.~Morgante, C.~Puchades-Ib{\'a}{\~n}ez, N.~Ramberg, W.~Ratzinger,
  S.~Schenk et~al., \emph{{Primordial gravitational waves in the nano-Hertz
  regime and PTA data {\textemdash} towards solving the GW inverse problem}},
  \href{https://doi.org/10.1007/JHEP10(2023)171}{\emph{JHEP} {\bfseries 10}
  (2023) 171} [\href{https://arxiv.org/abs/2306.14856}{{\ttfamily
  2306.14856}}].

\bibitem{Goncalves:2025uwh}
J.~Gon{\c{c}}alves, D.~Marfatia, A.P.~Morais and R.~Pasechnik,
  \emph{{Supercooled phase transitions in conformal dark sectors explain
  NANOGrav data}},
  \href{https://doi.org/10.1016/j.physletb.2025.139829}{\emph{Phys. Lett. B}
  {\bfseries 869} (2025) 139829}
  [\href{https://arxiv.org/abs/2501.11619}{{\ttfamily 2501.11619}}].

\bibitem{Gould:2019qek}
O.~Gould, J.~Kozaczuk, L.~Niemi, M.J.~Ramsey-Musolf, T.V.I.~Tenkanen and
  D.J.~Weir, \emph{{Nonperturbative analysis of the gravitational waves from a
  first-order electroweak phase transition}},
  \href{https://doi.org/10.1103/PhysRevD.100.115024}{\emph{Phys. Rev. D}
  {\bfseries 100} (2019) 115024}
  [\href{https://arxiv.org/abs/1903.11604}{{\ttfamily 1903.11604}}].

\bibitem{Boileau:2022ter}
G.~Boileau, N.~Christensen, C.~Gowling, M.~Hindmarsh and R.~Meyer,
  \emph{{Prospects for LISA to detect a gravitational-wave background from
  first order phase transitions}},
  \href{https://doi.org/10.1088/1475-7516/2023/02/056}{\emph{JCAP} {\bfseries
  02} (2023) 056} [\href{https://arxiv.org/abs/2209.13277}{{\ttfamily
  2209.13277}}].

\bibitem{Caprini:2024hue}
{\scshape LISA Cosmology Working Group} collaboration, \emph{{Gravitational
  waves from first-order phase transitions in LISA: reconstruction pipeline and
  physics interpretation}},
  \href{https://doi.org/10.1088/1475-7516/2024/10/020}{\emph{JCAP} {\bfseries
  10} (2024) 020} [\href{https://arxiv.org/abs/2403.03723}{{\ttfamily
  2403.03723}}].

\bibitem{Hindmarsh:2024ttn}
M.~Hindmarsh, D.C.~Hooper, T.~Minkkinen and D.J.~Weir, \emph{{Recovering a
  phase transition signal in simulated LISA data with a modulated galactic
  foreground}},
  \href{https://doi.org/10.1088/1475-7516/2025/04/052}{\emph{JCAP} {\bfseries
  04} (2025) 052} [\href{https://arxiv.org/abs/2406.04894}{{\ttfamily
  2406.04894}}].

\bibitem{Rosati:2024lcs}
R.~Rosati and T.B.~Littenberg, \emph{{Prototype stochastic gravitational wave
  background recovery in the LISA global fit residual}},
  \href{https://doi.org/10.1103/g48w-lblc}{\emph{Phys. Rev. D} {\bfseries 112}
  (2025) 084060} [\href{https://arxiv.org/abs/2410.17180}{{\ttfamily
  2410.17180}}].

\bibitem{Giblin:2014qia}
J.T.~Giblin and J.B.~Mertens, \emph{{Gravitional radiation from first-order
  phase transitions in the presence of a fluid}},
  \href{https://doi.org/10.1103/PhysRevD.90.023532}{\emph{Phys. Rev. D}
  {\bfseries 90} (2014) 023532}
  [\href{https://arxiv.org/abs/1405.4005}{{\ttfamily 1405.4005}}].

\bibitem{Jinno:2022mie}
R.~Jinno, T.~Konstandin, H.~Rubira and I.~Stomberg, \emph{{Higgsless
  simulations of cosmological phase transitions and gravitational waves}},
  \href{https://doi.org/10.1088/1475-7516/2023/02/011}{\emph{JCAP} {\bfseries
  02} (2023) 011} [\href{https://arxiv.org/abs/2209.04369}{{\ttfamily
  2209.04369}}].

\bibitem{Figueroa:2026esg}
D.G.~Figueroa, K.~Marschall, A.S.~Midiri and A.~Roper~Pol, \emph{{The art of
  simulating the early Universe. Part III: Scalar-Gauge-Fluid Dynamics}},
  \href{https://arxiv.org/abs/2607.27141}{{\ttfamily 2607.27141}}.

\bibitem{PencilCode:2020eyn}
{\scshape Pencil Code} collaboration, \emph{{The Pencil Code, a modular MPI
  code for partial differential equations and particles: multipurpose and
  multiuser-maintained}}, \href{https://doi.org/10.21105/joss.02807}{\emph{J.
  Open Source Softw.} {\bfseries 6} (2021) 2807}
  [\href{https://arxiv.org/abs/2009.08231}{{\ttfamily 2009.08231}}].

\bibitem{Barni:2026cxi}
G.~Barni and E.~Madge, \emph{{Hydr{\'o}Dex: gotta match 'em all!}},
  \href{https://arxiv.org/abs/2611.17411}{{\ttfamily 2611.17411}}.

\bibitem{RoperPol:2023dzg}
A.~Roper~Pol, S.~Procacci and C.~Caprini, \emph{{Characterization of the
  gravitational wave spectrum from sound waves within the sound shell model}},
  \href{https://doi.org/10.1103/PhysRevD.109.063531}{\emph{Phys. Rev. D}
  {\bfseries 109} (2024) 063531}
  [\href{https://arxiv.org/abs/2308.12943}{{\ttfamily 2308.12943}}].

\bibitem{Linton:2026fpj}
F.~Linton, W.~Searle, X.~Wang and C.~Bal{\'a}zs, \emph{{HydroGrav: Precise
  hydrodynamics and gravitational waves for cosmological phase transitions}},
  \href{https://arxiv.org/abs/2606.27775}{{\ttfamily 2606.27775}}.

\bibitem{Barni:2025gnm}
G.~Barni, S.~Blasi, E.~Madge and M.~Vanvlasselaer, \emph{{Gravitational waves
  from the sound shell model: direct and inverse phase transitions in the early
  Universe}}, \href{https://doi.org/10.1088/1475-7516/2026/03/066}{\emph{JCAP}
  {\bfseries 03} (2026) 066}
  [\href{https://arxiv.org/abs/2510.21439}{{\ttfamily 2510.21439}}].

\bibitem{worksheets}
D.~Weir, ``{Worksheets for the lecture course ''Primordial sources of
  gravitational waves: what can simulations teach us" at the 56th Heidelberg
  Physics Graduate Days, 2026}.''
  https://archive.softwareheritage.org/browse/revision/fccaa8a9526a9a8f68f891d4a98e1a9f4e663b27/.

\end{thebibliography}\endgroup
\end{document}